\documentclass[aps,prl,reprint,amsmath,amssymb,nofootinbib,floatfix,longbibliography]{revtex4-2}
\usepackage{graphicx,array}
\usepackage{xcolor}
\definecolor{link}{RGB}{16,72,110}
\usepackage[colorlinks=true,linkcolor=link,citecolor=link,urlcolor=link]{hyperref}
\usepackage{microtype}

\newcommand{\dd}{\mathrm{d}}
\newcommand{\ii}{\mathrm{i}}
\newcommand{\uv}{\,\mu\mathrm{s}}
\newcommand{\ee}{\mathrm{e}}
\newcommand{\Tr}{\mathsf{T}}
\newcommand{\Diss}{\mathcal{D}}
\newcommand{\op}{\operatorname}

\newcommand{\lead}[1]{\textit{#1.---}}
\newcommand{\LetterTitle}{Emergence of Programmable Hydrodynamics from Qubit Decoherence}

\AtBeginDocument{\lefthyphenmin=2\relax\righthyphenmin=3\relax}
\hypersetup{pdftitle={\LetterTitle}}
\begin{document}
\title{\LetterTitle}
\author{Xiantao Li}
\affiliation{Penn State University}
\begin{abstract}
In simulating dissipative flows on a quantum computer,
one may expend considerable effort suppressing
dissipation in the processor only to reproduce it
through unitary gates and postselection.
We show how kinetic transport emerges naturally
in a superconducting qubit, with the hardware
itself supplying the required dissipation.
Experiments on IBM Chicago, together with an
analysis of the underlying Lindblad dynamics,
reveal a family of discrete-velocity kinetic
equations in which coherent rotations implement
streaming and decoherence supplies the collisions.
Remarkably, the coherence that survives each
collision makes the resulting transport properties
programmable. Measurements of shear-wave decay
and momentum flux support a predicted variation
in viscosity exceeding an order of magnitude
at fixed hardware relaxation rates.
\end{abstract}
\maketitle

\emph{Introduction.---}
Quantum error correction protects the intended unitary
evolution at the expense of additional qubits, gates,
and measurements~\cite{shor,google}. Error mitigation
by postprocessing repeated measurements often incurs
a substantial sampling cost~\cite{temme,takagi}.
Many systems we wish to simulate, however, are
themselves dissipative. One approach is to encode
the solution in a larger quantum system and recover
it, up to normalization, by postselecting on an
auxiliary register~\cite{berry2014,krovi,lchs,jinquant,lidilation}.
Thus we may expend considerable effort both to
suppress dissipation in the processor and to
reproduce it in the algorithm.

Consider, for example, the simulation of fluid
flow. In kinetic theory, the viscous decay of
shear waves and the attenuation of sound arise
from the interplay of streaming and
collisions~\cite{succi}. While streaming is
reversible, collisions drive the system toward
local equilibrium. This suggests that the hardware
itself might supply the relaxation required for
collisions.

Experiments have used qubit relaxation to simulate
dissipative quantum dynamics~\cite{rost,delay,gajewski}
and dephasing to induce diffusion~\cite{liang}.
Viscous flow can emerge from unitary collisions
in quantum lattice gases~\cite{chenburgers} and
random quantum circuits~\cite{singhhydro}.
Wang \emph{et al.}~\cite{wang} prescribed a modal
energy loss rate $2\nu q^2$ and tested the corresponding
survival probabilities on IBM hardware.

The relaxation rates of a qubit, however, are
set by the hardware and independent of the
wavelength of the simulated flow.
\emph{Can we harness the intrinsic decoherence of a
quantum processor to realize kinetic equations
with programmable hydrodynamic behavior?}

In this Letter, we show how a family of
discrete-velocity kinetic equations emerges from
the interplay of coherent rotations and intrinsic
decoherence of a superconducting qubit.
The rotations implement streaming, while the
hardware itself supplies the collisions.
Remarkably, by controlling the coherent dynamics,
we can program properties of the resulting fluid
at fixed hardware relaxation rates.

For shear flow, we encode transverse momentum
in the population imbalance and its flux in a
coherence. A rotation imparts opposite phases
to two linear combinations of these variables,
implementing streaming in opposite directions.
Between rotations, the coherence decays more
rapidly than the population imbalance.
On resonance, factoring out the common decay,
which represents uniform drag, leaves precisely
a collision that conserves momentum and relaxes
its flux. At long wavelengths, this interplay
gives rise to the viscous decay rate $\nu q^2$,
even though the same qubit relaxation acts for
the same duration at every wavelength.

The coherence that survives each collision
allows us to program the shear viscosity through
correlations between successive rotations.
On IBM Chicago, independent calibrations predicted
that reversing alternate rotations would reduce
the viscosity by more than an order of magnitude.
Measurements of shear-wave decay and momentum flux
support this prediction without fitting the viscosity.
 Our analysis further predicts that changing the
rotation axis allows us to tune the ratio of
bulk to shear viscosity in an isothermal gas.
In an acoustic echo, we experimentally verify
how this control redistributes attenuation
between density and longitudinal momentum.

These findings suggest a strategy for
hardware--algorithm co-design in fluid simulations.
One can select an encoding that exploits the
intrinsic relaxation of the hardware and design
the coherent dynamics to obtain the desired
transport properties.

\emph{From qubit decoherence to kinetic transport.---}
On qubit 106 of IBM Chicago we separate rotations
by an idle of duration $w=6\uv$. We model the idle
by the Lindblad equation~\cite{gks,lindblad,ithier,shirizly}
\begin{equation}
 \frac{\dd\varrho}{\dd t_d}=-\ii[\delta Z/2,\varrho]
 +\sum_{\eta=\pm}\Gamma_\eta\Diss[\sigma_\eta]\varrho
 +\frac{\Gamma_\phi}{2}\Diss[Z]\varrho ,
 \label{eq:driven}
\end{equation}
where $t_d$ is device time, $\delta$ the detuning,
$\sigma_-=|0\rangle\langle1|$,
$\sigma_+=\sigma_-^\dagger$, and
$\Diss[A]\varrho=A\varrho A^\dagger
-\{A^\dagger A,\varrho\}/2$.
The dissipative terms describe relaxation,
excitation, and pure dephasing.

For opposite initial preparations, the shift toward
equilibrium cancels in
$z_j=(\langle j\rangle_+-\langle j\rangle_-)/2$,
$j=Z,X,Y$. Equation~\eqref{eq:driven} gives decay
rates $\Gamma_1=\Gamma_-+\Gamma_+=1/T_1$ for $z_Z$
and $\Gamma_2=\Gamma_1/2+\Gamma_\phi=1/T_2$
for the coherences. Factoring out
$\exp(-\Gamma_1w)$ leaves $z_Z$ unchanged and
transforms $(z_X,z_Y)$ by
$B_0=b_w\mathcal R(\delta w)$, where
$\mathcal R$ denotes a planar rotation and
$b_w=\exp[-(\Gamma_2-\Gamma_1)w]$.
We exploit the regime $T_2<T_1$.

For a Fourier mode $U=\op{Re}(\widehat U\ee^{\ii q\xi})$,
set $\phi=q\ell$, where $\ell=ch$ and $h$ is
the simulated time step.
Under $R_y(-\phi)$,
\begin{equation}
 \widehat p_\eta=\tfrac12(z_Z+\ii\eta z_X)
 \ \longmapsto\ \ee^{-\ii\eta q\ell}\widehat p_\eta,
 \qquad \eta=\pm1 .
 \label{eq:stream}
\end{equation}
These are precisely the Fourier multipliers for
\emph{streaming} at velocities $\pm c$.
The moment $U=p_++p_-$ and its flux
$J=c(p_+-p_-)$ have Fourier amplitudes
$\widehat U=z_Z$ and $\widehat J=\ii c z_X$.
On resonance, the normalized idle transfers a
fraction $(1-b_w)/2$ of each stream to the other,
thereby preserving $U$ and relaxing $J$.

A rotation preserves the component of the Bloch
vector along its axis. Tilting the axis toward
$Z$ therefore introduces a stationary stream.
For $K_\lambda(\phi)=\exp[\ii\phi(Y+\lambda Z)/2]$
and $d=\sqrt{1+\lambda^2}$, the three velocities
are $0,\pm cd$, with equilibrium weights
$w_0=\lambda^2/d^2$ and $w_\pm=1/(2d^2)$
[Eq.~\eqref{eq:three} in End Matter].

Since each departure from equilibrium,
$\widehat p_j-w_j\widehat U$, is a linear
combination of the two coherences, the resonant
idle supplies the \emph{collision}
\begin{equation}
 \mathcal C_b=\Pi+b(I-\Pi),\qquad
 (\Pi p)_j=w_j\sum_k p_k ,
 \label{eq:projectcollision}
\end{equation}
where $b=b_w$ after removal of the common decay.

Adding the streaming and collision generators
in simulated time and restoring the common
drag gives the discrete-velocity kinetic equation
\begin{equation}
 (\partial_t+v_j\partial_\xi+\alpha)p_j
 =\frac{1}{\tau_P}
 \sum_{k\in\{0,\pm1\}}(w_jp_k-w_kp_j).
 \label{eq:generalvel}
\end{equation}
Here $\xi$ measures distance along the wave vector,
$\alpha=\Gamma_1w/h$, and
$\tau_P^{-1}=(\Gamma_2-\Gamma_1)w/h$, so that
$b_w=\exp(-h/\tau_P)$.
At finite $h$, successive rotations and resonant
idles implement a Lie splitting of
Eq.~\eqref{eq:generalvel}.

The rotation axis determines the velocities
and equilibrium weights, while qubit decoherence
supplies the linear BGK relaxation~\cite{bgk}
toward $w_jU$, with $U=\sum_jp_j$.
For $\lambda=0$, the stationary stream drops out
and removing drag recovers the two-velocity
Goldstein--Taylor equations~\cite{taylor,goldstein}.

\begin{figure}[t]
\centering
\includegraphics[width=\columnwidth]{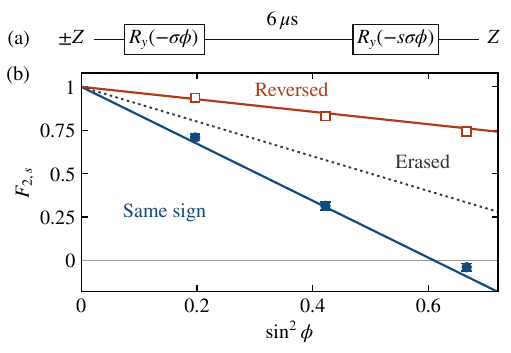}
\caption{Flux survival on IBM Chicago. (a) Two rotations
separated by a $6\uv$ idle. (b) Predicted slopes
for equal (filled circles) and opposite (open squares)
signs are $-1.6407$ and $-0.3593$.
The dotted line assumes complete flux relaxation.
Bars show pointwise 95\% counting intervals.}
\label{fig:two}
\end{figure}

Figure~\ref{fig:two} tests how much of the flux
generated by one rotation the next converts back
into $U$. Starting from opposite $Z$ preparations,
we apply $R_y(-\sigma\phi)$ and $R_y(-s\sigma\phi)$
with equal ($s=1$) or opposite ($s=-1$) signs.
Averaging $z_Z$ over $\sigma=\pm1$ and dividing by
the matched zero-angle response gives $F_{2,s}$.

We measure the Pauli response matrices $S$ and
$M_1$ without and with a zero-angle rotation
followed by the idle. From $T=M_1S^{-1}$ we obtain
$g=T_{ZZ}$ and $B=T_{XY,XY}/g$, the measured
counterpart of $B_0$. Averaging over $\sigma$
gives~\cite{sm}
\begin{equation}
 F_{2,s}=1-(1+sB_{11})\sin^2\phi .
 \label{eq:two}
\end{equation}
The independently calibrated in-phase return
$B_{11}=0.6407$ predicts both slopes in
Fig.~\ref{fig:two}(b).

\begin{figure*}[t]
\centering
\includegraphics[width=\textwidth]{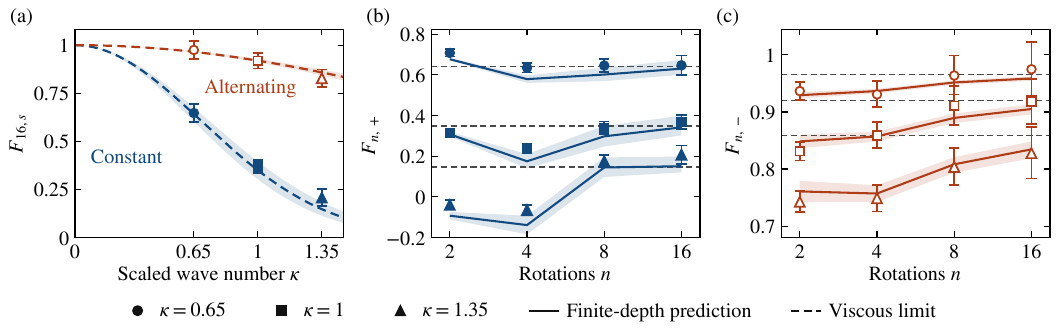}
\caption{Shear-wave decay on IBM Chicago, December 16.
(a) Constant (blue, filled) and alternating (red, open)
signs at $n=16$. (b,c) Returns at $\kappa=0.65,1,1.35$
(circles, squares, triangles). Solid curves use $T$,
dashes the viscous limit. Pointwise 95\% intervals
show counting uncertainty (bars) and calibration
uncertainty (bands for dashes in (a), solid curves in (b,c)).}
\label{fig:scan}
\end{figure*}

\emph{Shear modes of a six-velocity gas.---}
The two streams in Fig.~\ref{fig:two} ($\lambda=0$)
and the three at $\lambda=\sqrt2$ describe
perpendicular shear modes of the same
hexagonal gas~\cite{fhp,dimarcohex}, with velocities
$(\pm2c,0)$ and $(\pm c,\pm\sqrt3c)$.

For $u=U(x,t)e_y$, the horizontal pair carries
no transverse momentum, leaving two equally
weighted streams at $v_x=\pm c$.
For $u=U(y,t)e_x$, the same pair carries
\emph{two thirds} of the equilibrium momentum
yet transports none across the layers.
The remaining two groups at $v_y=\pm\sqrt3c$
each carry one sixth (End Matter).

At $\lambda=\sqrt2$, the moment $Q=(3p_0-2U)/\sqrt2$
measures redistribution among streams, with $\widehat Q=z_Y$.
At $\phi=2\pi/(3\sqrt3)$, reversing the middle of
three tilted rotations increased the mean normalized
$U\to Q$ and $Q\to U$ response from $0.1870$ to $0.4716$.
The increase of $0.2846$ compares with $b^2/\sqrt2=0.2879$
obtained retrospectively from the phase-corrected
retention $b=0.6381$~\cite{sm}.

\begin{figure*}[t]
\centering
\includegraphics[width=.95\textwidth,
trim=0 4bp 0 3bp,clip]{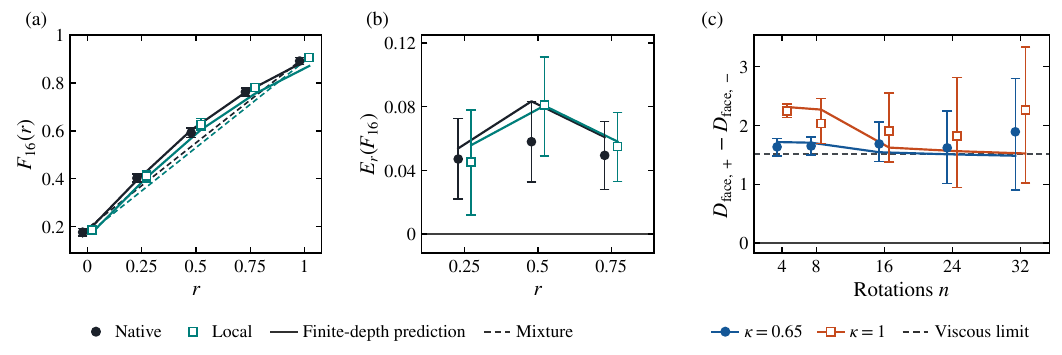}
\caption{Programmable shear viscosity on IBM Chicago.
(a) $F_{16}$ at $\kappa=1$ for native (Dec.\ 21)
and locally randomized (Dec.\ 22) idles.
Dashes join measured endpoints.
(b) Excess over the endpoint mixture.
(c) Constant minus alternating flux-to-gradient
ratios (Dec.\ 22). The dashed line gives the
viscous limit $D(0)-D(1)=1.5182$.
Solid lines give finite-depth predictions.
The 95\% intervals are pointwise in (a) and
simultaneous over three probabilities per scan
in (b) and ten pairs in (c).}
\label{fig:signs}
\end{figure*}

The hexagonal gas supports both sound and
shear~\cite{luotransport,singhhydro}.
We first consider the viscous limit.
Summing Eq.~\eqref{eq:generalvel} gives
$\partial_t U+\partial_\xi J=-\alpha U$.
Under the diffusive scaling of kinetic
theory~\cite{lions,klar1999,junkklarluo,dimarcohex},
we factor out the common drag and take
$|q|c\tau_P\to0$ at fixed $c^2\tau_Pq^2t$.
To leading order,
$p_j-w_jU\simeq-\tau_Pw_jv_j\partial_\xi U$.
Since $\sum_jw_jv_j^2=c^2$ for every tilt,
we obtain
\begin{equation}
 J=\sum_jv_jp_j\simeq-\nu_0\partial_\xi U,
 \qquad \nu_0=c^2\tau_P .
 \label{eq:flux}
\end{equation}
Substitution gives $U_t=\nu_0U_{\xi\xi}-\alpha U$.
Both orientations thus yield shear solutions
of the incompressible Stokes--Brinkman equations
\begin{equation}
 \partial_t u+\nabla p=\nu_0\Delta u-\alpha u,
 \qquad \nabla\cdot u=0 .
 \label{eq:stokes}
\end{equation}
Tilting the rotation axis thus changes the
number of streams while preserving the leading
viscosity. The two shear decay rates first
differ at order $q^4$~\cite{sm}.

\emph{Programming shear viscosity.---}
Remarkably, we can vary the viscosity while
keeping both the streaming velocities and
the hardware relaxation rates fixed.
Figure~\ref{fig:two} suggests how. Reversing
a rotation changes the sign of the contribution
from the surviving flux.

For $\lambda=0$, we independently reverse the
next rotation with probability $r$ at each idle.
The signs satisfy
$\mathbb E[\sigma_{j+m}\sigma_j]=\rho^m$,
where $\rho=1-2r$.
A reversal exchanges the two streams, giving
a mean flux retention $\chi=\rho b_w$ for
resonant idles. The discrete viscosity is then
$\nu_h(r)=c^2h(1+\chi)/[2(1-\chi)]$
(End Matter), with $\nu_h(0)\to\nu_0$ as
$h/\tau_P\to0$. Complete loss of coherence
leaves a finite viscosity $c^2h/2$ independent
of $r$.

To include precession, we retain the diagonal
blocks $\op{diag}(1,B)$ of $T/g$.
For $e=(1,0)^\Tr$ and $\|B\|_2<1$, the
viscosity of this projected model admits a
discrete Green--Kubo representation~\cite{kubo,luo,singhhydro,sm},
\begin{equation}
 D(r)=\frac{h\nu_h(r)}{\ell^2}
 =\frac12+\sum_{m\ge1}\rho^m e^\Tr B^m e .
 \label{eq:D}
\end{equation}
The hardware determines how much coherence
returns after $m$ idles. The gates set its weight
$\rho^m$. Thus $D(1/2)=1/2$, and the slope difference
in Fig.~\ref{fig:two}(b) gives $D'(1/2)=-2B_{11}$
for that calibration. The three calibrations predict
$D(0)/D(1)$ between $12.5$ and $15.7$
(Table~\ref{tab:controls}).

We can thus access the same viscosity in three
ways. Eq. \eqref{eq:D} determines it from
the microscopic return of coherence. At long
wavelengths, this viscosity governs both the
decay of a shear wave and the relation between
momentum flux and velocity gradient.
We test both predictions using zero-angle
calibrations without fitting the shear data. 
Let $F_n(r)$ denote the sign-averaged $z_Z$
normalized by its zero-angle value at the
same depth, with $F_{n,+}$ and $F_{n,-}$
for constant and alternating signs.
At fixed $\kappa=q\ell\sqrt n$, increasing $n$
reduces the wave number while keeping $q^2t$
fixed, where $t=nh$. In this limit the
projected model gives~\cite{sm}
\begin{equation}
 F_n^{\rm proj}(r)=\ee^{-D(r)\kappa^2}
 +O_\kappa(n^{-1}),
 \label{eq:law}
\end{equation}
with $D(r)\kappa^2=\nu_h(r)q^2t$.
Finite-depth predictions use the full calibrated
matrix $T$ in all $n-1$ gaps.

\begin{figure*}[t]
\centering
\includegraphics[width=\textwidth]{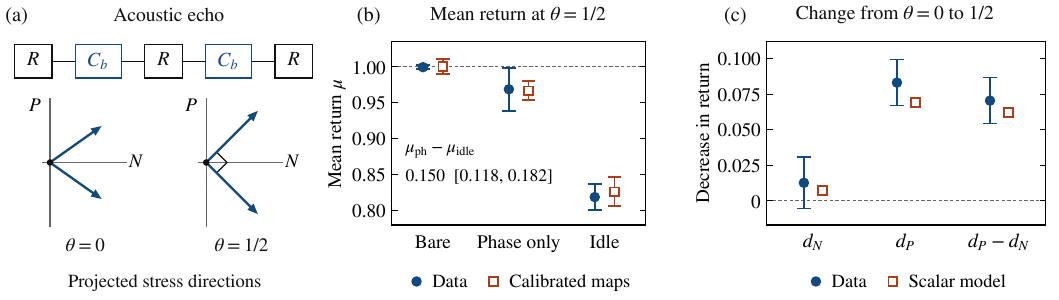}
\caption{Acoustic echo on IBM Chicago.
(a) Three rotations and two collisions. Arrows show
the stress directions projected onto the density--momentum
plane. (b) Mean return $\mu$ at $\theta=1/2$ and
paired drop relative to the phase-only control.
(c) Decreases $d_j=L_{jj}(0)-L_{jj}(1/2)$ and their
difference, where $L(\theta)=A_{\rm idle}(\theta)
A_{\rm ph}(\theta)^{-1}$. Squares give predictions
from calibrated maps in (b) and the scalar model in (c).
Intervals are simultaneous at 95\% within each
comparison family~\cite{sm}.}
\label{fig:echo}
\end{figure*}

Figure~\ref{fig:scan} tests the predicted viscous
decay. At $n=16$, $\kappa=1$, the returns for
constant and alternating signs changed from
$-0.649$ and $0.997$ without idles to $0.369$
and $0.918$ with $6\uv$ idles.
The difference $F_{16,-}-F_{16,+}=0.549(22)$
agrees with $0.563$ from $T$ and $0.570$ in
the viscous limit. Parentheses give one standard
error. Across both protocols and three $\kappa$
values, the rms deviation from the viscous limit
fell from $0.107$ at $n=2,4$ to $0.027$ at
$n=8,16$ [Fig.~\ref{fig:scan}(b,c)].

Figure~\ref{fig:signs}(a) tests the programming
of intermediate viscosities. In both scans
$F_{16}$ increased monotonically with $r$,
as predicted by the decreasing viscosity.
To isolate the role of correlations beyond
one idle, we compare with a mixture of entire
constant and alternating sequences with weights
$1-r$ and $r$. This preserves the reversal
probability but changes the two-step correlation
from $\rho^2$ to unity. The excess over the mixture,
$E_r=F_{16}(r)-(1-r)F_{16,+}-rF_{16,-}$,
was positive at all six intermediate settings,
as predicted by $T$ [Fig.~\ref{fig:signs}(b)].
For the native idles, no common lossless phase
between ideal rotations can account for both
endpoint returns (End Matter).

Finally, we test the constitutive relation
$J\simeq-\nu_h\partial_x U$ directly.
From $Z$ and $X$ we evaluated the flux-to-gradient
ratio $D_{\rm face}$ at a common interface and
time [Eq.~\eqref{eq:face}]. Taking the difference
$\Delta_{\rm face}=D_{\rm face,+}-D_{\rm face,-}$
cancels the streaming contribution $1/2$.
In the viscous limit the projected model predicts
$\Delta_{\rm face}\to D(0)-D(1)$.

Figure~\ref{fig:signs}(c) resolves the predicted
finite-depth correction. At $n=4$, $\kappa=1$,
we measured $\Delta_{\rm face}=2.24$
$[2.13,2.36]$, compared with $2.31$ from $T$
and $1.52$ in the viscous limit.
All ten simultaneous 95\% intervals excluded
zero and contained the corresponding finite-depth
predictions, confirming the programmable flux response.

\emph{Programming acoustic attenuation.---}
The normalized shear collision preserves transverse
momentum. For sound we preserve density $N$ and
scaled longitudinal momentum $P$ while relaxing
the nonequilibrium stress $H$. For a wave along $y$,
we encode $(N,P,H)$ in $(Z,Y,X)$ up to signs.
Averaging over basis changes around each idle
equalizes the gains of $N$ and $P$ in the ideal
model. Removing their common decay gives
$\mathcal C_b=\op{diag}(1,1,b)$ with $b$ calibrated
separately~\cite{sm}.

We assign weight $\theta$ to a resting population
and $(1-\theta)/6$ to each moving velocity of the
hexagonal gas~\cite{sterlingchen}. At long wavelengths
the two-dimensional isothermal model with a common
stress retention predicts a bulk viscosity
$\nu_B=2\theta\nu$ and a sound amplitude decay rate
$(\nu+\nu_B)q^2/2$, where $\nu$ is its shear
viscosity~\cite{sm}.
We probe stress relaxation with an acoustic echo.
At fixed $q$, $\theta$ sets the axis of the streaming
rotation $R$ along $(\sqrt{1+2\theta},0,\sqrt{2-2\theta})$
without changing the angle $\sqrt3\,|q|hc$.
We choose $qhc=2\pi/(3\sqrt3)$ so that three rotations
alone give the identity. At $\theta=1/2$, the two
collisions attenuate the orthogonal combinations
$(N\pm P)/\sqrt2$ once each [Fig.~\ref{fig:echo}(a)].
For equal retentions,
$ R^3=I,\,
 R\mathcal C_b R\mathcal C_b R
 =\op{diag}(b,b,1).$

Density and longitudinal momentum each return
with amplitude $b$. Since streaming alone gives
the identity, the echo provides a direct test
of the relaxation supplied by the hardware.
We measured the normalized response $A$ to
separate $N$ and $P$ preparations with $H=0$.
With pulses and phase corrections fixed, two
$6\uv$ idles reduced $\mu=\op{tr}(A)/2$ from
$0.969$ to $0.819$. The drop of $0.150$
$[0.118,0.182]$ agrees with $0.140$ from independent
calibration [Fig.~\ref{fig:echo}(b)].

The kinetic equation further predicts how this
attenuation can be controlled. 
At $\theta=0$ and $1/2$, the squared stress
projections onto density sum to unity in both
cases, whereas those onto momentum sum to
$1/2$ and unity, respectively
[Fig.~\ref{fig:echo}(a)].
Thus only the momentum return differs between
the two settings to first order in $1-b$.
In a paired reanalysis relative to the phase-only
control, we obtained $d_P=0.0832$ and $d_N=0.0127$.
Their difference $0.071$ $[0.054,0.087]$ agrees
with $0.062$ from the scalar model
[Fig.~\ref{fig:echo}(c)], confirming that the
rotation axis controls the relative attenuation
of the two hydrodynamic variables.
\emph{Summary and outlook.---}
We have demonstrated how a single qubit can simulate
kinetic transport without an ancillary bath
or postselection. Coherent rotations implement
streaming, while decoherence supplies the
collisions. The coherence that survives each
collision makes the shear viscosity programmable.
By changing the rotation axis, we further
controlled the relative attenuation of density
and longitudinal momentum in an acoustic echo.
Itani \emph{et al.}~\cite{itani} suggested using
hardware noise for dissipation in quantum lattice
Boltzmann methods~\cite{wawrzyniaklb,wangqlb,jenningslb}.
Our three-stream model realizes this idea
for a single axial shear Fourier mode of
D2Q9 linearized about rest~\cite{succi,luo}.

More generally, this work strongly suggests \emph{decoherence-assisted
realization of kinetics} (DARK) as a strategy for
hardware--algorithm co-design. For shear flow,
we can read Eq.~\eqref{eq:D} in reverse. Calibration
identifies which qubits and idle durations can
provide a desired range of viscosities. The reversal
probability then selects a value within that range.
For other kinetic equations, one could encode
conserved moments in modes with a common attenuation
and tailor the relative decay rates of the remaining
modes to the collision operator. Error mitigation
and correction could then only target deviations from
the intended collision~\cite{guimaraes,dambalnoise,dambalpartial}.


\emph{AI use disclosure.---}
OpenAI Codex assisted with the derivations,
 hardware calibration code, and data analysis.
\bibliography{refs}
\section*{End Matter}

\lead{Kinetic variables and the hexagonal gas}
Decomposing $z_Z$ into the stationary component
and the two rotating components of $K_\lambda$ gives
\begin{equation}
 \widehat p_0=\frac{\lambda^2z_Z+\lambda z_Y}{d^2},
 \quad
 \widehat p_\pm=\frac{z_Z-\lambda z_Y\pm\ii d z_X}{2d^2}.
 \label{eq:three}
\end{equation}
Their multipliers are $1$ and $\exp(\mp\ii qhcd)$.
The two moments $U=\sum_jp_j$ and $J=\sum_jv_jp_j$
have amplitudes $\widehat U=z_Z$ and $\widehat J=\ii c z_X$.
For $\lambda=\sqrt2$, $3\widehat p_0=2z_Z+\sqrt2 z_Y$.
Thus $Q=(3p_0-2U)/\sqrt2$ has amplitude
$\widehat Q=z_Y$~\cite{dimarcohex,sm}.

For a perturbation $f_v$ odd in the transverse
velocity $v_\perp$, we group the momentum by the
normal velocity $v_n$. Averaging uniformly over
the six velocities gives~\cite{sm}
\begin{equation}
 p_j=\langle v_\perp f_v\mathbf1_{v_n=v_j}\rangle,
 \qquad
 w_j=\frac{\langle v_\perp^2\mathbf1_{v_n=v_j}\rangle}
                 {\langle v_\perp^2\rangle}.
 \label{eq:groups}
\end{equation}
For either orientation $\langle v_\perp^2\rangle=2c^2$.
In this shear sector the linearized equilibrium is
$f_v^{\rm eq}=v_\perp U/(2c^2)$. Taking the same
moments gives $p_j^{\rm eq}=w_jU$, as in
Eq.~\eqref{eq:generalvel}.
For $v_x=\pm c$ the two sums of $v_y^2$ are
both $6c^2$, giving equal weights. For
$v_y=0,\pm\sqrt3c$ the sums of $v_x^2$ are
$8c^2,2c^2,2c^2$, giving $2/3,1/6,1/6$.
Thus the stationary stream carries two thirds
of the equilibrium momentum. The qubit represents
one Fourier mode at a time.

The two Gauss--Hermite rules are exact through
degrees three and five, respectively, for a Maxwellian
of mean zero and variance $c^2$~\cite{shanhe}.
Axial shear in linearized D2Q9 with spacing
$\sqrt3ch$ gives the same three streams~\cite{succi,luo}.

\begin{table}[!b]
\caption{Projected $D(r)$ from zero-angle calibrations on
IBM Chicago at $w=6\uv$. Dashes mark untested settings.}
\label{tab:controls}
\begin{ruledtabular}
\begin{tabular*}{\columnwidth}
{@{\extracolsep{\fill}}lrrrrr@{}}
December & $r=0$ & $1/4$ & $1/2$ & $3/4$ & $1$\\
\hline
16, native & 1.0513 & --- & --- & --- & 0.0838\\
21, native & 1.7778 & 0.9302 & 0.5000 & 0.2616 & 0.1130\\
22, local  & 1.6420 & 0.9015 & 0.5000 & 0.2699 & 0.1238
\end{tabular*}
\end{ruledtabular}
\end{table}

\lead{Viscosity at a finite time step}
On resonance a reversal exchanges the streams.
Removing drag gives the mean step in the aligned frame
\begin{equation}
 p_\eta(x,t+h)=\sum_{\eta'=\pm1}
 \frac{1+\chi\eta\eta'}{2}\,p_{\eta'}(x-\eta'\ell,t).
 \label{eq:step}
\end{equation}
The two Fourier multipliers satisfy
$z^2-(1+\chi)\cos\phi\,z+\chi=0$. For $|\chi|<1$,
the root issuing from unity is
$1-(1+\chi)\phi^2/[2(1-\chi)]+O(\phi^4)$.
Since $-b_w\leq\chi\leq b_w$, we obtain
\begin{equation}
 \frac{c^2h}{2}\tanh\frac{h}{2\tau_P}
 \leq\nu_h(r)\leq
 \frac{c^2h}{2}\coth\frac{h}{2\tau_P}.
 \label{eq:range}
\end{equation}
These bounds apply to a resonant scalar collision.
For Table~\ref{tab:controls} we retain the diagonal
blocks $\op{diag}(1,B)$ of $T/g$, allowing for
precession. This approximation to the measured map
differs from the equilibrium projection $\Pi$.
For the finite-depth predictions we use $T$ in
all $n-1$ gaps. We normalize the measurements by
matched references without projecting the data.

Let $K(\phi)$ be the Bloch matrix of $R_y(-\phi)$
in $(Z,X,Y)$ order. Multiplying both transverse
components by the sign of each rotation gives
the mean gap block $C=\rho B$ for independent
reversals. With $E=\op{diag}(1,C)$ the mean step
just after a rotation is $K(\phi)E$.

For $\|B\|_2<1$ the eigenvalue one at $\phi=0$ is
simple. Write $(1,y^\Tr)^\Tr$ for the slow eigenvector.
Changing the sign of $\phi$ reverses $y$ and leaves
the eigenvalue $\Lambda$ unchanged. The last two rows
give $y=-\phi e+Cy+O(\phi^3)$, with $e=(1,0)^\Tr$.
Thus $y=-\phi(I-C)^{-1}e+O(\phi^3)$. From the first row,
\begin{align*}
 \Lambda&=\cos\phi+\sin\phi\,e^\Tr Cy\\
 &=1-\left[\tfrac12+e^\Tr C(I-C)^{-1}e\right]\phi^2
   +O(\phi^4).
\end{align*}
Expanding the inverse gives Eq.~\eqref{eq:D}.
Each power of $B$ accounts for a return of the
flux and each power of $\rho$ for the sign correlation.
At fixed $\kappa$ the slow mode gives Eq.~\eqref{eq:law}~\cite{sm}.

To calculate the flux, let $x$ be the gain-corrected
$X$ response aligned with the final sign and $F=F_{n,s}$.
Undoing the last rotation gives
$u_{\rm in}=F\cos\phi-x\sin\phi$ and
$x_{\rm in}=F\sin\phi+x\cos\phi$. The incident streams
at the same face have amplitudes
$(u_{\rm in}\pm\ii x_{\rm in})\ee^{\mp\ii\phi/2}/2$.
Their difference times $c$ gives the flux.
Dividing by the gradient at the same face,
$2\ii\sin(\phi/2)u_{\rm in}/\ell$, we obtain~\cite{sm}
\begin{equation}
 D_{\rm face}=-\frac{h}{\ell^2}
 \frac{\widehat J_{\rm face}}{\widehat{\nabla_\ell U}}
 =\frac12-\frac12\cot\frac{\phi}{2}
 \frac{x_{\rm in}}{u_{\rm in}} .
 \label{eq:face}
\end{equation}
Just before streaming the slow mode has
$x_{\rm in}/u_{\rm in}=e^\Tr Cy=-\phi e^\Tr C(I-C)^{-1}e
+O(\phi^3)$. For fixed $\kappa\ne0$ and $r=0,1$,
the projected model thus gives
$D_{\rm face}=D(r)+O_\kappa(n^{-1})$, with the
same coefficient as in Eq.~\eqref{eq:law}.

\lead{A bound for lossless precession}
Precession alone can reduce the flux returned by
the next rotation. How small can the returns for
\emph{both} sign sequences be?

Suppose that after removal of the common decay
each idle leaves $Z$ unchanged and rotates the
transverse plane by the same angle $\vartheta$,
with no coupling between the two. For ideal streaming
the step in the aligned frame is
$M_s=K(\phi)\op{diag}(1,sB)$, where
$B=\mathcal R(\vartheta)$. For constant signs $s=1$.
For alternating signs $s=-1$, so that the phase
increases by $\pi$. With $e_Z=(1,0,0)^\Tr$,
the return is $F^{\rm rot}_{n,s}=e_Z^\Tr M_s^n e_Z$.
The rightmost gap factor leaves $e_Z$ unchanged,
so there are only $n-1$ physical gaps.

Let $2\psi_s$ be the rotation angle of $M_s$ and
$p_\phi=\sin^2(\phi/2)>0$. Only the component of
$e_Z$ perpendicular to the rotation axis contributes
to the loss in the return. Its squared length is
$p_\phi/\sin^2\psi_s$, since $1-F^{\rm rot}_{1,s}=2p_\phi$.
After $n$ rotations we therefore have
\[
 1-F^{\rm rot}_{n,s}=2p_\phi
 \frac{\sin^2(n\psi_s)}{\sin^2\psi_s}.
\]
Now $\op{tr} M_++\op{tr} M_-=2\cos\phi$.
Since $\op{tr} M_s=3-4\sin^2\psi_s$,
$\sin^2\psi_++\sin^2\psi_-=1+p_\phi$.
One of the two denominators is at least
$(1+p_\phi)/2$. Thus, for every phase,
\begin{equation}
 \max_{s=\pm1}F^{\rm rot}_{n,s}
 \geq 1-\frac{4p_\phi}{1+p_\phi}.
 \label{eq:phasebound}
\end{equation}
For $p_\phi=0$ both returns equal one.
At fixed nonzero $\kappa$ the bound tends to one
as $n\to\infty$, precluding two strictly positive
limiting diffusivities.

We can test Eq.~\eqref{eq:phasebound} at a single depth.
For $n=16$ and $\kappa=1$, we have $\phi=0.25$
and the lower bound is $0.93878$.
With native idles on December 21 we measured
$0.1772$ and $0.8916$ [Fig.~\ref{fig:signs}(a)].
In an exploratory comparison the one-sided upper
limits were $0.19221$ and $0.90589$, with nominal
simultaneous coverage of at least 95\%~\cite{sm}.
Even the larger limit falls short by $0.03288$.
Thus no common fixed phase accounts for both returns
under these assumptions. A distribution of lossless
phases can itself give a contracting average.

\lead{Acoustic streaming and relaxation}
Put $a=1+2\theta$, $0\leq\theta<1$, so that
$c_s^2=(3-a)c^2$. For a Fourier mode along $y$
we use the density $m$, momentum $j_y$ and
second moment $M_{yy}$ to define
\[
 N=m,\quad P=\frac{j_y}{\ii c_s},\quad
 H=\sqrt{\frac{3-a}{a}}\left(m-\frac{M_{yy}}{c_s^2}\right).
\]
With wave and tilt signs $\sigma,\eta$, respectively,
we identify $(N,P,H)$ with $(z_Z,\sigma z_Y,-\eta z_X)$.
Since $v_y^3=3c^2v_y$, the three streaming equations
close~\cite{sm}.
In these coordinates streaming gives $R=\exp(qhc\,G_\theta)$,
\begin{equation}
 G_\theta=\begin{pmatrix}
 0&\sqrt{3-a}&0\\
 -\sqrt{3-a}&0&\sqrt a\\
 0&-\sqrt a&0
 \end{pmatrix}.
 \label{eq:acgenerator}
\end{equation}
Here $R$ has rotation angle of magnitude $\sqrt3\,|q|hc$.

Let $T$ now denote the separately calibrated acoustic
gap. With ideal changes of basis, averaging over
Pauli conjugations removes the off-diagonal entries.
For half the choices a quarter turn about $X$
interchanges the $Z$ and $Y$ axes up to signs.
Both gains then equal $g_{\rm ac}=(T_{ZZ}+T_{YY})/2$
on average. Dividing by $g_{\rm ac}$ leaves a stress
retention $b=T_{XX}/g_{\rm ac}$. For Fig.~\ref{fig:echo}(b)
we use the independently calibrated maps in the order
in which the gates and idles occur~\cite{sm}.

Since $G_\theta^3=-3G_\theta$, at the echo
$R=I+(G_\theta+G_\theta^2)/2$. The rotations
following the two collisions carry the stress direction
$e_H$ into $R^2e_H$ and $Re_H$. Their projections
onto the $(N,P)$ plane are
$(\sqrt{a(3-a)}/2,\mp\sqrt a/2)$.
The density component reaches $3/4$ at $\theta=1/4$
and equals $1/\sqrt2$ at $\theta=0$ and $1/2$.
To first order in $1-b$ the loss in each return is
$1-b$ times the sum of the squares of the corresponding
components~\cite{sm}.

For Fig.~\ref{fig:echo}(c) we use the full product
of the rotations and scalar collisions.
Let $A_\theta(b)$ be the $(N,P)$ block of
$R\mathcal C_bR\mathcal C_bR$. At $\theta=1/2$,
$A_{1/2}(b)=bI$. For the idle and phase-only
retentions $b_i$ and $b_p>0$, respectively, we obtain
$L_\theta=A_\theta(b_i)A_\theta(b_p)^{-1}$.
Writing $d_j=[L_0-L_{1/2}]_{jj}$ gives
\[
 d_P-d_N=\frac{(b_p-b_i)(b_p+b_i+2b_ib_p)}
                    {1+2b_p+5b_p^2}.
\]
With $b_i\simeq0.82966$ and $b_p\simeq0.96862$
we predict $0.062$.

At long wavelengths suppose all nonequilibrium
moments of the isothermal gas have the same
retention $\chi$, $|\chi|<1$. The shear viscosity
is $\nu=c^2h(1+\chi)/[2(1-\chi)]$. Subtracting
$c_s^2$ times the continuity equation from the
second moment equation leaves the streaming term
$(3c^2-c_s^2)\partial_y j_y$. The longitudinal
coefficient is therefore $(3c^2-c_s^2)\nu/c^2
=(1+2\theta)\nu$~\cite{sm}. In two dimensions
this coefficient is $\nu+\nu_B$. Thus
$\nu_B=2\theta\nu$, and the sound amplitude decays
at rate $(\nu+\nu_B)q^2/2$ to leading order.
Varying $\theta$ also changes $c_s$. The echo tests
how stress relaxation redistributes attenuation
at finite wave number.

\end{document}


\renewcommand{\theequation}{S\arabic{equation}}
\renewcommand{\thetable}{S\Roman{table}}
\renewcommand{\thefigure}{S\arabic{figure}}
\renewcommand{\thepage}{S\arabic{page}}
\title{Supplemental Material for\texorpdfstring{\\}{ }\LetterTitle}
\authorlist
\date{December 25, 2026}
\maketitle
\lead{Guide to the calculations}
For Figs.~1 and 2 of the Letter we first derive the
kinetic step and compare its predictions with the
December~16 scan (p.~\pageref{app:measure},
Table~\ref{tab:grid}). The projected viscosity follows
from the slow mode on p.~\pageref{app:slow}.

For Fig.~3(a,b) we compare the native idles of
December~21 (Table~\ref{tab:returns}) with the local
randomization of December~22 (Table~\ref{tab:local}).
We test the bound for lossless precession,
Eq.~\eqref{eq:max}, on p.~\pageref{sm:phase-test}.
The full transfer matrix is treated on p.~\pageref{app:full}.
The flux measurements in Fig.~3(c) are given in
Table~\ref{tab:facescan}. We invert the viscosity
formula in Table~\ref{tab:inverse}.

The two shear directions and the tilted rotations
are treated on pp.~\pageref{sm:tilt}--\pageref{sm:tilt-end}.
For Fig.~4 we derive the acoustic echo on
p.~\pageref{sm:ac-echo}. Table~\ref{sm:ac-tests} compares
the four-rotation stress measurement (A) and the
three-rotation echo (B) with calibration.
We derive the long-wave sound equations on
pp.~\pageref{sm:ac-limit}--\pageref{sm:ac-end}.
We give the multidimensional extensions and the
stress memory on pp.~\pageref{app:embedding}--\pageref{app:directions-end}.

\section{From a noisy qubit to a kinetic step}
\label{app:cell}
To identify the part of the qubit relaxation that gives rise
to viscosity, we first consider an ideal idle interval.
For the finite-depth predictions we use the measured
transfer matrix.

\lead{Reference dynamics}
In device time $t_d$ a Markovian qubit in a rotating frame
obeys the familiar master equation~\cite{gks,lindblad,ithier,shirizly}
\begin{align}
 \frac{\dd\varrho}{\dd t_d}
={}&-\ii[\delta Z/2,\varrho]
+\sum_{\eta=\pm}\Gamma_\eta\Diss[\sigma_\eta]\varrho
+\frac{\Gamma_\phi}{2}\Diss[Z]\varrho,\label{eq:gksl}\\[-2pt]
 \Diss[A]\varrho={}&A\varrho A^\dagger
-\tfrac12\{A^\dagger A,\varrho\}.\nonumber
\end{align}
Here $\delta$ is the detuning. The matrices $X,Y,Z$ denote Pauli operators. We take $\sigma_-=|0\rangle\langle1|$
and $\sigma_+=\sigma_-^\dagger$. Put $\Gamma_1=\Gamma_++\Gamma_-$
and $\Gamma_2=\Gamma_1/2+\Gamma_\phi$. To include the intended
rotation, add $-\beta Y/2$ to the Hamiltonian. For a single
preparation, taking traces against the Pauli matrices gives
\begin{align*}
 \partial_{t_d}\langle Z\rangle
 &=\beta\langle X\rangle-\Gamma_1\langle Z\rangle
   +\Gamma_--\Gamma_+,\\
 \partial_{t_d}\langle X\rangle
 &=-\beta\langle Z\rangle-\Gamma_2\langle X\rangle
   -\delta\langle Y\rangle,\\
 \partial_{t_d}\langle Y\rangle
 &=\delta\langle X\rangle-\Gamma_2\langle Y\rangle .
\end{align*}
Let $z$ be half the difference of the Bloch vectors for
opposite preparations in $(Z,X,Y)$ order. The term
$\Gamma_--\Gamma_+$ cancels. More generally, any common
affine map $r\mapsto Tr+d$ gives $z\mapsto Tz$.
Solving with $\beta=0$ for a wait $w$ and factoring out the
longitudinal decay, we obtain
\begin{align}
 z(w)&=g\,\op{diag}(1,B_0)z(0),\quad g=\ee^{-\Gamma_1w},
 \nonumber\\
 B_0&=\ee^{-(\Gamma_2-\Gamma_1)w}
 \begin{pmatrix}\cos\delta w&-\sin\delta w\\
                 \sin\delta w&\cos\delta w\end{pmatrix}.
 \label{eq:idle}
\end{align}
The rates $\Gamma_+$ and $\Gamma_-$ enter
Eq.~\eqref{eq:idle} only through their sum. Thus the
linear response at one idle duration does not determine
the three microscopic rates separately.
The flux contracts relative to the momentum only
when $\Gamma_\phi>\Gamma_1/2$. Amplitude damping alone
makes the transverse components decay \emph{more slowly} than
the longitudinal signal. A large gate infidelity by itself
therefore gives no criterion for a useful collision.

\lead{The measured transfer}
The experimental sequence also includes the pulses used
to implement a rotation. To include their effect in the
calibration, we use the same pulses at zero angle followed
by the programmed wait. We refer to this sequence as a
zero-angle cell. Let $S$ denote the response matrix for
opposite preparations without a cell and let $M_m$ be the
response after $m$ zero-angle cells. We define
\begin{equation}
 T=M_1 S^{-1},\quad g=T_{ZZ},\quad
 B=\frac1g\begin{pmatrix}T_{XX}&T_{XY}\\T_{YX}&T_{YY}\end{pmatrix}.
 \label{eq:T}
\end{equation}
The measured counterpart $B$ of $B_0$ allows the two transverse components
to relax at different rates. Iterating the measured matrix
assumes that the same map applies to each successive cell.
We test this assumption by repeating the zero-angle cell
independently of the shear measurement.

\lead{Kinetic variables and the two time scales}
Write the real shear as $U=\mathrm{Re}(\widehat U\ee^{\ii qx})$
and use the same convention for $P$ and $R$. A unit cosine
then has $\widehat U=1$. We identify $z$ with
$(\widehat U,-\ii\widehat P,-\ii\widehat R)^\Tr$.
Here $J=cP$ is the momentum flux.
For speed $c=\ell/h$ the rotation contributes $cq$ in
simulated time. The wait contributes $\alpha=\Gamma_1w/h$
and the relative stress matrix
\begin{equation*}
 A=\frac wh\begin{pmatrix}\gamma&\delta\\-\delta&\gamma\end{pmatrix},
 \qquad \gamma=\Gamma_2-\Gamma_1 .
 \tag{S3a}\label{eq:rates}
\end{equation*}
With $W=(P,R)^\Tr$ and $e=(1,0)^\Tr$ the sum gives
\begin{align*}
 (\partial_t+\alpha)\widehat U&=-\ii cq\widehat P,\\
 (\partial_t+\alpha)\widehat W&=-\ii cq e\widehat U-A\widehat W .
\end{align*}
In the absence of collisions and drag, adding and subtracting
the first two scalar equations gives the factors
$\exp(\mp\ii q\ell)$ for $\widehat p_\pm$ over a step $h$.
For the sum of the two generators in physical space,
the equations for $p_\eta=(U+\eta P)/2$ and $R$ are
\begin{align*}
 (\partial_t+\eta c\partial_x+\alpha)p_\eta
 &=\frac{A_{11}}2\sum_{\eta'=\pm1}(p_{\eta'}-p_\eta)
   -\frac{\eta A_{12}}2R,\\
 (\partial_t+\alpha)R&=-A_{21}P-A_{22}R.
\end{align*}
The sum of the two collision terms vanishes. Their
first velocity moment is $-c(A_{11}P+A_{12}R)$.
Thus the stress $R$ stored locally can contribute
to the flux when the qubit is detuned. On resonance
$R$ decouples and the first moment reduces to
$-cP/\tau_P$, where $\tau_P=1/A_{11}$ for $A_{11}>0$.
We now put $c=a/\eps$, $A=L/\eps^2$ and take
$\alpha=O(1)$. In physical space we obtain
\begin{align}
 (\partial_t+\alpha)U&=-\frac a\eps\,\partial_x P,\nonumber\\
 (\partial_t+\alpha)W&=-\frac a\eps\,e\,\partial_x U
                       -\frac{1}{\eps^2}LW .
 \label{eq:kin}
\end{align}
Here $t$ is simulated time, $a$ a velocity scale and $\eps$
the ratio of kinetic to macroscopic length scales.
Recombining the two translated amplitudes gives the rotation
\begin{equation}
 K(\phi)=\begin{pmatrix}
 \cos\phi&\sin\phi&0\\-\sin\phi&\cos\phi&0\\0&0&1
 \end{pmatrix},
 \qquad \phi=q\ell,\quad \ell=ah/\eps .
 \label{eq:K}
\end{equation}
We now match the evolution during the ideal wait in
Eq.~\eqref{eq:idle} to the collision and drag over one
step in simulated time. This gives $\alpha h=\Gamma_1w$,
$\tau=h/\eps^2$ and $B_0=\exp(-\tau L)$, with
\begin{equation}
 L=\begin{pmatrix}\gamma_*&\Omega\\-\Omega&\gamma_*\end{pmatrix},
 \qquad \tau(\gamma_*,\Omega)=w(\Gamma_2-\Gamma_1,\delta).
 \label{eq:ideal}
\end{equation}
In the ideal constant-sign sequence let $\mathsf J=K'(0)$ and
$H_0=\op{diag}(\alpha,\alpha I_2+A)$. A rotation followed by
a wait gives $\exp(-hH_0)\exp(hcq\mathsf J)$. The continuous equation
gives $\exp[h(cq\mathsf J-H_0)]$. The two maps can differ even for a
perfectly reproducible idle. For $\gamma_*>0$ the continuous equation
has shear viscosity $\nu_0=a^2\gamma_*/(\gamma_*^2+\Omega^2)$.
On resonance $\nu_0=c^2\tau_P$. For the finite step we
can use the measured matrix
directly, without taking a logarithm of $T$ or of $B$.

\lead{Finite prediction}
Let $\phi_j=\sigma s^j\phi$ for $j=0,\ldots,n-1$, with
$\sigma=\pm1$ the initial sign and $s=\pm1$ selecting constant
or alternating rotations. Write $K_j=K(\phi_j)$,
$e_Z=(1,0,0)^\Tr$ and $\kappa=\sqrt n\,\phi$. Averaging over
the initial sign and dividing by the response to the
zero-angle sequence of the same depth, we obtain
\begin{equation}
 F^{\rm kin}_{n,s}=
 \frac{\sum_{\sigma=\pm1} e_Z^\Tr K_{n-1}T\cdots T K_0 e_Z}
 {2e_Z^\Tr T^{n-1} e_Z}.
 \label{eq:finite}
\end{equation}
The product contains $n-1$ waits since the sequence ends
with a rotation, which the model treats as ideal.
For two rotations, the terms linear in $T_{ZX}$ and
$T_{XZ}$ change sign with $\sigma$ and cancel, giving
$F^{\rm kin}_{2,s}=\cos^2\phi-sB_{11}\sin^2\phi$. At larger
depths the full prediction retains all nine matrix entries.
The denominator of Eq.~\eqref{eq:finite} is computed from
the same model as the numerator. For the block projection
the common factor is $g^{n-1}$. In the experiment we instead
measure the zero-angle response at each depth.

\section{December 16 measurements and model checks}
\label{app:measure}
\begin{figure*}[t]
\centering
\includegraphics[width=\textwidth]{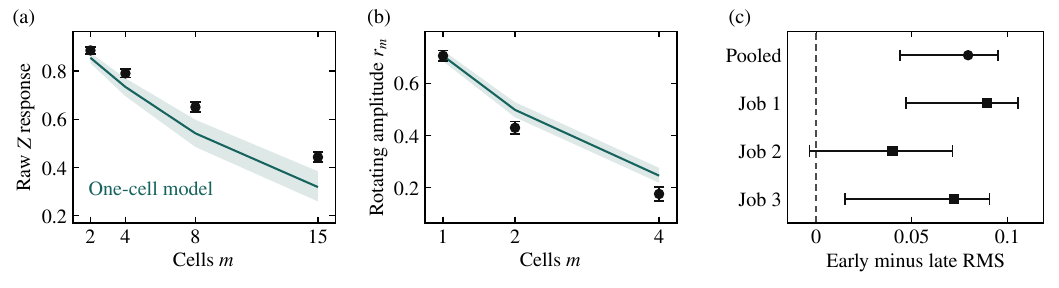}
\caption{\textbf{Control experiments and block sensitivity.}
(a) Raw longitudinal response after $m$ zero-angle cells.
(b) Relative amplitude of the rotating part of the flux block.
We use the response to one cell to predict the response to
repeated cells. In (a,b) points show measurements and curves
show predictions. Bars and bands give pointwise 95\% counting
intervals conditional on the three jobs.
(c) RMS distance to the diffusion law at the smaller depths
minus that at the larger depths. The first row uses a common
calibration for all jobs. The remaining rows use a separate
calibration for each job and are exploratory. Positive values
indicate closer agreement at the larger depths. The interval
for the second job includes zero.}
\label{fig:checks}
\end{figure*}

\lead{Acquisition}
On 16 December 2026 we ran three randomized jobs on the same qubit
of IBM Chicago, with 768 shots per circuit. Each job constituted
one block and contained 76
calibration and repetition circuits, 10 matched references,
10 controls without waits and 120 driven circuits. The latter
included 16 measurements of the odd $X$ response, as well as
extra repetitions for both signs at $n=16$, $\kappa=1$.
We also repeated the matched reference at 16 kicks.
The grid used $n=2,4,8,16$ and $\kappa=0.65,1,1.35$.
The three blocks totaled 648 circuits and $497\,664$ shots.
An earlier feasibility run on the same device used three blocks
of 152 circuits, with 512 shots per circuit, for a further
233\,472 shots. It did not measure
the driven 16-kick endpoint.

Each kick used two 32-ns pulses and virtual $Z$ rotations.
In chronological order the gates were $R_z(0)$, $\sqrt X$,
$R_z(\pi-\phi_j)$, $\sqrt X$ and $R_z(-\pi)$. This gives
$R_y(-\phi_j)$ up to an overall phase. The programmed delay of $6\uv$ was
1500 clock units of 4 ns. Dynamical decoupling, gate twirling
and measurement twirling were disabled. The repetition delay
was $1\uv$. The saved schedule records agreed with the requested
pulse and wait timing, including 3522 scan waits. Timing checks
cannot establish analog phase or amplitude accuracy.

At fixed absolute precision, division by the
zero-angle amplitude $A_0$ can increase the number of
shots by a factor of order $A_0^{-2}$. Indeed, if
$F=A/A_0$, the first variation is
$(\delta A-F\delta A_0)/A_0$. For bounded $F$ the
two sample means each have counting variance of order
$1/N$ or less for $N$ shots. This estimate presumes
the reference is resolved.

\lead{Estimators}
From the counts for outcomes 0 and 1 we compute the sample
mean $\bar A=(N_0-N_1)/(N_0+N_1)$ in the selected measurement
basis. To obtain the response matrix entry $M_{ab}$, we take
half the difference of $\bar A$ for preparations along $+b$
and $-b$, with readout along $a$. We used all shots without
readout inversion. The calibration for the scan gave
\begin{equation}
 T=\begin{pmatrix}
 .9262&-.0259& .0104\\
 .0005& .5935& .3385\\
 -.0345&-.2921& .5520
 \end{pmatrix}.
\end{equation}
In particular, Eq.~\eqref{eq:T} gives
\begin{equation*}
 g=0.9262,\qquad B=
 \begin{pmatrix}0.6407&0.3655\\-0.3154&0.5960\end{pmatrix}.
 \tag{S8a}\label{eq:measuredB}
\end{equation*}
Thus $\|B\|_2=0.739$ $[0.710,0.772]$.
The no-pulse calibration includes $S_{XY}=-0.114$ and
$S_{YX}=0.092$. Forming $T=M_1S^{-1}$ estimates transfer in
the measurement frame under stable preparation and readout.
It cannot identify an unknown change of basis. Applying the ideal
$K$ in that frame assumes aligned axes and angle-independent
errors following the driven kicks. We imposed no projection
onto a completely positive channel.

For each initial kick sign let $A_\sigma$ denote the
difference signal along $Z$ obtained from the two opposite
preparations. For the reference $A_0$ we use the same $n$
and set $\phi_j=0$ for all kicks. We average repeats and
blocks before forming $F_{n,s}=(A_++A_-)/(2A_0)$.
The two primary numerators were $0.1618$ and $0.4028$,
with common $A_0=0.4386$ $[0.4249,0.4531]$.
To examine the $X$ response, we take the part that is odd
in $\sigma$ and multiply by $S_{ZZ}/S_{XX}$ after division by $A_0$.
At $n=8$, $\kappa=1$, its constant-sign value was $-0.187$
versus $-0.118$ predicted, a difference of $-0.069$
$[-0.106,-0.032]$ (pointwise, 3000 draws). At $n=16$
the corresponding values were $-0.155$ and $-0.135$.
Below we use the same counts to reconstruct the current
and give simultaneous intervals in a separate analysis.

\lead{Comparison rules}
We computed $T$ using only $S$ and $M_1$. Although we
collected the calibration and transport data in the same
jobs, the prediction code excluded the transport histograms.
There was no external preregistration or blinding. Among
other checks, the design required a predicted decrease in
the root-mean-square (RMS) distance to the diffusion law
above $0.035$ and a predicted absolute sign contrast above
$0.18$. The comparisons are conditional on these criteria
being met.

\begin{table}[!t]
\caption{Prespecified endpoint comparisons at $\kappa=1$,
$n=16$. Errors are data minus model. The first five comparisons
require the entire interval inside $(-0.10,0.10)$. The last
three require exclusion of zero. $\Delta=F_{n,-}-F_{n,+}$.}
\label{tab:errors}
\small
\begin{ruledtabular}
\begin{tabular}{llrr}
Signal & Prediction & Error & 95\% interval\\
\hline
$F_{n,+}$ & Kinetic & $+0.027$ & $[-0.037,0.075]$\\
$F_{n,-}$ & Kinetic & $+0.013$ & $[-0.027,0.054]$\\
$F_{n,+}$ & Diffusion & $+0.019$ & $[-0.038,0.074]$\\
$F_{n,-}$ & Diffusion & $-0.001$ & $[-0.042,0.039]$\\
$\Delta$ & Kinetic & $-0.014$ & $[-0.073,0.062]$\\
$\Delta$ & Phase only & $+0.183$ & $[0.145,0.240]$\\
$\Delta$ & Erasure & $+0.549$ & $[0.508,0.594]$\\
$\Delta$ & Coherent & $-1.104$ & $[-1.146,-1.059]$\\
\end{tabular}
\end{ruledtabular}
\end{table}

\begin{figure}[t]
\centering
\includegraphics[width=\columnwidth]{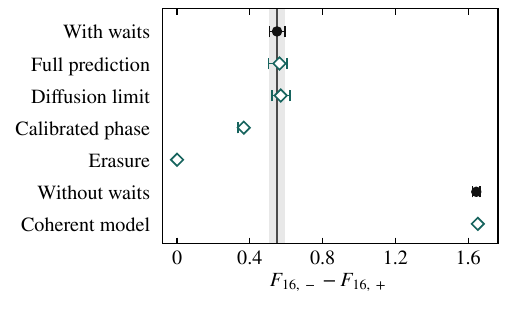}
\caption{\textbf{Which process accounts for the sign contrast?}
December 16, $n=16$, $\kappa=1$. Circles give measured
differences between alternating and constant signs with
and without waits. The line and shading mark the result
with waits and its interval. Diamonds give predicted
contrasts. The phase model retains the calibrated angle
and removes transverse damping. Intervals are pointwise
95\% conditional on the acquisitions. Erasure and the
ideal coherent model are deterministic.}
\label{fig:contrast}
\end{figure}

For the prespecified phase comparison, we replace $B$ by
its nearest proper rotation and omit off-block mixing.
For $B=I$ the returns are $\cos(\kappa\sqrt n)$ and 1 for
constant and alternating signs at even $n$. Erasure sets $B=0$.
Removing the physical waits at the primary endpoint gave
$-0.6486$ and $0.9966$, compared with $\cos4$ and 1.
The contrast computed before rounding is $1.6453$
$[1.6251,1.6656]$. This descriptive interval uses the
same resampling procedure with a shared no-wait reference.
Thus the comparisons in Table~\ref{tab:errors} and
Fig.~\ref{fig:contrast} distinguish
the specified alternatives. Other microscopic noise processes
can have the same response.

For each of 3000 resamples, we drew binomial counts using
the empirical frequency of each circuit in each fixed job.
To preserve the dependence among quantities that share a
reference or calibration entry, we used the same draw
wherever that entry appeared. We recomputed the matrices,
predictions, ratios and RMS decrease for each draw. The
resulting pointwise intervals, given by the 2.5th and 97.5th
percentiles, include counting uncertainty in the calibration.
They do not cover preparation
bias, uncontrolled temporal variation or model error. The
subgroup and signed-bias diagnostics below are exploratory.

\begin{table*}[t]
\caption{\textbf{December 16 wavelength and depth scan.}
For each sign sequence we give the measured normalized return $F$
with its pointwise 95\% interval, the full and projected finite
predictions, and the limit $\exp(-D_s\kappa^2)$. All entries
use the December 16 calibration and counts. The zero-angle
reference is shared across signs and wave numbers at each depth.}
\label{tab:grid}
\small
\begin{ruledtabular}
\setlength{\tabcolsep}{3pt}
\begin{tabular}{cr rcrrr rcrrr}
& & \multicolumn{5}{c}{Constant signs} & \multicolumn{5}{c}{Alternating signs}\\
\cline{3-7}\cline{8-12}
$\kappa$ & $n$ & $F$ & Interval & Full & Projected & Limit &
$F$ & Interval & Full & Projected & Limit\\\hline
0.65 & 2 & $0.7082$ & $[0.6903,0.7261]$ & $0.6771$ & $0.6771$ & $0.6414$ & $0.9366$ & $[0.9215,0.9521]$ & $0.9293$ & $0.9293$ & $0.9652$ \\
0.65 & 4 & $0.6352$ & $[0.6117,0.6581]$ & $0.5792$ & $0.5790$ & $0.6414$ & $0.9307$ & $[0.9089,0.9537]$ & $0.9366$ & $0.9366$ & $0.9652$ \\
0.65 & 8 & $0.6459$ & $[0.6140,0.6782]$ & $0.6017$ & $0.6003$ & $0.6414$ & $0.9638$ & $[0.9303,0.9990]$ & $0.9516$ & $0.9517$ & $0.9652$ \\
0.65 & 16 & $0.6472$ & $[0.6012,0.6957]$ & $0.6308$ & $0.6294$ & $0.6414$ & $0.9748$ & $[0.9286,1.0224]$ & $0.9587$ & $0.9587$ & $0.9652$ \\\hline
1 & 2 & $0.3144$ & $[0.2923,0.3355]$ & $0.3076$ & $0.3076$ & $0.3495$ & $0.8311$ & $[0.8147,0.8477]$ & $0.8484$ & $0.8484$ & $0.9196$ \\
1 & 4 & $0.2387$ & $[0.2145,0.2625]$ & $0.1750$ & $0.1748$ & $0.3495$ & $0.8587$ & $[0.8363,0.8821]$ & $0.8571$ & $0.8572$ & $0.9196$ \\
1 & 8 & $0.3393$ & $[0.3095,0.3706]$ & $0.2977$ & $0.2957$ & $0.3495$ & $0.9104$ & $[0.8771,0.9454]$ & $0.8895$ & $0.8897$ & $0.9196$ \\
1 & 16 & $0.3689$ & $[0.3356,0.4017]$ & $0.3419$ & $0.3404$ & $0.3495$ & $0.9184$ & $[0.8790,0.9576]$ & $0.9051$ & $0.9053$ & $0.9196$ \\\hline
1.35 & 2 & $-0.0395$ & $[-0.0620,-0.0172]$ & $-0.0927$ & $-0.0927$ & $0.1472$ & $0.7425$ & $[0.7248,0.7613]$ & $0.7607$ & $0.7607$ & $0.8584$ \\
1.35 & 4 & $-0.0654$ & $[-0.0896,-0.0410]$ & $-0.1389$ & $-0.1393$ & $0.1472$ & $0.7487$ & $[0.7257,0.7716]$ & $0.7571$ & $0.7572$ & $0.8584$ \\
1.35 & 8 & $0.1753$ & $[0.1445,0.2047]$ & $0.1445$ & $0.1431$ & $0.1472$ & $0.8037$ & $[0.7716,0.8367]$ & $0.8082$ & $0.8085$ & $0.8584$ \\
1.35 & 16 & $0.2073$ & $[0.1630,0.2529]$ & $0.1508$ & $0.1498$ & $0.1472$ & $0.8278$ & $[0.7836,0.8732]$ & $0.8344$ & $0.8347$ & $0.8584$\space\space
\end{tabular}
\end{ruledtabular}
\end{table*}

\lead{Approach to the diffusion law}
Table~\ref{tab:grid} gives the data in Fig.~2 of the Letter.
For a set $J$ of depths we define the RMS distance to the
diffusion law by
\begin{equation}
 E_J^2=\frac{1}{6|J|}\sum_{n\in J}\sum_{s,\kappa}
 \left[F_{n,s}(\kappa)-\exp(-D_s\kappa^2)\right]^2 ,
 \label{eq:rms}
\end{equation}
where the inner sum covers the two sequences and three scaled
wave numbers. In increasing order of depth the single-depth
distances were $0.1022$, $0.1114$, $0.0258$ and $0.0290$.
Pooling depths gave $E_{\{2,4\}}=0.1069$ and
$E_{\{8,16\}}=0.027451$. Substitution of the kinetic predictions
for $F_{n,s}$ gives $0.1315$ and $0.0272$. The decrease in
the data was $0.0794$ $[0.0440,0.0951]$. At the largest
two-kick angle $\phi=1.35/\sqrt2$, the constant-sign model
gave $-0.093$ versus $-0.039$ measured. The residual computed
before rounding was $+0.053$ $[0.024,0.082]$.

\lead{An apparent viscosity at finite depth}
For a single diffusive mode one could determine
$D$ from $D_{\rm app}=-\log F/\kappa^2$. For example,
the two amplitudes at $n=16$, $\kappa=1$ give
$D_{\rm app,+}=0.997$ and $D_{\rm app,-}=0.085$.
If the two modes obeyed the limiting law exactly,
the ratio would be independent of $\kappa$. Using the
central values in Table~\ref{tab:grid} at $\kappa=0.65,1,1.35$
we find ratios of about $17.0,11.7,8.3$, respectively.
The logarithm is not even real for the negative amplitudes
at $\kappa=1.35$ and $n=2,4$. These ratios illustrate the
sensitivity of the conversion. They do not establish a
wavelength dependence of the viscosity. In particular,
when $F$ is near one, a small error in the common reference
can give a large relative error in $D_{\rm app}$.
We therefore compare amplitudes at each depth and
determine the limiting coefficients from calibration.

\lead{Repetition and drift}
We first check whether iterating the calibrated transfer
matrix accounts for the response to repeated zero-angle
cells. The model predicts $M_m=T^m S$. To measure the
amplitude of the rotating part of the transverse response
relative to the longitudinal response, we set $C_m=M_m S^{-1}$
and define
\begin{equation}
 r_m=\frac{\sqrt{(C_{m,XX}+C_{m,YY})^2+
                 (C_{m,XY}-C_{m,YX})^2}}{2C_{m,ZZ}} .
\end{equation}
At two and four cells $r_m$ was $0.430$ and $0.176$,
compared with $0.499$ and $0.246$ from $T^m$
[Fig.~\ref{fig:checks}]. The raw longitudinal response at 15 cells was $0.443$ versus $0.319$ predicted. The excess
was $0.1240$ $[0.0545,0.1872]$. The independently measured
16-kick zero-angle control differed from this 15-cell signal by
$-0.004$ $[-0.029,0.020]$. All 20 components passed the
prespecified discrepancy screen, which required absolute
point errors below $0.115$ at two and four cells or $0.16$
at eight and fifteen cells, and below $4.5$ standard errors
with an error floor of $0.004$. Six individual 95\% intervals
nevertheless excluded zero.

The mean of the twelve constant-sign residuals against the
finite prediction was $+0.0417$ $[0.0091,0.0712]$. Since the
residuals share controls, their signs are dependent. With alternating signs
the corresponding mean was $+0.0009$ $[-0.0145,0.0168]$.
Removing any one $\kappa$ left a positive RMS decrease with
pointwise interval excluding zero. Individual job contrasts were
$0.523$, $0.511$ and $0.625$, compared with job-specific predictions
$0.444$, $0.497$ and $0.512$. Raising the pooled matrix to a power
and averaging predictions from three separately estimated
matrices give different results.

Finally, we compare the rotations during a zero-angle cell
in the feasibility run and the December 16 scan. We compute the angle as the principal argument
of $(T_{XX}+T_{YY})+\ii(T_{YX}-T_{XY})$, consistent with
Eq.~\eqref{eq:ideal}.
The angle changed from $-41.3^\circ$ in the feasibility run
to $-28.8^\circ$ in the scan. The respective 95\% intervals were $[-43.6,-38.9]^\circ$
and $[-30.8,-26.7]^\circ$. Both device snapshots reported the
same lifetime proxies, $T_1=200.52\uv$ and $T_2=16.20\uv$.
The earlier calibration predicted $\Delta=0.343$ at the
primary endpoint. The later measurement exceeded it by
$+0.207$ $[0.148,0.289]$. Neither the timing records nor
this comparison identifies the source of the variation.

Temporal fluctuations in qubit coherence are a known source
of calibration uncertainty~\cite{burnett}. These two acquisitions cannot
distinguish a drift from fluctuations on shorter time scales.


\lead{Computational methods}
OpenAI Codex assisted with the analysis code and figure
generation. Checks included reconstruction from archived
counts, direct summation over sign histories, comparison
with the discrete momentum balance and independent
calculations of the transport coefficients.

\section{The slow mode of a sequence of kicks}
\label{app:slow}

\begin{table}[t]
\caption{From circuit parameters to fluid quantities.
We set the length $\ell$ and time $h$ in simulated units.
The entries for $\tau_P$ and the phase refer to the ideal
wait. The drag is nominal in the projected model.}
\label{tab:tune}
\begin{ruledtabular}
\renewcommand{\arraystretch}{1.17}
\begin{tabular*}{\columnwidth}{@{\extracolsep{\fill}}ll@{}}
Quantity & Relation\\
\hline
Kinematic viscosity & $\nu=(\ell^2/h)D(r)$\\
Nominal drag & $\alpha=-\log(g)/h$\\
Stress time on resonance & $\tau_P=h/(\gamma w)$\\
Stress rotation & $\vartheta=\delta w$\\
Screening length, $\alpha>0$ & $L_B=\sqrt{\nu/\alpha}$\\
Wave number & $|q|=|\phi|/\ell$\\
Observation time & $t=nh$\\
Launch & Initial amplitude of $U$\\
\end{tabular*}
\end{ruledtabular}
\end{table}

To compare the two sequences, we first write each as a
repetition of a single step. Let $C=sB$ and $E=\op{diag}(1,C)$.
In the projected calculation,
conjugation by $\op{diag}(1,-I_2)$ reverses a kick and leaves the
collision unchanged. Multiplying both flux coordinates by
$\sigma s^j$ immediately before kick $j$ makes all kicks equal.
In this frame the flux block between kicks becomes $sB$.
Indeed, if $D_j=\op{diag}(1,\sigma s^j I_2)$, then
$D_jK_jD_j=K(\phi)$ and
$D_{j+1}\op{diag}(1,B)D_j=E$.

To see the effect on neighboring layers, write $p_\eta^k$
for the signed amplitudes just before kick $k$, in this frame
and with the common attenuation divided out. Inverting the
Fourier multipliers of the streaming step gives
\begin{align*}
 p_\eta^*(x)&=p_\eta^k(x-\eta\ell),\qquad R^*(x)=R^k(x),\\
 U^{k+1}&=p_+^*+p_-^*,\qquad P^*=p_+^*-p_-^*,\\
 W^{k+1}&=C(P^*,R^*)^\Tr,\qquad
 p_\eta^{k+1}=(U^{k+1}+\eta P^{k+1})/2 .
\end{align*}
In particular, during one step $p_+^k(x)$ passes to the
right of the face at $x+\ell/2$ and $p_-^k(x+\ell)$ passes
to its left. With $c=\ell/h$ the exact momentum balance is
\begin{align*}
 J^k(x+\ell/2)&=c[p_+^k(x)-p_-^k(x+\ell)],\\
 \frac{U^{k+1}(x)-U^k(x)}h
 &=-\frac{J^k(x+\ell/2)-J^k(x-\ell/2)}{\ell}.
\end{align*}
Even if the collision erases $P$ after each step,
$J^k(x+\ell/2)=c[U^k(x)-U^k(x+\ell)]/2$. This discrete
flux explains the residual diffusivity $\ell^2/(2h)$.

In Fourier space the update just derived is $EK(\phi)$.
For either initial sign the normalized signal is exactly
\begin{equation}
 F^{\rm proj}_{n,s}=e_Z^\Tr [E K(\phi)]^n e_Z
                  =e_Z^\Tr [K(\phi) E]^n e_Z .
 \label{eq:product}
\end{equation}
Here $\phi=\kappa/\sqrt n$. The equality follows from
$Ee_Z=e_Z$ and $e_Z^\Tr E=e_Z^\Tr$. Neither convention
adds a physical wait. We use $K(\phi)E$ below to describe
the state immediately after a rotation.

For $\|B\|_2<1$ the eigenvalue one is simple and isolated at
$\phi=0$. We normalize the corresponding analytic right
eigenvector to $(1,y)^\Tr$, where $y$ contains the two flux
components. By the conjugation above, reversing $\phi$
changes the sign of $y$ and leaves the eigenvalue unchanged.
Keeping the linear term in the flux equation thus gives
$y=-\phi(I-C)^{-1}e+O(\phi^3)$. Substituting this expansion
into the first row, we obtain
\begin{align}
 \Lambda(\phi)&=\cos\phi+\sin\phi\,e^\Tr C y\nonumber\\
 &=1-\left[\tfrac12+e^\Tr C(I-C)^{-1}e\right]\phi^2
   +O(\phi^4).
\end{align}
To relate the coefficient in brackets to the loss of flux,
write $v_s=(I-C)^{-1}e$. Taking the squared norm of
$Cv_s=v_s-e$ and using $\|C v_s\|=\|Bv_s\|$, we find that
\begin{align}
 D_s&=e^\Tr v_s-\tfrac12
     =\tfrac12\left(\|v_s\|^2-\|Bv_s\|^2\right)\nonumber\\
    &=\tfrac12+\sum_{m=1}^\infty s^m e^\Tr B^m e>0 .
 \label{eq:D}
\end{align}
The difference of squared norms shows why the contraction
gives a positive decay coefficient. The series shows that
alternating the signs reverses the contribution of every odd lag.
In particular, $D_+-D_-=2e^\Tr B(I-B^2)^{-1}e$.

The same coefficient follows from the face flux. On the
slow mode the transverse component just \emph{before}
streaming is $-\phi C v_s+O(\phi^3)$ per unit momentum.
Hence to leading order $P=-\ell e^\Tr C v_s\,\partial_x U$.
At a face the exact flux is $c$ times the average of the
adjacent $P$ values minus $c/2$ times the jump in $U$.
Combining the two contributions gives
\[
 J\simeq-c\ell\big(e^\Tr C v_s+\tfrac12\big)\partial_x U
        =-\frac{\ell^2}h D_s\,\partial_x U .
\]

It remains to estimate the contribution of the initial
condition. By the same symmetry, the spectral weight of the
slow eigenvalue in the measured component is $1+O(\phi^2)$.
The remaining contribution is bounded by a constant times
$r_*^n$ for some $r_*<1$ and small $|\phi|$. This follows
by enclosing the fast spectrum in a contour strictly inside
the unit disk and bounding the resolvent on the contour.
For bounded $\kappa$, the angle decreases as the inverse
square root of the number of kicks. Both the accumulated
fourth-order remainder in the eigenvalue and the quadratic
correction to the spectral weight are therefore bounded by
a constant times the reciprocal of the number of kicks. Thus
\begin{equation}
 F^{\rm proj}_{n,s}=\exp(-D_s\kappa^2)+O_\kappa(n^{-1}) .\label{eq:law}
\end{equation}
Coupling between the longitudinal and transverse components
of the full transfer matrix can break the symmetry used here.
Over the 24 settings on December 16, the full and projected models
differed by at most $0.0020$ in their finite-depth predictions.
This comparison gives no uniform bound for arbitrarily large $n$
and does not bound the measured residuals.

Table~\ref{tab:tune} summarizes how the circuit parameters
enter the kinetic and fluid equations. At fixed calibration
we vary the reversal probability $r$ and hence the mean
stress matrix $C_r=(1-2r)B$. The two endpoints have
$C_r=sB$ and $\nu_{\tau,s}=D_s\ell^2/h$. The screening
length follows by balancing drag with viscous diffusion.
Having divided out the uniform response, one can restore
a prescribed uniform drag $\alpha_*$ by multiplying the
normalized solution by $\exp(-\alpha_*t)$ in classical
postprocessing. The experiment varies neither the phase
nor the wait to set this drag.

To illustrate the separate effects of phase and relaxation, consider a planar
rotation through $\vartheta$ multiplied by $\rho_B$, where
$0\le\rho_B<1$. Summing the series in Eq.~\eqref{eq:D} gives
\begin{equation}
 D_s=\frac{1-\rho_B^2}{2(1+\rho_B^2-2s\rho_B\cos\vartheta)} .
 \label{eq:rotating}
\end{equation}
At zero phase, shortening the flux lifetime at fixed step size
reduces $D_+$ toward $1/2$ and increases $D_-$ toward $1/2$.
To see when the two coefficients have product $1/4$,
multiply the two expressions in Eq.~\eqref{eq:rotating}.
The result is
\[
 4D_+D_-=\frac{(1-\rho_B^2)^2}
 {(1-\rho_B^2)^2+4\rho_B^2\sin^2\vartheta}.
\]
For the ideal idle $\rho_B=\exp(-\gamma w)$ and
$\vartheta=\delta w$. For independent reversals with
probability $r$, the mean transverse block is a rotation
multiplied by $\xi_r=(1-2r)\rho_B$. Thus
\[
 D(r)=\frac{1-\xi_r^2}{2(1+\xi_r^2-2\xi_r\cos\vartheta)} .
\]
Complete erasure gives $D(r)=1/2$ for all $r$.
Precession can reverse the ordering of $D_+$ and $D_-$.

We distinguish two ways of taking the diffusion limit. With the
cell fixed, we obtain Eq.~\eqref{eq:law} by taking $q\ell$
small and $n$ large while keeping $n(q\ell)^2$ fixed.
Alternatively, at fixed simulated time $t$ one
can define a family with $h=t/n=\tau\eps^2$ and
$q\ell=aq\tau\eps$. The same normalized calculation then has
$\kappa^2=a^2q^2\tau t$. Maintaining a prescribed finite drag in
this family would require $g=\exp(-\alpha h)\to1$. At fixed
$g<1$ the nominal drag $-\log(g)/h$ diverges. The experiment
probes the first scaling. We keep the physical wait fixed
and divide by a measured reference. For fixed qubit rates
changing $w$ requires recalibration since it changes the relative damping and phase
in Eq.~\eqref{eq:idle}.

\section{Choosing the sign at each gap}
\label{app:random}
\lead{Two ways of choosing signs}
Consider a sequence of $n$ rotations of magnitude $\phi$
with first sign $\sigma_0=\pm1$. We average over both first
signs. For independent reversals, each gap variable
$\xi_j=\sigma_{j+1}\sigma_j$ is drawn independently with
$\Pr(\xi_j=-1)=r$. For comparison, suppose we draw just one
such variable and use it at all $n-1$ gaps. In either case
the expected number of reversals is $(n-1)r$. But the
product of the signs $m$ rotations apart is the product of
the $m$ intervening gap variables. Hence
\begin{equation}
 \mathbb E[\sigma_j\sigma_{j+m}]=
 \begin{cases}
 (1-2r)^m & \text{independent gaps},\\
 1-r+r(-1)^m & \text{one choice}.
 \end{cases}
 \label{eq:lags}
\end{equation}
For $0<r<1$ the two correlations first differ at $m=2$.

To see where the correlations enter, consider the projected
product at fixed $n$. Each kick contributes $-\phi^2/2$
to the change in momentum to second order. Alternatively,
one kick transfers momentum to the flux and another returns
it $m$ gaps later. There are $n-m$ such pairs. Writing
$\rho_m$ for Eq.~\eqref{eq:lags}, one obtains
\begin{equation}
 1-\mathbb E F^{\rm proj}_n
 =\phi^2\left[\frac n2+
 \sum_{m=1}^{n-1}(n-m)\rho_m e^\Tr B^m e\right]
 +O_n(\phi^4).
 \label{eq:pairlag}
\end{equation}
Odd powers vanish by sign symmetry. Thus the two ensembles
weight the same flux propagation $B^m$ differently. A
Markovian collision suffices. We use the exact products
below for the numerical comparisons.

\lead{Mean projected response}
Let $D_j=\op{diag}(1,\sigma_j I_2)$ as in the derivation
of Eq.~\eqref{eq:product}. The cell from frame $j$ to
frame $j+1$ is now $\op{diag}(1,\xi_j B)$. For independent
gaps the state just after kick $j$ depends only on the
earlier gap variables. Conditioning on that state and
then taking the mean gives, with $C_r=(1-2r)B$,
\begin{equation}
 F^{\rm proj}_n(r)=e_Z^\Tr
 [K(\phi)\op{diag}(1,C_r)]^n e_Z .
 \label{eq:randomproj}
\end{equation}
Here and below the argument $r$ denotes an ensemble mean.
If $\|B\|_2<1$, then $\|C_r\|_2<1$ for $0\le r\le1$.
Putting $v_r=(I-C_r)^{-1}e$ in the slow-mode calculation,
we obtain
\begin{align}
 D(r)&=\tfrac12(\|v_r\|^2-\|C_r v_r\|^2)
 =e^\Tr v_r-\tfrac12 \nonumber\\
 &=\tfrac12+\sum_{m=1}^\infty(1-2r)^m e^\Tr B^m e,\\
 F^{\rm proj}_n(r)&=\exp[-D(r)\kappa^2]+O_\kappa(n^{-1}).
 \label{eq:randomlaw}
\end{align}
The squared norms concern the mean evolution. In particular,
at $r=1/2$ the mean incoming stress vanishes even if the
coherence survives on each path. In contrast, choosing the
whole train once gives the limiting return
$(1-r)\ee^{-D_+\kappa^2}+r\ee^{-D_-\kappa^2}$. In general
this sum cannot be represented by one viscosity for all
$\kappa$.

\begin{table*}[t]
\caption{\textbf{December 21, IBM Chicago.}
All five settings have $n=16$, $\kappa=1$. We divide the measured
amplitude $A$ by the same measured $A_0$. The full population
prediction and the prediction for the realized histories use the
model denominator $(T^{15})_{ZZ}=0.5615$. The last three columns
use the block projection. The intervals here are pointwise 95\%.
$D(r)$ is obtained from calibration alone.}
\label{tab:returns}
\begin{ruledtabular}
\begin{tabular}{crrcrrrrr}
$r$ & $A$ & $F$ & Interval for $F$ & Full & Realized histories &
Projected & $D(r)$ & $\ee^{-D(r)}$\\
\hline
0 & .1185 & .1772 & $[.1623,.1922]$ & .1603 & .1603 & .1415 & 1.7778 & .1690\\
$1/4$ & .2695 & .4029 & $[.3856,.4210]$ & .3939 & .3952 & .3921 & .9302 & .3945\\
$1/2$ & .3962 & .5924 & $[.5731,.6121]$ & .6033 & .6109 & .6033 & .5000 & .6065\\
$3/4$ & .5100 & .7624 & $[.7458,.7788]$ & .7607 & .7590 & .7612 & .2616 & .7698\\
1 & .5964 & .8916 & $[.8771,.9059]$ & .8796 & .8796 & .8803 & .1130 & .8932
\end{tabular}
\end{ruledtabular}
\end{table*}

\lead{Mean with all nine transfer coefficients}
The off-block entries of $T$ depend on the individual signs
in the transformed frame. We therefore work in the original
frame. For $b=\pm1$ let $v_b^{(j)}$ be the expectation of the
state immediately after kick $j$ multiplied by the indicator
of $\sigma_j=b$. The new sign is $b$ if the old sign was $b$
and was retained or if it was $-b$ and was reversed. Thus
\begin{align}
 v_b^{(0)}&=\tfrac12 K(b\phi)e_Z,\nonumber\\
 v_b^{(j+1)}&=K(b\phi)T\big[(1-r)v_b^{(j)}+rv_{-b}^{(j)}\big],
 \label{eq:recursion}\\
 F^{\rm kin}_n(r)&=\frac{e_Z^\Tr(v_+^{(n-1)}+v_-^{(n-1)})}
 {e_Z^\Tr T^{n-1}e_Z} .\label{eq:randomfull}
\end{align}
We advance both signs from the same preceding pair. For
$n=16$ there are 15 updates and no final wait. We verified
Eqs.~\eqref{eq:randomproj} and \eqref{eq:randomfull} by
summing over all $2^{15}$ histories and both first signs
at each of the five probabilities. For the conditional
prediction, we average the products in Eq.~\eqref{eq:finite}
over the actual histories, retaining repeated draws.

\section{December 21 measurements}
\label{app:second}
We used the same qubit, pulse sequence for each angle,
$6\uv$ delays and $1\uv$ repetition delay as on December 16.
We kept twirling and dynamical decoupling disabled. Each
of the five driven protocols used $16$ rotations of magnitude
$0.25$ rad and $15$ waits, for an evolution time of $91.024\uv$.
The scheduler records agreed with the intended pulse and
wait times in all 6336 circuit fragments.

In each of three independently randomized blocks, we drew
64 histories with replacement for each interior $r$. For
each history we crossed both first signs with both $Z$
launches, using 96 shots per setting and reading out $Z$.
The numbers of distinct histories out of 192 were 182, 191
and 174, respectively. Their observed reversal frequencies,
including repeats, were $0.2528$, $0.5038$ and $0.7517$.
We measured the two deterministic endpoints separately.
The December 21 mixture in Fig.~3 is computed from these
endpoints. It required no additional circuits.

\begin{table}[t]
\caption{Allocation per block on December 21. $S$ denotes
the no-cell measurement. $M_m$ includes a wait after the
last zero-angle kick. The matched reference ends with a kick.}
\label{tab:allocation}
\small
\begin{ruledtabular}
\begin{tabular}{lrrr}
Measurement & Settings & Shots each & Shots\\\hline
Random signs & 768 & 96 & 73\,728\\
Endpoints & 8 & 3072 & 24\,576\\
Matched reference & 2 & 6144 & 12\,288\\
$S$ and $M_1$ & 36 & 1024 & 36\,864\\
$M_4$ & 18 & 512 & 9216\\
$(M_{15})_{ZZ}$ & 2 & 1536 & 3072\\
Endpoints without waits & 8 & 768 & 6144\\\hline
Total & 842 & & 165\,888
\end{tabular}
\end{ruledtabular}
\end{table}

Table~\ref{tab:allocation} gives the allocation. Within
each block we interleaved all arms and controls in four
jobs, three with 512 circuits at 96 shots each and one
with 576 circuits at 32 shots each. We pooled fragments
of a setting by shot count. The 12 jobs used $497\,664$
shots, including controls, and 87 seconds of processor time.
We used all blocks. Averaging the half-differences over
first signs, then histories and blocks, gave $A$.
We divided by the pooled matched amplitude
$A_0=0.6689$ $[0.6620,0.6758]$.

\begin{table*}[t]
\caption{\textbf{Tests at intermediate reversal probabilities.}
The first two rows use the full
population prediction $F^{\rm kin}$ and the full prediction
$F^{\rm path}$ conditional on the sampled histories,
respectively. $E_r$ subtracts the line joining the endpoints
of its argument. Each row has separate simultaneous 95\%
coverage over the three probabilities. The last comparison
is exploratory. Only the first row has a prespecified
equivalence margin, $(-.10,.10)$.}
\label{tab:excess}
\begin{ruledtabular}
\begin{tabular}{lccc}
Quantity & $r=1/4$ & $r=1/2$ & $r=3/4$\\\hline
$F-F^{\rm kin}$ &
$+.0090\;[-.0165,.0332]$ & $-.0109\;[-.0342,.0131]$ & $+.0017\;[-.0189,.0227]$\\
$F-F^{\rm path}$ &
$+.00774\;[-.01228,.02602]$ & $-.01851\;[-.03203,-.00501]$ & $+.00342\;[-.01171,.01896]$\\
$E_r(F)$ &
$+.0471\;[.0221,.0726]$ & $+.0580\;[.0328,.0833]$ & $+.0494\;[.0280,.0707]$\\
$E_r(F^{\rm kin})$ &
$+.0538\;[.0042,.0788]$ & $+.0834\;[.0458,.1045]$ & $+.0609\;[.0412,.0724]$\\
$E_r(F)-E_r(F^{\rm kin})$ &
$-.0067\;[-.0423,.0477]$ & $-.0254\;[-.0582,.0189]$ & $-.0115\;[-.0358,.0172]$
\end{tabular}
\end{ruledtabular}
\end{table*}

\lead{Calibration}
We extracted only the $S$ and $M_1$ histograms from the
interleaved results and fixed the predictions before
extracting the remaining counts. We recorded a checksum
of the predictions at this stage. The separation was in
software. Pooling the response matrices before inversion
gave $\op{cond}_2 S=1.079$ and
\begin{align}
 T&=\begin{pmatrix}
 .9633&-.0145& .0055\\
 .0311& .5949& .1252\\
 .0092&-.1651& .5839
 \end{pmatrix},\nonumber\\
 B&=\begin{pmatrix}.6176&.1300\\-.1714&.6061\end{pmatrix},
 \quad g=.9633 .\label{eq:newcell}
\end{align}
Here $\|B\|_2=.6516$ $[.6292,.6792]$. The predicted
endpoint ratio $D(0)/D(1)$ is $15.7$ for this calibration.
The programmed timing was unchanged between the two dates,
but the measured cells differ. For instance, the contribution
$-B_{12}B_{21}/(1-B_{22})$ to $[D(0)+1/2]^{-1}$ fell
from $.2853$ to $.0566$. In the calculation with the first
calibration the full prediction at $r=1/4$ lies $.0728$
below its endpoint mixture. With the second it lies $.0538$
above. The first scan had no intermediate probabilities.
On p.~\pageref{app:local} we report a second five-setting scan.

Table~\ref{tab:returns} compares the predictions. At $r=0$
the full and projected returns differ by $.0188$. At the
three interior probabilities the full and diffusion
predictions differ by at most $.0092$, comparable with one
standard error of the measured return. This experiment
cannot readily distinguish them.

\textit{Why measure both sides of the midpoint?---}
Setting $B=I$ gives the ideal coherent calculation with
no idle dynamics. At $r=1/2$ it gives the same mean
$\cos^{16}(.25)=.6033$ as complete erasure, $B=0$.
At $r=1/4$ and $3/4$ the coherent calculation gives
$.2044$ and $.8352$, while erasure still gives $.6033$.
Both alternatives lie outside the corresponding intervals
in Table~\ref{tab:returns}. For example, at $r=1/4$ we
measured $.4029$ $[.3856,.4210]$, compared with $.3939$
from $T$. We removed the waits on hardware
only for the two endpoints. Their raw amplitudes were
$-.6513$ and $.9785$. Subtracting $S_{ZZ}\cos4$ and
$S_{ZZ}$, respectively, gave $-.0017$ $[-.0168,.0142]$
and $-.0153$ $[-.0203,-.0102]$.

\lead{Population and conditional comparisons}
What would we measure if we drew another set of histories?
For each of 12\,000 resamples we drew 64 histories with
replacement within each block and interior $r$. We kept the
four observations for each history together with their
path prediction. Even when two histories had identical
signs, they remained distinct sampling units. The observed
variation among histories already includes counting noise,
so we did not resample their counts a second time. For
each deterministic circuit fragment, including calibration,
endpoints and matched references, we drew one binomial
sample at its observed frequency. We reused this draw in
every comparison. We recomputed the pooled $T$, the
returns, their common denominator and the predictions.

Alternatively, one can ask how well the model describes
the \emph{particular} histories measured. We held all paths
fixed and resampled the counts of every fragment, including
the randomized circuits, using 12\,000 binomial resamples.
We then compared with the mean of the corresponding path
predictions. For each family in Table~\ref{tab:excess} we
used percentile intervals with tail probability $.025/3$
on each side. All three primary intervals lie inside the
prespecified margin. At $r=1/2$, however, the sampled
paths raise the prediction from $.6033$ to $.6109$.
The conditional interval for the residual excludes zero.

\textit{How large is the excess?---}
For any set of five returns $f$ let
\[
 E_r(f)=f(r)-(1-r)f(0)-rf(1).
\]
The secondary comparison with the measured endpoint
mixture gives $E_r(F)>0$ at all three probabilities,
including uncertainty in both endpoints. To test whether
the model accounts for the size of this excess we also
formed $E_r(F)-E_r(F^{\rm kin})$ in each joint population
resample. Each series uses its own endpoints. For instance,
at $r=1/2$ the model predicts an excess of $.0834$ compared
with $.0580$ measured. The difference is $-.0254$ with
simultaneous interval $[-.0582,.0189]$. All three paired
intervals include zero. They do not establish equivalence
of the excesses.

\textit{Does variation in the reference explain the deficit?---}
In the three blocks the measured $A_0$ was $.6924$, $.6287$
and $.6855$, respectively. With each block's own calibration,
the conditional midpoint residuals were $-.0107$, $-.0402$
and $-.0037$. In an exploratory check, we used the pooled
$T$ but weighted the path forecasts by each job's measured
reference and number of histories. The residual changed
by only $+.00056$ to $-.01794$ $[-.02900,-.00669]$
(pointwise). This leaves the origin of the deficit
unresolved. Resampling within the three fixed blocks
cannot quantify all temporal variation.

\lead{Repetition checks}
The largest absolute entry of $M_4-T^4S$ after pooling
was $.0466$ in the $YX$ entry. In the first block the $YZ$
error was $-.1297$ $[-.2462,-.0115]$, exceeding the
$.115$ diagnostic threshold. We retained this block.
The measured $(M_{15})_{ZZ}$ was $.6675$ versus $.5594$
predicted, an excess of $.1082$ $[.0252,.1845]$.
Thus even though the pooled errors passed the magnitude
and standard-error screens used on December 16, a
discrepancy remains in the raw gain. The matched reference
minus the 15-cell measurement was $.0014$
$[-.0134,.0169]$. These intervals are pointwise.

\section{Reconstructing the momentum flux}
\label{app:face}
We return to the December 16 scan. Does the surviving
coherence contribute to the current in the direction
predicted by the kinetic equation? Only the two signs
at $\kappa=1$ and $n=8,16$ had both $X$ and $Z$ readouts.
We use all four settings. These measurements were made on
distinct circuits with a common calibration and a common
reference at each depth. We have no driven $X$ measurements
at the intermediate probabilities.

\begin{table*}[t]
\caption{\textbf{Face current and gradient from the December 16 measurements.}
The four intervals for $D_{\rm face}$ are simultaneous at 95\%.
The last three columns compare the same ratio from the full and
projected finite calculations with the calibrated long-wave
coefficient. For alternating signs neither depth
resolves the sign of the current.}
\label{tab:face}
\begin{ruledtabular}
\begin{tabular}{crrrrrrrcrrr}
$(n,s)$ & $F$ & $x$ & $u_{\rm in}$ & $x_{\rm in}$ & $Q_{\rm face}$ & $G$ &
$D_{\rm face}$ & Interval & Full & Projected & $D_s$\\\hline
$(8,+)$ & .3393 & $-.1866$ & .3829 & $-.0576$ & $-.1240$ & .1347 & .921 & $[.643,1.210]$ & .565 & .549 & 1.0513\\
$(8,-)$ & .9104 & $-.1879$ & .9192 & .1389 & $-.0249$ & .3233 & .077 & $[-.042,.192]$ & .118 & .120 & .0838\\
$(16,+)$ & .3689 & $-.1552$ & .3958 & $-.0591$ & $-.1080$ & .0987 & 1.094 & $[.520,1.669]$ & 1.003 & .998 & 1.0513\\
$(16,-)$ & .9184 & $-.1000$ & .9145 & .1303 & .0153 & .2280 & $-.067$ & $[-.331,.183]$ & .082 & .083 & .0838
\end{tabular}
\end{ruledtabular}
\end{table*}

\lead{The incoming state}
Let $A_{X,\sigma}$ be half the difference of the $X$ means
for opposite $Z$ launches at first kick sign $\sigma$.
Correcting for the relative readout gains, we put
\begin{equation}
 X_{\rm odd}=\frac{S_{ZZ}}{S_{XX}}\,
 \frac{A_{X,+}-A_{X,-}}{2A_0},\qquad x=s^{n-1}X_{\rm odd}.
 \label{eq:xodd}
\end{equation}
The odd part accounts for the first sign. The additional
factor puts the response in the frame of the last kick,
whose sign is $\sigma s^{n-1}$. For aligned axes and an
ideal final rotation, undoing this kick gives
\begin{align}
 u_{\rm in}&=F\cos\phi-x\sin\phi,\nonumber\\
 x_{\rm in}&=F\sin\phi+x\cos\phi .
 \label{eq:in}
\end{align}
We invert at the same $\phi=\kappa/\sqrt n$. Replacing the
incoming state by a measurement with one fewer rotation
at fixed $\kappa$ would change the angle.

\lead{Current and gradient at the same face}
Write $s_\phi=\sin(\phi/2)$. Relative to the face, the two
incoming populations have Fourier amplitudes
$(u_{\rm in}\pm\ii x_{\rm in})\ee^{\mp\ii\phi/2}/2$.
Taking their difference and forming the forward difference of $U$ across the same
face gives $\widehat J=\ii c Q_{\rm face}$ and
$\widehat{\nabla_\ell U}=\ii G/\ell$, where
\begin{align}
 Q_{\rm face}&=\cos(\phi/2)x_{\rm in}-s_\phi u_{\rm in},&
 G&=2s_\phi u_{\rm in}.
 \label{eq:faceQ}
\end{align}
The ratio of opposing current to gradient in units of
$\ell^2/h$ is therefore, for $G\ne0$,
\begin{align}
 D_{\rm face}=-Q_{\rm face}/G
 &=\tfrac12-\tfrac12\cot(\phi/2)\frac{x_{\rm in}}{u_{\rm in}}
 \nonumber\\
 &=\frac{1-F/u_{\rm in}}{4s_\phi^2}.
 \label{eq:faceD}
\end{align}
Indeed, the streaming identity $F-u_{\rm in}=2s_\phi Q_{\rm face}$ follows
directly from Eq.~\eqref{eq:in}. The term $1/2$ is due to
the jump in momentum across the face. Only the departure
from $1/2$ measures the contribution of the incoming stress.
The factor $A_0$ cancels from this ratio.

\lead{Testing the constitutive relation}
On the slow mode, $x_{\rm in}/u_{\rm in}=
-\phi e^\Tr C(I-C)^{-1}e+O(\phi^3)$ with $C=sB$.
Thus the projected model gives $D_{\rm face}=D_s+
O_\kappa(n^{-1})$ at fixed nonzero $\kappa$ after the fast
transient. Whether the data satisfy $Q_{\rm face}\simeq-D_sG$
is a separate question. Before dividing, we examine
\begin{align}
 R_s&=u_{\rm in}-F-4s_\phi^2D_su_{\rm in}\nonumber\\
 &=-2s_\phi(Q_{\rm face}+D_sG)=4s_\phi^2u_{\rm in}(D_{\rm face}-D_s).
 \label{eq:residual}
\end{align}
At fixed $\kappa$, $4s_\phi^2=O(n^{-1})$. Thus a small $R_s$
can conceal a discrepancy in the transport coefficient.
For both finite predictions we apply the same reconstruction
to the normalized $Z$ and odd $X$ outputs in aligned axes,
without applying the measurement gain correction a second time.

\begin{table}[t]
\caption{Undivided residuals $R_s=-2s_\phi(Q_{\rm face}+D_sG)$
from Eq.~\eqref{eq:residual}.
The last column gives simultaneous intervals for the
measured $R_s$ from the family of twelve comparisons.}
\label{tab:residual}
\small
\begin{ruledtabular}
\setlength{\tabcolsep}{3pt}
\begin{tabular}{crrrc}
$(n,s)$ & Data & Full & Projected & Interval\\\hline
$(8,+)$ & $-.00616$ & $-.01926$ & $-.01970$ & $[-.0241,.0112]$\\
$(8,-)$ & $-.00077$ & $.00385$ & $.00405$ & $[-.0162,.0146]$\\
$(16,+)$ & $.00106$ & $-.00109$ & $-.00120$ & $[-.0159,.0181]$\\
$(16,-)$ & $-.00858$ & $-.00011$ & $-.00004$ & $[-.0255,.0082]$
\end{tabular}
\end{ruledtabular}
\end{table}

This exploratory reanalysis used 24\,000 binomial resamples
of the archived histograms, retaining the original fixed
jobs. In each draw we recomputed $S$, $M_1$, $T$, $D_s$,
the matched returns and both finite predictions with the
same shared entries. All measured $u_{\rm in}$ exceeded
$.324$ in these draws. We used Bonferroni percentile intervals
with tails $.025/k$ for each family of $k$ comparisons.
No equivalence margin was set for this analysis.

All four intervals in Table~\ref{tab:face} separate the two
signs about $1/2$, but both alternating intervals contain
zero. The differences $D_{\rm face}(+)-D_{\rm face}(-)$
were $.844$ $[.570,1.122]$ and $1.161$ $[.590,1.721]$
at 8 and 16 rotations, respectively ($k=2$), compared
with $D_+-D_-=.9675$. Intervals for $R_s$ and its paired
differences from each finite model all included zero
($k=12$, Table~\ref{tab:residual}).

At $(8,+)$ the odd $X$ response differed from the full
model by $-.0689$ $[-.1142,-.0243]$ ($k=4$). The changes
in $Q_{\rm face}$ and $G$ were $-.0605$ and $+.0221$, respectively.
They partly cancel in $Q_{\rm face}+D_+G$. The face contrast at eight
rotations exceeded the full prediction by $.398$
$[.027,.756]$ ($k=2$). These discrepancies involve the
same observations. Omitting the gain correction changed
$R_s$ by at most $.00034$. Allowing an error of $\pm.01$
rad in the last angle, inverting and streaming again at
the intended angle changed $R_s$ by at most $.00326$.
This sensitivity calculation does not bound pulse errors.

\section{What can lossless phase rotation produce?}
\label{app:phase}
A small return after one sequence need not imply a loss of
coherence. The phase-only row of Table~\ref{tab:errors}
uses the rotation inferred from calibration. We now allow
any fixed phase common to both sign sequences.

Suppose the kicks are ideal. After removal of the common
decay each gap leaves $Z$ unchanged and acts on $(X,Y)$
by the same planar rotation $B=\mathcal R(\vartheta)$,
with no coupling to $Z$. In the frame of the kicks the
transverse block is $sB$. Multiplication by $-1$ adds
$\pi$ to the angle, giving
$\vartheta_+=\vartheta$ or $\vartheta_-=\vartheta+\pi$. Set
$p_\phi=\sin^2(\phi/2)$ and
$\cos\psi_s=\cos(\phi/2)\cos(\vartheta_s/2)$. By Eq.~\eqref{eq:product},
$F^{\rm rot}_{n,s}=e_Z^\Tr M_s^n e_Z$, where
$M_s=K(\phi)\op{diag}(1,sB)$. The first gap factor
acts trivially on $e_Z$, leaving $n-1$ physical gaps.
The matrix $M_s$ is a rotation through $2\psi_s$.
In its unit quaternion, the vector
component along $Z$ is $\cos(\phi/2)\sin(\vartheta_s/2)$ and the
squared length perpendicular to $Z$ is $p_\phi$. Hence the
squared projection of $e_Z$ perpendicular to the rotation axis
is $p_\phi/\sin^2\psi_s$. Only this component contributes
to the loss in the return. After $n$ steps we obtain
\begin{equation}
 1-F^{\rm rot}_{n,s}=2p_\phi
 \frac{\sin^2(n\psi_s)}{\sin^2\psi_s}.
 \label{eq:unitary}
\end{equation}
We can eliminate the unknown phase by considering the two
sequences together. Since the half angles of the two
transverse rotations differ by $\pi/2$,
$\cos^2\psi_++\cos^2\psi_-=\cos^2(\phi/2)$.
Thus $\sin^2\psi_++\sin^2\psi_-=1+p_\phi$, as in the
trace calculation in the End Matter. Bounding the squared
sine in the numerator by one, we obtain
\begin{align}
 \frac{1}{1-F^{\rm rot}_{n,+}}+\frac{1}{1-F^{\rm rot}_{n,-}}
 &\ge\frac{1+p_\phi}{2p_\phi},\label{eq:bound}\\
 \max_s F^{\rm rot}_{n,s}&\ge 1-\frac{4p_\phi}{1+p_\phi}.
 \label{eq:max}
\end{align}
Here $p_\phi>0$. We interpret a reciprocal at perfect return
as infinite. The larger reciprocal is at least the mean
of the two. At $p_\phi=0$ each kick leaves $e_Z$ unchanged
and both returns equal one, as in Eq.~\eqref{eq:max} by
continuity.
For fixed $\kappa\ne0$ and $\phi=\kappa/\sqrt n$,
the lower bound in Eq.~\eqref{eq:max} tends to one uniformly
in $\vartheta$. Thus a lossless phase cannot produce two strictly
positive limiting diffusivities. Complete erasure instead
gives equal diffusivities $D_+=D_-=1/2$.

\lead{December 16 diagnostic}
At $n=16$ and $\kappa=1$, $\phi=0.25$ and
$p_\phi=\sin^2(0.125)$. Equation~\eqref{eq:bound} requires
a sum of at least $32.67$. The unrounded December~16
returns give $13.83$ ($13.78$ using $0.369$ and $0.918$).
In particular,
a rotation reproducing $F_{16,+}=0.369$ would require
$F_{16,-}\ge0.9678$. We use this comparison only as
a diagnostic of the central values.

\phantomsection\label{sm:phase-test}\lead{December 21 native endpoints}
For this exploratory test we used the native scan at
$r=0$ and $r=1$. Both sequences have the same idle at
all 15 gaps and a common zero-angle reference.
We measured $F_{16,+}=0.1772$ and
$F_{16,-}=0.8916$ (Table~\ref{tab:returns}).

We used the original $12\,000$ joint draws, conditional
on the three acquisition blocks (Table~\ref{tab:allocation}).
The two sign sequences are deterministic. In each draw
we resampled each circuit fragment once from the
binomial distribution at its observed frequency,
pooled by shot count, and averaged the opposite-launch
half-differences over first signs and blocks.
We divided both amplitudes by the same resampled
reference. The upper 97.5th percentiles were
$0.19221$ and $0.90589$, respectively. By the union
bound the two one-sided limits have nominal simultaneous
coverage of at least $1-2(0.025)=95\%$, even with the
shared denominator. The two-sided intervals in
Table~\ref{tab:returns} remain pointwise.

The larger upper limit falls short of the bound
$0.93877649$ in Eq.~\eqref{eq:max} by $0.03288$ before rounding the limits.
Thus no common fixed phase accounts for both returns
under these assumptions. Mixing lossless rotations can
itself contract the mean, so we exclude the locally
randomized December~22 scan from this test. Varying
phases, coupling to $Z$ and more general coherent gate
errors lie outside the model. The comparison does not
identify the microscopic relaxation mechanism. The
phase-only arm of the acoustic echo in Fig.~4 of the
Letter is a separate control.

\section{Reversals with a full transfer matrix}
\label{app:full}

\textit{What cancels on averaging?---}
Let $\mathcal P=\op{diag}(1,-1,-1)$ and write
$T/g=E+H$, where $g=T_{ZZ}\ne0$, $E=\op{diag}(1,B)$
and $H$ has only longitudinal--transverse entries.
Since $\mathcal P K(\phi)\mathcal P=K(-\phi)$ and
$\mathcal P(E+H)\mathcal P=E-H$, changing the first sign
conjugates the whole product with $H$ replaced by $-H$.
For a fixed sequence of reversals this gives
$Z_+(H)=Z_-(-H)$ and $X_+(H)=-X_-(-H)$.
The reference is even since $\mathcal P e_Z=e_Z$.
Thus $F$ and $X_{\rm odd}$ are even, whereas
$Z_{\rm odd}=(Z_+-Z_-)/2$ and $X_{\rm even}=(X_++X_-)/2$
are odd. Where the denominator at $H=0$ is nonzero, the
fixed-depth error in $F$ is $O(\|H\|^2)$.
In particular the average can retain terms containing
two off-block factors.

\lead{Sum and difference of the two signed states}
We now use the full cell. Assume a real, stationary,
angle-independent $T$, ideal kicks and a fair first sign.
Let the independent gap reversals have fixed probability
$0<r\le1$. If the cell implementation is also drawn afresh,
independently of the signs and of the other gaps, $T$ is
its mean. Assume a positive, simple eigenvalue $\Lambda_0$
strictly dominant in modulus. Put
\[
 M=T/\Lambda_0,\qquad Mv=v,\quad w^\Tr M=w^\Tr,\quad
 w^\Tr v=1 .
\]
We use $z=e_Z$ and assume $a_0=(z^\Tr v)(w^\Tr z)\ne0$.
The normalization by $\Lambda_0$, generally different from
$g$, cancels between numerator and denominator in
Eq.~\eqref{eq:randomfull}. The denominator after rescaling
is $z^\Tr M^{n-1}z=a_0+O(\gamma^{n-1})$ for some
$\gamma<1$. It is nonzero for all sufficiently large $n$.
At finite depth we require a nonzero reference separately.

Write $\rho=1-2r$ and let $A_\phi,L_\phi$ be the half sum
and half difference, respectively, of $K(\phi)$ and $K(-\phi)$.
A reversal preserves the sum of the states in
Eq.~\eqref{eq:recursion} and changes the sign of their
difference. Averaging this choice multiplies the difference
by $\rho$. Applying the two kicks then gives
\begin{align}
 \mathcal M(\phi)&=
 \begin{pmatrix}
 A_\phi M&\rho L_\phi M\\ L_\phi M&\rho A_\phi M
 \end{pmatrix},\label{eq:lifted}\\
 F_n^{\rm kin}(r)&=
 \frac{(z^\Tr,0)\mathcal M(\phi)^{n-1}
 \binom{A_\phi z}{L_\phi z}}{z^\Tr M^{n-1}z}.
 \label{eq:liftedRatio}
\end{align}
The column on the right already includes the first kick.
This is a ratio of ensemble averages.

\lead{The slow eigenvalue}
At zero angle the two blocks are $M$ and $\rho M$.
The eigenvalue $+1$ is simple. Conjugating by
$\op{diag}(I,-I)$ reverses $\phi$. Consequently the analytic
branch $\Lambda$ through $+1$ is even. Normalize its right
eigenvector to have upper component $u$ with $w^\Tr u=1$.
By the same symmetry $u=v+O(\phi^2)$ and the lower
component is $\phi y+O(\phi^3)$. With $\mathsf J=K'(0)$,
\[
 A_\phi=I+\tfrac12\phi^2\mathsf J^2+O(\phi^4),\qquad
 L_\phi=\phi \mathsf J+O(\phi^3).
\]
The lower row gives $(I-\rho M)y=\mathsf Jv$.
Multiplying the upper row by $w^\Tr$ eliminates the
unknown second-order correction to $u$. We obtain
\begin{align}
 \Lambda&=1+\phi^2w^\Tr(\tfrac12\mathsf J^2v+\rho \mathsf JMy)+O(\phi^4)
 \nonumber\\
 &=1-D_T(r)\phi^2+O(\phi^4),\nonumber\\
 D_T(r)&=-w^\Tr \mathsf J\big[(I-\rho M)^{-1}-\tfrac12 I\big]\mathsf Jv.
 \label{eq:fullD}
\end{align}
Here we used $\rho My=y-\mathsf Jv$. For $M=\op{diag}(1,B)$,
$\|B\|_2<1$, we have $v=w=z$ and recover the projected
coefficient. At $r=1/2$, $\mathsf J^2=\op{diag}(-1,-1,0)$ gives
$D_T=(1-w_Yv_Y)/2$.

\lead{The second branch for alternating signs}
In Eq.~\eqref{eq:liftedRatio} the weight of the spectral
projector through $+1$ is even and equals $a_0+O(\phi^2)$.
For $0<r<1$ all other eigenvalues at zero angle are strictly
inside the unit circle. At $r=1$ the block swap
$\left(\begin{smallmatrix}0&I\\I&0\end{smallmatrix}\right)$
anticommutes with $\mathcal M(\phi)$. There is therefore
a second simple eigenvalue $-\Lambda(\phi)$. At $\phi=0$
its projector acts only on the lower component, so its
measured weight vanishes. The weight is again even and
hence $O(\phi^2)$. This term contributes $O_\kappa(n^{-1})$
at $\phi=\kappa/\sqrt n$ for either parity of $n$.

Integrating the resolvent around a circle of radius less
than one enclosing the remaining spectrum bounds its
contribution exponentially, including for defective fast
blocks. Since $(n-1)\log\Lambda=-D_T(r)\kappa^2+
O_{T,r,\kappa}(n^{-1})$, division by the reference gives
\begin{equation}
 F_n^{\rm kin}(r)=\exp[-D_T(r)\kappa^2]+O_{T,r,\kappa}(n^{-1}).
 \label{eq:fullLaw}
\end{equation}
A diffusive interpretation requires $D_T>0$.

\lead{A bound uniform in depth}
Fix $B$ with $\|B\|_2<1$, $r>0$ in the above range and
$|\kappa|\le K_0$. For sufficiently small purely off-block $H$,
\begin{equation}
 \sup_{n\ge1,\,|\kappa|\le K_0}
 |F_n(E+H)-F_n(E)|\le C(B,r,K_0)\|H\|_2^2 .
 \label{eq:uniform}
\end{equation}
Here $F_n$ denotes Eq.~\eqref{eq:liftedRatio} with the indicated
cell. To see why differentiating a product of $n$ cells
does not give the appropriate estimate, put $H=tH_0$,
$\|H_0\|_2=1$, and allow complex $t$. Choose disjoint
contours around $1$ and the spectrum of $B$, the latter
inside $|\zeta|<1$. On the contours the unperturbed
resolvent is bounded. Its Neumann series for $E+tH_0$
converges on a common disk in $t$, independently of $H_0$.
Thus the simple eigenvalue and its projector are analytic
there. The eigenvalue stays away from zero.

Divide by this eigenvalue. On a smaller closed disk
the rescaled fast spectrum stays inside a fixed circle
of radius less than one with uniformly bounded resolvent.
The reference is the leading weight, uniformly close to
one, plus an exponentially small remainder. This bounds
it away from zero for large $n$. For the finitely many
remaining depths use continuity and the value one at
$t=0$, reducing the disk if necessary.

Apply the same contour argument to Eq.~\eqref{eq:lifted}
near $(t,\phi)=(0,0)$, separating both $+1$ and $-1$
when $r=1$. For small $|\phi|$ the projectors are uniformly
bounded. The slow branches have modulus at most
$1+C_1\phi^2$ by evenness and their values at zero angle.
Their powers are bounded by $\exp(C_1 K_0^2)$. The fast
part is uniformly bounded by the interior contour.
The angles outside this neighborhood occur at only
finitely many depths. Compactness gives a common bound
there as well. The ratio is now analytic and bounded in
a common disk, uniformly in the direction, depth and
wave number. Its odd coefficients vanish. Summing the
Cauchy bounds from degree two on half the disk proves
Eq.~\eqref{eq:uniform}. No numerical radius or constant
for the hardware follows from this argument.

\lead{Two limitations from one cell}
Take $T/g=z(1,t,0)$, so $B=0$. For
$g=(1+t^2)^{-1/2}$ this map measures along the unit
axis $g(1,t,0)^\Tr$ and prepares the corresponding $Z$
eigenstate. At $r=0$ the eigenvalue one of $\mathcal M(0)$ is double.
With $c_\phi=\cos\phi$ we find
\begin{align*}
 F_n&=\tfrac12 c_\phi\big[(c_\phi+t\sin\phi)^{n-1}
                +(c_\phi-t\sin\phi)^{n-1}\big]\\
 &\sim\ee^{-(1+t^2)\kappa^2/2}\cosh(t\kappa\sqrt n).
\end{align*}
For fixed $t\kappa\ne0$ this normalized return grows without
bound. Thus one cannot extend Eq.~\eqref{eq:fullLaw} to $r=0$
by continuity. For $r>0$, Eq.~\eqref{eq:fullD} gives
$D_T=1/2-\rho t^2/(1-\rho)$. For example $r=.1$, $t=.75$ gives $D_T=-1.75$.
Nor can Eq.~\eqref{eq:uniform} hold uniformly down to
$r=0$, by continuity of each finite product in $r$. At $r=1$
we get $(1+t^2)/2$, yet each collision erases both stress
components. For $n\ge2$ the face reconstruction therefore
gives $1/2$ whenever the gradient is nonzero. Even a
positive full return coefficient need not be the local
constitutive coefficient.

\section{Separating the two random choices on December 22}
\label{app:local}
\textit{Which correlation do we change?---}
The variables $\xi_j$ in Eq.~\eqref{eq:lags} determine the
physical effect we wish to simulate. A second sequence
of bits selects an implementation of each cell. Its purpose
is to reduce the coupling between momentum and stress
while retaining the relaxation of the stress. We call the
second sequence a mask. The two sequences are independent.

Suppose we could implement $T_0$ and $\mathcal P T_0\mathcal P$
with equal probability. The average would retain $g,B$
and remove both off-block parts. For the two actual
implementations let the measured matrices be $T_0,T_1$
and $\bar T=(T_0+T_1)/2$. A fresh fair bit at each gap
(local choice) gives a product of mean matrices under
the stationary model. A single fair bit for the entire
train (global choice) gives a mean of two products. For
two cells separated by a kick $K$ the difference is
\[
 \tfrac12(T_0KT_0+T_1KT_1)-\bar T K\bar T
 =\tfrac14(T_0-T_1)K(T_0-T_1).
\]
In either calculation we average the raw signals before
division, including in the zero-angle train. Even the global
choice can cancel odd signals. Neither choice amounts to
selecting the entire sign sequence once as in Fig.~3(b).

\lead{Selecting the implementation}
In the native cell we use two $\sqrt X$ pulses followed by the $6\uv$ wait. For the
second implementation we negate the kick angle and surround
the kick and wait by opposite virtual $\pi$ shifts about
$Z$. The intended rotation is unchanged since
$\mathcal P K(-\phi)\mathcal P=K(\phi)$. This identity alone
does not determine how a frame change affects the noise.
We also tested two physical implementations with four
extra 32 ns drives, $XX$ on each side or $XY$ before
and $YX$ after, in time order, with the corresponding
angle compensation.

In three permuted blocks we measured all signed Pauli
launches and outputs without a cell and for all four cells
at $0,\pm0.25$ rad. Each of the 702 circuits used 4096 shots.
For each cell and angle we estimated the transfer by
opposite-launch subtraction and multiplication by $S^{-1}$
as on p.~\pageref{app:measure}. For each pair we checked
four families, using 12\,000 shared binomial resamples.
For the virtual pair the most extreme absolute endpoints
of the simultaneous intervals were $.0289$ for the four
mean couplings, $.0026$ for the change in $g$ and $.0167$
for the four changes in $B$ relative to the first member.
At the two nonzero angles the corresponding bound for
the 18 deviations of the mean driven cell from the
projected first cell times $K(\pm.25)$ was $.0359$.
Both pairs passed the respective $.035,.025,.05,.06$
tolerances. We chose the virtual pair to preserve timing.
In this initial tomography $T_{XZ}$ fell from $.0404$
to $.0075$ on averaging.

\begin{table*}[t]
\caption{\textbf{Independent calibration predictions.}
Dates are in December 2026, UTC. Each projected coefficient
has a pointwise 95\% interval. The midpoint is exact in
the projection. The last two columns use the December 22
mean cell, with separate simultaneous 95\% families of four
for the full coefficient and the paired change.
Equation~\eqref{eq:fullD} is restricted to $r>0$.}
\label{tab:coef}
\begin{ruledtabular}
\begin{tabular}{ccccc}
Day & $r$ & $D(r)$ & $D_T(r)$ & $D_T(r)-D(r)$\\\hline
$16$ & $0$ & $1.0513\;[.9288,1.1940]$ & --- & ---\\
$16$ & $1$ & $.0838\;[.0743,.0941]$ & --- & ---\\
\hline
$21$ & $0$ & $1.7778\;[1.6392,1.9372]$ & --- & ---\\
$21$ & $1/4$ & $.9302\;[.9072,.9539]$ & --- & ---\\
$21$ & $1/2$ & $.5000\;[.5000,.5000]$ & --- & ---\\
$21$ & $3/4$ & $.2616\;[.2554,.2680]$ & --- & ---\\
$21$ & $1$ & $.1130\;[.1049,.1213]$ & --- & ---\\
\hline
$22$ & $0$ & $1.6420\;[1.5542,1.7356]$ & --- & ---\\
$22$ & $1/4$ & $.9015\;[.8862,.9170]$ & $.89732\;[.87372,.91891]$ & $-.00414\;[-.01822,.00532]$\\
$22$ & $1/2$ & $.5000\;[.5000,.5000]$ & $.49865\;[.49394,.50274]$ & $-.00135\;[-.00606,.00274]$\\
$22$ & $3/4$ & $.2699\;[.2656,.2743]$ & $.26946\;[.26392,.27549]$ & $-.00045\;[-.00223,.00144]$\\
$22$ & $1$ & $.1238\;[.1181,.1296]$ & $.12374\;[.11662,.13142]$ & $-.00003\;[-.00045,.00158]$\\
\strut
\end{tabular}
\end{ruledtabular}
\end{table*}

\lead{Fresh calibration}
The scan used another 18 jobs, six per block, each with
$S$ and both zero-angle cell measurements. We combined
the raw matrices before inversion. We decoded these
972 circuits and fixed the predictions before extracting
the driven counts. In $(Z,X,Y)$ order the result was
\[
 \bar T=\begin{pmatrix}
 .9749& .0103& .0482\\
 -.0249& .5742& .1485\\
 .0015&-.1446&.5807
 \end{pmatrix}.
\]
The $ZY$ entry, $.0482$ $[.0117,.0842]$ over four
couplings, no longer certifies the $.035$ tolerance.
Both members contributed, with entries $.0417$ and
$.0546$. The change in the averaged $XZ$ entry from
the first stage was $-.0323$ $[-.0641,-.0015]$ over
four paired positions. We used the fresh matrices throughout
the scan analysis. The projection is a calculation on the
calibration. All measurements enter the estimates.

We obtained $\Lambda_0=.97552$, a gap in modulus of
$.3797$ $[.3679,.3916]$ and an overlap $a_0=.9964$
$[.9885,1.0037]$. The relative block had norm $.6149$
$[.6067,.6352]$. In 80\,000 calibration draws the spectral
hypotheses held, the inverses existed and all four full
coefficients were positive (Table~\ref{tab:coef}).
The change at the midpoint is small but need not vanish.
No paired interval in the last column excludes zero.

For Fig.~3(b) of the Letter we subtracted the chord
of each prediction from that prediction and used the
measured endpoints for the data. At the local midpoint
the measured and predicted excesses were $0.08124$
and $0.08061$. At the intermediate probabilities we
measured only $Z$. We therefore restrict the current
comparison to the endpoints.

As independent checks we calculated the dominant projector
from the characteristic polynomial and compared the
curvature of the lifted eigenvalue with Eq.~\eqref{eq:fullD}.
For alternating signs the weight of the negative branch
divided by $\phi^2$ was $-.000349$ at both $.002$ and
$.004$ rad. We also checked odd and even powers through
$n=65\,537$, a defective fast block, and complex
off-block perturbations of a projected cell. These are
numerical tests of the derivation.

\begin{table*}[t]
\caption{\textbf{Local choices, $n=16$, $\kappa=1$, December 22.}
The measured $F$ has pointwise 95\% intervals. The last
two columns are simultaneous over five primary discrepancies
and three excesses, respectively. $E_r$ subtracts the chord
through this scan's two measured endpoints. The two finite
forecasts use separate model references.}
\label{tab:local}
\begin{ruledtabular}
\begin{tabular}{cccccc}
$r$ & $F$ & Full & Projected & $F-F^{\rm proj}$ & $E_r(F)$\\\hline
$0$ & $.1852\;[.1683,.2004]$ & $.1756$ & $.1714$ & $.0138\;[-.0214,.0481]$ & ---\\
$1/4$ & $.4108\;[.3872,.4348]$ & $.4052$ & $.4039$ & $.0069\;[-.0252,.0393]$ & $.0452\;[.0119,.0777]$\\
$1/2$ & $.6272\;[.6034,.6510]$ & $.6039$ & $.6033$ & $.0239\;[-.0080,.0546]$ & $.0812\;[.0491,.1114]$\\
$3/4$ & $.7814\;[.7640,.7982]$ & $.7551$ & $.7550$ & $.0264\;[.0036,.0495]$ & $.0550\;[.0329,.0763]$\\
$1$ & $.9067\;[.8957,.9195]$ & $.8709$ & $.8709$ & $.0358\;[.0200,.0539]$ & ---\\
\strut
\end{tabular}
\end{ruledtabular}
\end{table*}

\lead{Acquisition and the planned return test}
For both endpoint signs we crossed five depths, two wave
numbers, both first signs, both $Z$ launches and $Z,X$
readouts. Per block and depth we drew five independent
local masks and used each with its bitwise complement.
We reused them for both wave numbers, signs, bases and the
reference. We also used two native repetitions and both
global choices. At each interior $r$ we drew 32 independent
mask and reversal histories per block, measured with both
first signs and launches in $Z$ only. All trains end in
a bare rotation. A matched reference uses the same pulses
at zero logical angle. The scan used 9264 circuits at
192 shots each. Including tomography, the 21 jobs used
$4\,654\,080$ shots. All scheduler records matched the
pulse and wait times. Timing alone cannot verify the
rotation axes.

The measured local $A_0$ at $n=16$ was $.6618$.
To check the normalization we compared $A_0/S_{ZZ}=.6662$
with $(\bar T^{15})_{ZZ}=.6870$. With the sampled masks
fixed, 6000 joint binomial resamples of the reference
and calibration gave a difference of $-.0208$
$[-.0882,.0384]$ (pointwise). Thus the reference alone
does not establish the origin of the discrepancy.
We made no adjustment to the predictions.

The primary test used 6000 joint resamples with the
sampling units described below.
Interior histories were resampled as whole units with
both first signs and launches. All five intervals in
Table~\ref{tab:local} lie inside $(-.10,.10)$ in return
amplitude. This gives no relative precision for a viscosity.
At $r=1$ even the full prediction leaves a residual of
$.0359$ $[.0203,.0542]$ across five probabilities.
At $r=1/2$ the projected excess was $.0821$. The paired
excess difference was $-.0009$ $[-.0352,.0310]$ over
three probabilities. Conditioning on the realized sign
histories instead gives the projected midpoint return
$.6045$ and the residual $+.0227$ $[.0028,.0426]$ over
five probabilities. The negative conditional residual
in Table~\ref{tab:excess} used the earlier native scan and
its full model.

On omitting one block at a time and recalibrating, we
found alternating residuals $F-F^{\rm proj}$ of $.0332$,
$.0360$ and $.0381$. To check the effect of the rotation
on the collision, we also used the initial tomography
at $\phi=\pm.25$ for the first 15 steps. The five returns
differed from those calculated with the zero-angle map
of the same acquisition by at most $.0032$. All five
simultaneous intervals for the changes included zero.

Over the 20 local endpoints the largest central change in
$F$ on restoring the couplings was $.0067$. At
$n=32,\kappa=1,r=0$ it was $.0062$ $[-.0020,.0815]$
over 20 settings. These estimates cannot specify the constant
in Eq.~\eqref{eq:uniform}. For $n=4,8$ and $16,24,32$ the
root-mean-square distances to diffusion were $.0355$ and
$.0194$, a decrease of $.0161$ $[.0004,.0248]$. The
corresponding distances to the finite projection rose from
$.0164$ to $.0231$. The depth comparison is exploratory.

\section{Current and velocity gradient at twenty settings}
\label{app:constitutive}

\lead{Checking the signs before inverting a rotation}
We use the $X$ component odd in the first sign for the
current. The complementary components $Z_{\rm odd}$ and
$X_{\rm even}$ test the collision symmetry. Consider the
alternating train with $n=4$, $\kappa=1$. In the first-sign
convention the $+$ sequence is $+,-,+,-$. A bit set in
the mask negates the programmed angle between the virtual
phase shifts. The last kick has no such compensation.
We checked the logical labels, phase shifts, basis rotations,
circuit order and one-bit expectations $(N_0-N_1)/(N_0+N_1)$
against the archived programs and results. We also passed
synthetic counts at odd and even depths through the decoder
with unequal gains and with and without cross coupling.
For even alternating trains a deliberate first/last sign
swap changed both odd observables, leaving $F$ and
$X_{\rm even}$ unchanged.

At this setting $A_0=.91910$ and $S_{ZZ}/S_{XX}=1.00263$.
In order of first sign $+,-$, the opposite-launch half
differences in $Z$ were $.77465,.80035$ and those in $X$
were $.18854,-.23715$. Thus $Z_{\rm odd}=-.0140$,
$X_{\rm even}=-.0265$ and $X_{\rm odd}=+.2322$.
The corresponding stationary predictions were $+.0119$,
$-.0421$ and $+.2359$. The measured $X_{\rm odd}$ has
the predicted sign at all 20 settings. For this train
the last sign gives $x=-.2322$ in Eq.~\eqref{eq:xodd}.

The original 6000 draws gave intervals $[-.0233,-.0066]$
for $Z_{\rm odd}$ and $[-.0391,-.0120]$ for $X_{\rm even}$.
These test zero. To compare with a calibrated prediction
we must also propagate its uncertainty. In the expanded
analysis the paired $Z_{\rm odd}$ residual was $-.0259$,
with pointwise interval $[-.0468,-.0048]$ and simultaneous
interval $[-.0580,.0066]$. Propagating the two measured
cells in the actual mask order gave $-.0260$
$[-.0597,.0075]$ conditional on the masks.
The two $X_{\rm even}$ residuals were $+.0156$
$[-.0427,.0745]$ and $+.0158$ $[-.0456,.0775]$.
Over 20 settings, three $Z_{\rm odd}$ and two $X_{\rm even}$
intervals excluded zero, all at $n=4$. None of the
simultaneous residual intervals for these two observables
excluded zero for either calculation.

At $(4,1,-)$ all three blocks gave negative $Z_{\rm odd}$
and positive predictions. The relative $X$ gain varied from $.9956$
to $1.0079$ and cannot reverse $Z_{\rm odd}$. The no-cell
response had $S_{XZ}=-.0475$ and $S_{XY}=-.1186$.
It combines preparation and readout. A diagonal correction
cannot remove axis mixing. At $\phi=.25$ the initial
driven cells changed the predicted alternating $Z_{\rm odd}$
at $n=16$ from $-.0050$ to $-.0034$ relative to factoring
out the kick in that same calibration. The four-kick test
uses $.50$ rad, outside the driven tomography. A common terminal rotation error alone
would have to rotate the predicted $(Z_{\rm odd},X_{\rm odd})$
and $(F,X_{\rm even})$ by the same angle. The central values
require $-.110$ and $-.019$ rad, respectively, in the
$K$ convention. This comparison cannot separate angle
dependence, terminal error and drift.

\lead{Sampling units}
The following reconstruction is retrospective. We use
$40\,000$ draws from each of two independent random streams,
conditioning on the three blocks. We resample five whole
complementary pairs within each block and depth. Each pair
keeps the same weight across the signs, wave numbers,
launches, bases and reference using it. Different depths
used separate draws of the masks. Cluster variation already
includes counting noise. We resample each deterministic
histogram once per draw, sharing the calibration and controls
wherever they occur.

In a second calculation we hold the masks fixed and resample
the individual counts. For this comparison both the numerator
and the reference of the prediction use the corresponding
ordered products of $T_0,T_1$. In each draw we recompute
the matrices, relative gain, ratios, predictions and paired
differences. The gain enters only the measured $X$.
We use Eq.~\eqref{eq:in} at the original angle on each
normalized pair. The identity $F-u_{\rm in}=2s_\phi Q_{\rm face}$ and the
cancellation of $A_0$ were checked for each reconstruction.

We report nominal 95\% intervals with percentile tails
$.025/k$ for each observable, protocol and comparison
separately. Here $k=20$ over the grid and $k=10$ for the
paired sign contrasts. We form ratios draw by draw, retaining
their joint dependence on both amplitudes. We withhold a
ratio if the simultaneous gradient interval reaches zero or
a draw is undefined. No such case occurred. In particular,
the smallest local lower endpoint for $G$ was $.0250$.
No draws were removed. Increasing the number of resamples
does not increase the number of independent masks or account
for variation between acquisitions.

\begin{table*}[t]
\caption{\textbf{Reconstruction from the December 22 local trains.}
The sign $s$ selects the constant or alternating train.
We apply $s^{n-1}$ to $X_{\rm odd}$ before undoing the
last kick. Intervals for $D_{\rm face}$ are simultaneous
over all 20 settings. The last columns give the undivided
constitutive discrepancy and Eq.~\eqref{eq:residual}.
The limiting coefficients from calibration are $D_+=1.6420$
and $D_-=.1238$.}
\label{tab:facescan}
\begin{ruledtabular}
\setlength{\tabcolsep}{3.3pt}
\begin{tabular}{rrcrrrrrrcrr}
$n$ & $\kappa$ & $s$ & $F$ & $X_{\rm odd}$ & $u_{\rm in}$ &
$x_{\rm in}$ & $Q_{\rm face}$ & $G$ & $D_{\rm face}$ & $Q_{\rm face}+D_sG$ & $R_s$\\\hline
$4$ & $0.65$ & $+$ & $.5791$ & $-.4864$ & $.7041$ & $-.2761$ & $-.3864$ & $.2278$ & $1.696\;[1.593,1.796]$ & $-.0123$ & $.0040$\\
$4$ & $0.65$ & $-$ & $.9382$ & $.1736$ & $.9445$ & $.1351$ & $-.0195$ & $.3056$ & $.064\;[-.007,.156]$ & $.0183$ & $-.0059$\\
$4$ & $1.0$ & $+$ & $.1656$ & $-.4730$ & $.3721$ & $-.3357$ & $-.4173$ & $.1841$ & $2.267\;[2.163,2.381]$ & $-.1150$ & $.0569$\\
$4$ & $1.0$ & $-$ & $.8568$ & $.2322$ & $.8632$ & $.2070$ & $-.0130$ & $.4271$ & $.030\;[-.008,.072]$ & $.0399$ & $-.0197$\\
\hline
$8$ & $0.65$ & $+$ & $.5342$ & $-.3060$ & $.5899$ & $-.1763$ & $-.2428$ & $.1353$ & $1.795\;[1.649,1.949]$ & $-.0207$ & $.0047$\\
$8$ & $0.65$ & $-$ & $.9389$ & $.1407$ & $.9463$ & $.0769$ & $-.0321$ & $.2170$ & $.148\;[.074,.217]$ & $-.0052$ & $.0012$\\
$8$ & $1.0$ & $+$ & $.1657$ & $-.1992$ & $.2244$ & $-.1295$ & $-.1669$ & $.0789$ & $2.115\;[1.768,2.572]$ & $-.0373$ & $.0131$\\
$8$ & $1.0$ & $-$ & $.8753$ & $.1835$ & $.8847$ & $.1309$ & $-.0267$ & $.3112$ & $.086\;[.044,.118]$ & $.0118$ & $-.0042$\\
\hline
$16$ & $0.65$ & $+$ & $.5047$ & $-.1903$ & $.5289$ & $-.1061$ & $-.1487$ & $.0858$ & $1.732\;[1.385,2.131]$ & $-.0077$ & $.0013$\\
$16$ & $0.65$ & $-$ & $.9768$ & $.0875$ & $.9781$ & $.0717$ & $-.0079$ & $.1588$ & $.050\;[-.130,.209]$ & $.0118$ & $-.0019$\\
$16$ & $1.0$ & $+$ & $.1852$ & $-.1328$ & $.2123$ & $-.0829$ & $-.1087$ & $.0529$ & $2.053\;[1.510,2.733]$ & $-.0218$ & $.0054$\\
$16$ & $1.0$ & $-$ & $.9067$ & $.1493$ & $.9155$ & $.0797$ & $-.0351$ & $.2283$ & $.154\;[.085,.223]$ & $-.0068$ & $.0017$\\
\hline
$24$ & $0.65$ & $+$ & $.5074$ & $-.1665$ & $.5250$ & $-.0979$ & $-.1325$ & $.0696$ & $1.904\;[1.349,2.455]$ & $-.0182$ & $.0024$\\
$24$ & $0.65$ & $-$ & $.9558$ & $.1003$ & $.9607$ & $.0271$ & $-.0367$ & $.1274$ & $.288\;[.070,.517]$ & $-.0209$ & $.0028$\\
$24$ & $1.0$ & $+$ & $.1863$ & $-.0990$ & $.2025$ & $-.0592$ & $-.0795$ & $.0413$ & $1.927\;[.897,3.088]$ & $-.0118$ & $.0024$\\
$24$ & $1.0$ & $-$ & $.9006$ & $.1126$ & $.9048$ & $.0723$ & $-.0203$ & $.1844$ & $.110\;[-.094,.345]$ & $.0026$ & $-.0005$\\
\hline
$32$ & $0.65$ & $+$ & $.4945$ & $-.1454$ & $.5080$ & $-.0878$ & $-.1168$ & $.0583$ & $2.002\;[1.007,2.856]$ & $-.0210$ & $.0024$\\
$32$ & $0.65$ & $-$ & $.9908$ & $.0700$ & $.9923$ & $.0441$ & $-.0130$ & $.1140$ & $.114\;[-.197,.512]$ & $.0011$ & $-.0001$\\
$32$ & $1.0$ & $+$ & $.1741$ & $-.0919$ & $.1875$ & $-.0598$ & $-.0761$ & $.0331$ & $2.300\;[.892,3.599]$ & $-.0218$ & $.0038$\\
$32$ & $1.0$ & $-$ & $.9060$ & $.0872$ & $.9073$ & $.0735$ & $-.0068$ & $.1602$ & $.043\;[-.180,.255]$ & $.0130$ & $-.0023$\\
\strut
\end{tabular}
\end{ruledtabular}
\end{table*}

\begin{figure*}[t]
\centering
\includegraphics[width=\textwidth]{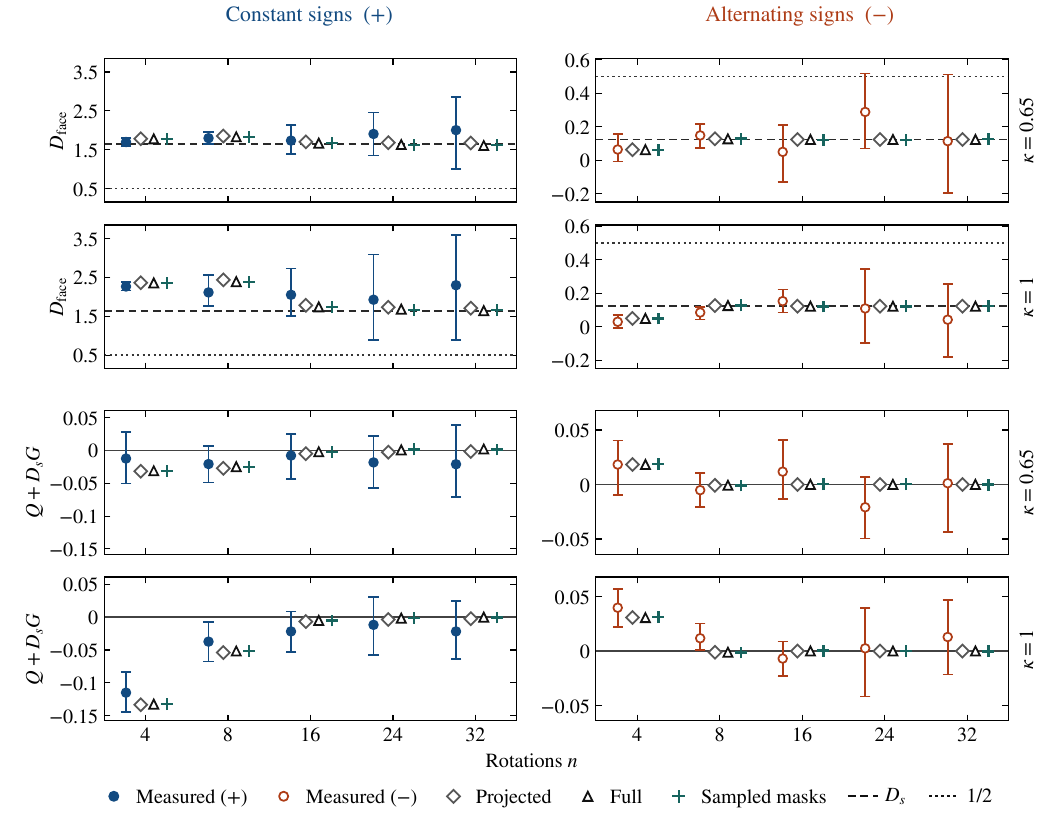}
\caption{Current and gradient in the December 22 experiment.
Columns distinguish the signs. In the top two rows the dotted
line gives the streaming contribution $1/2$ and the dashed
line gives the limiting $D_s$. In the lower two rows we
test $Q_{\rm face}=-D_sG$ before division. Here the axis
label $Q$ denotes $Q_{\rm face}$ of Eq.~\eqref{eq:faceQ}.
At each labeled depth we
show the observation followed by the finite projection,
the full mean transfer and the ordered product for the sampled
masks. We undo the same last rotation in all four cases.
Symbols are separated within each group for clarity.
Bars are simultaneous at 95\% over the 20 measurements of
each observable.}
\label{fig:fluxgrid}
\end{figure*}

\lead{Direction of the incoming stress}
Subtracting the streaming contribution in
Eq.~\eqref{eq:faceQ} gives
\[
 -Q_{\rm face}-G/2=-\cos(\phi/2)x_{\rm in}
       =G(D_{\rm face}-1/2).
\]
The measured contribution is positive for constant signs
and negative for alternating signs at all central values
(Table~\ref{tab:facescan}). The simultaneous intervals
resolve all ten constant and eight alternating cases.
For alternating signs at $\kappa=.65$, $n=24,32$ the
respective contributions were $-.0270$ $[-.0549,.0022]$
and $-.0440$ $[-.0809,.0013]$. The corresponding gradients
were $.1274$ $[.1222,.1336]$ and $.1140$ $[.1075,.1200]$.
A negative contribution reduces the opposing current.
It need not reverse it. Only four alternating face intervals
exclude zero for the total coefficient.

All ten paired differences in Fig.~3(c) of the Letter
were positive, with lower limits above $.899$.
The same ten central contrasts remained positive on
omitting each block in turn. All five disjoint subsets
with one pair per block, matching the shot count of each
control, also retained all ten positive central contrasts.
The two seeds separately gave the same 18 directions
and ten contrasts. Multiplying the centered cluster
fluctuations by $\sqrt{5/4}$ before forming ratios to
correct the variance divisor gave the same counts.

We use $\Delta_{\rm face}=D_{\rm face,+}-D_{\rm face,-}$,
the opposite sign order to the December 16 return
contrast. For $(n,\kappa)=(4,1)$ the measured value was
$2.23646$ $[2.13128,2.36102]$. The full and projected
finite predictions are $2.30838$ and $2.31437$.
All ten intervals contain the full finite predictions.
This orders the two responses at the measured depths.
It does not establish convergence of either ratio.
Subtracting the projected limit $1.51818535$ within
each draw gives $0.71828$ $[0.53758,0.89802]$
at $(4,1)$, including calibration uncertainty. The
full minus projected finite difference is $-0.00599$
$[-0.03123,0.01163]$. Each comparison uses its own
family of ten. Thus we resolve a finite-depth
correction at this setting but cannot attribute it
to the off-block entries.

\lead{Magnitude of the current}
For both signs at $\kappa=1$, $n=4,8$ the intervals for
$Q_{\rm face}+D_sG$ exclude zero [Fig.~\ref{fig:fluxgrid}].
The finite calculation also gives appreciable corrections
at these depths. At $n=4$ the constant-sign projected face
coefficient is $2.365$, compared with $2.267$ measured
and $1.642$ in the limit. At $n=8$, $\kappa=1$, for alternating signs,
the measured face coefficient fell below the finite
projection by $.0414$ $[.0072,.0846]$ and below the full
prediction by $.0412$ $[.0067,.0845]$. The latter
discrepancy in $Q_{\rm face}$ was $+.0122$ $[.0019,.0256]$.
Conditioning on the actual masks gave a face residual
of $-.0422$ $[-.1179,.0331]$. This was the only setting
where either population face residual excluded zero.
The gradient differed from the full prediction at three
alternating settings, $(4,1),(16,.65),(16,1)$ in
$(n,\kappa)$ order. Only the last remained resolved in
the conditional comparison.

\lead{A comparison across depths}
For all ten pairs $(n,\kappa)$ we found
$D_{\rm face,+}>D_+$ and
$D_{\rm face,+}-D_{\rm face,-}>D_+-D_-$
for the central estimates.
Since the comparisons share a calibration, we averaged
each excess over the ten settings within each joint draw.
The two means were $.3371$ $[.1318,.5429]$ and
$.3523$ $[.1360,.5639]$. Holding the masks fixed gave
$[.1051,.5735]$ and $[.1098,.5985]$.
When we used the finite predictions instead, six of the ten
excesses were positive in each comparison and the intervals
for the means all included zero. Here we used the finite
projection and the full mean cell for the population
comparison and the ordered products for the fixed masks.
For each observable we thus have three
population and two conditional comparisons. We took the
$.25$ and $99.75$ percentiles to obtain nominal simultaneous
95\% intervals for these ten exploratory means. The excess over the limit at the depths
measured leaves its large-depth behavior undetermined.

\lead{Approach to closure}
Pooling both signs and wave numbers, the root-mean-square
gradient fell from $.2574$ at $n=4,8$ to $.1250$ at
$n=16,24,32$. The corresponding values for $Q_{\rm face}+D_sG$
were $.0465$ and $.0151$ and those for $R_s$ were $.0221$
and $.0026$. In contrast, the root-mean-square error
in $D_{\rm face}$ relative to $D_s$ went from $.2861$ to
$.2783$. The decrease was $.0078$ $[-.2328,.0950]$
(pointwise). For the finite projection the analogous
distances to $D_s$ were $.3915$ and $.0565$.
The factors of $G$ and $2b$ in Eq.~\eqref{eq:residual}
explain why the undivided errors can decrease without
a resolved improvement in the slope.

Removing the relative gain changed $D_{\rm face}$ by at
most $.0068$. Shifting the angle used for inversion by
$\pm.01$ rad, retaining the intended phase at the face,
changed it by at most $.090$. These sensitivity calculations
are not error bounds on the device.

\lead{Controls for the cell choice}
Native and global trains each resolved 13 directions and
seven paired differences in their respective families.
No simultaneous interval for local minus global $F$
excluded zero. In the order native, global and local,
the root-mean-square $Z_{\rm odd}$ signals were $.0251$,
$.0269$ and $.0123$, and the $X_{\rm even}$ signals were
$.0262$, $.0288$ and $.0147$. The local trains used five
times as many shots. Across the five equal-shot subsets
the ranges were $.0176$--$.0308$ and $.0151$--$.0314$,
respectively. Thus the smaller pooled values do not
establish better cancellation.\space\space

\section{Prescribing the viscosity from calibration}
Suppose that the desired viscosity in lattice units is
$D_*=h\nu_*/\ell^2$. For a resonant idle $B_0=b_w I$, where
$b_w=\exp[-(\Gamma_2-\Gamma_1)w]<1$. Thus
\[
 r_*=\frac12\left(1-\ee^{\gamma w}
                    \frac{2D_*-1}{2D_*+1}\right),
 \qquad D_-\le D_*\le D_+ .
\]
For a measured $B$ with $\|B\|_2<1$, put $\rho=1-2r$.
Taking the first diagonal entry of the inverse gives
\[
 D(r)+\tfrac12=\frac{1-\rho B_{22}}
                 {1-\rho\,\op{tr}B+\rho^2\det B}.
\]
The denominator is nonzero for $|\rho|\le1$. Thus we
can multiply by it and retain every real root in this
interval. For $\det B=0$ the equation is linear or
constant. An identity admits every $r$. If there is no
admissible root, varying $r$ alone cannot yield
the prescribed viscosity in this model.

\begin{table}[tb]
\caption{\textbf{Calculated reversal probabilities.}
We inverted the projected model using the unrounded
central calibration for each scan. Of these settings
only $r=1/2$ was used, on December 21 and 22.}
\label{tab:inverse}
\begin{ruledtabular}
\begin{tabular}{cccc}
$D_*$ & Dec.\ 16 & Dec.\ 21 & Dec.\ 22\\
\hline
$.25$ & $.7436$ & $.7660$ & $.7785$\\
$.50$ & $.5000$ & $.5000$ & $.5000$\\
$.75$ & $.3311$ & $.3356$ & $.3273$\\
$1.00$ & $.1806$ & $.2217$ & $.2069$\\
\end{tabular}
\end{ruledtabular}
\end{table}

The three central products $D_+D_-$ were $.0881$,
$.2008$ and $.2032$, respectively. Thus a scalar resonant
model cannot in general reproduce the settings in
Table~\ref{tab:inverse}.

The solution need not be unique. Differentiation with
respect to $\rho$ gives the numerator
$B_{11}-2\rho\det B+\rho^2 B_{22}\det B$ over the
squared denominator. The December 16 curve reaches its
maximum $1.10307$ at $r=.06505$. Thus $D_*=1.08$ gives
two probabilities, $.02074$ and $.11482$. At $n=16$ and
$\kappa=1$, Eq.~\eqref{eq:randomproj} gives $.33144$ and
$.33326$, respectively, although both limiting
amplitudes are $.33960$.

To examine the sensitivity to calibration, we repeated
the inversion for each joint draw, using the same matrix
for all targets. For December 16, at $D_*=1.08$, the
fractions of the 3000 draws with zero, one and two
solutions were $30.1\%$, $35.2\%$ and $34.7\%$.
Among the draws with two solutions, the central $95\%$
ranges for the smaller and larger roots were
$[.0012,.0629]$ and $[.0787,.1400]$. Among those with
one solution the range was $[.1185,.1715]$. These
conditional percentiles describe the variation of
the roots. They do not give a confidence set for $r$.
Even at $D_*=1$ the corresponding counts were 31, 2382
and 587. Every draw had one root for the other three
targets in Table~\ref{tab:inverse}. For December 21 and
22, all 12\,000 and 80\,000 draws, respectively, gave
one solution for each of the five targets.

Alternatively, we can fix the control at the central
solution and vary the calibration. For $D_*=1$ the
resulting pointwise $95\%$ ranges of $D$ were
$[.952,1.051]$, $[.972,1.029]$ and $[.979,1.021]$,
respectively. These calculations quantify uncertainty
in the projected coefficients. They do not include
errors in implementing the collision.

\section{Two shear directions in the hexagonal gas}
\label{sm:tilt}

We now compare the two shear modes of the hexagonal
gas in the End Matter. Here $\lambda$ denotes the tilt of the
rotation axis. We take a uniform average over
$(\pm2c,0)$ and $(\pm c,\pm\sqrt3c)$, and write
$v_n,v_\perp$ for the components along and across the
wave vector. Reflection in the normal axis preserves
the velocity set for each of the two axial waves.
For a perturbation $f_v$ odd in $v_\perp$, the density
and normal momentum vanish. Hence the linearized
equilibrium is $v_\perp U/\langle v_\perp^2\rangle$,
where $U=\langle v_\perp f_v\rangle$.

Multiplying the kinetic equation by $v_\perp$ and
summing within each group $v_n=v_j$ gives
\begin{align*}
 p_j&=\langle v_\perp f_v\mathbf1_{v_n=v_j}\rangle,\\
 (\partial_t+v_j\partial_\xi+\alpha)p_j
 &=\tau_P^{-1}(w_jU-p_j),\quad
 w_j=\frac{\langle v_\perp^2\mathbf1_{v_n=v_j}\rangle}{2c^2}.
\end{align*}
Indeed, $\langle v_\perp^2\rangle=2c^2$. For a wave
along $x$, the horizontal pair contributes zero.
The groups at $\pm c$ have weights $1/2$. Along $y$,
the same pair contributes $2/3$ at $v_n=0$ and the
two groups at $\pm\sqrt3c$ contribute $1/6$ each.
In the latter case the moment
\begin{equation}
 Q=\frac{\langle v_\perp(1-v_n^2/c^2)f_v\rangle}{\sqrt2}
   =\frac{3p_0-2U}{\sqrt2}
 \label{sm:third}
\end{equation}
measures a redistribution between the groups.
It vanishes at equilibrium. The normalization here
fixes the sign and scale of the third moment
(cf.\ Ref.~\cite{dimarcohex}).

\lead{Rotating the three moments}
For the gate $\exp[\ii\phi(Y+\lambda Z)/2]$ the
generator on $(z_Z,z_X,z_Y)$ is
\[
 G_\lambda=\begin{pmatrix}0&1&0\\-1&0&\lambda\\0&-\lambda&0\end{pmatrix},
 \qquad d^2=1+\lambda^2 .
\]
Applying the change of variables in the End Matter
gives $\partial_\phi\widehat p_0=0$ and
$\partial_\phi\widehat p_\pm=\mp\ii d\widehat p_\pm$.
Thus $v_\pm=\pm cd$, $\widehat J=\ii c z_X$, and
$\widehat Q=z_Y$ at $\lambda=\sqrt2$. A $Y$ preparation
then redistributes momentum among the streams at zero
total momentum and flux.

For the resonant idle, write $(\Pi p)_j=w_j\sum_kp_k$.
Since $\sum_jw_j=1$, $\Pi^2=\Pi$. Subtracting
$w_j\widehat U$ eliminates $z_Z$ in each mode.
Thus exponentiation of the collision generator gives
\[
 \ee^{-h[\alpha I+(I-\Pi)/\tau_P]}
 =\ee^{-\alpha h}\{\Pi+\ee^{-h/\tau_P}(I-\Pi)\}.
\]
Applying this map after translation by $hv_j$ is the
split step. The projection $\Pi$ acts on stream
amplitudes. Dropping the off-block entries of a
calibrated $T$ is a separate modeling assumption.

\textit{Where do the two rates first differ?---}
At zero tilt $p_0=0$ and the two moving streams suffice.
Their second moment is $c^2U$. Thus the flux satisfies
$(\partial_t+\alpha+\tau_P^{-1})J=-c^2\partial_\xi U$.
Eliminating $J$ from the momentum balance gives the
telegraph equation~\cite{goldstein} for $V=\ee^{\alpha t}U$,
\[
 \partial_t^2V+\tau_P^{-1}\partial_tV=c^2\partial_\xi^2V .
\]
Thus even two streams support damped waves when
$2|q|c\tau_P>1$.

To compare the two shears at long wavelengths we remove
drag and write the slow mode of the continuous equations
as $\exp(st+\ii q\xi)$. Dividing by its
nonzero total momentum gives
\[
 1=\sum_j\frac{w_j}{1+\tau_P s+\ii\tau_P qv_j}.
\]
The root at zero is simple and even in $q$. Expanding
in $q$ with $s=O(q^2)$ and putting $m_k=\sum_j w_jv_j^k$,
we find
\begin{align*}
 0={}&-\tau_P s+\tau_P^2(s^2-m_2q^2)
      \\ &\quad+3\tau_P^3sm_2q^2+\tau_P^4m_4q^4+O(q^6),\\
 s={}&-c^2\tau_Pq^2+(m_4-2c^4)\tau_P^3q^4+O(q^6).
\end{align*}
Here $m_2=c^2$ and $m_4=(1+\lambda^2)c^4$. The
fourth-order terms have opposite signs for the two
axes. At $\lambda=\sqrt2$, $3\widehat p_0/\widehat U
=2/(1+\tau_Ps)$, giving $\widehat Q/\widehat U
=-\sqrt2\tau_Ps/(1+\tau_Ps)=O((qc\tau_P)^2)$.
This calculation concerns the continuous generator.

For the square lattice D2Q9 linearized about rest,
the component weights along each axis are
$(1/6,2/3,1/6)$ at $(-\sqrt3c,0,\sqrt3c)$.
In an axial shear the transverse second moment
cancels from the ratio defining $w_j$ by the product
rule for the weights. This gives the same three streams
for lattice spacing $\sqrt3ch$ and scalar relaxation
of all nonequilibrium moments~\cite{succi,luo}.

\lead{Transfers between momentum and the third moment}
For $\phi_*=2\pi/(3\sqrt3)$, exponentiation gives
\[
 K=\ee^{\phi_*G_{\sqrt2}}=
 \begin{pmatrix}1/2&1/2&1/\sqrt2\\
 -1/2&-1/2&1/\sqrt2\\1/\sqrt2&-1/\sqrt2&0\end{pmatrix},
 \qquad K^3=I .
\]
For wave sign $\sigma$ and tilt sign $\eta$ the gate is
$\exp[\ii\sigma\phi_*(Y+\eta\sqrt2Z)/2]$.
Conjugating the measured response by
$\op{diag}(1,\sigma,\eta)$ undoes both signs.
We average the opposite-launch half-differences in
this frame and divide by the corresponding zero-angle
$ZZ$ half-difference. Rows label readout.

For $C=\op{diag}(1,b,b)$, the $ZZ$ entries of
$KCK$ and $KCK^\Tr$ are $(1+b)/4$ and $(1+3b)/4$.
The earlier tilted shear calibration used a phase
update of $-0.342184$ rad with each $6\uv$ wait
and gave $b=(T_{XX}+T_{YY})/(2T_{ZZ})=0.63806$.
We measured $0.3911$ and
$0.7272$, compared with $0.4095$ and $0.7285$.
This calibration is separate from those in the
axial sign scans and the acoustic experiment.

For three rotations the aligned $YZ$ and $ZY$ entries
are equal in the scalar model. Replacing $K$ by
$K^\Tr$ in the middle reverses the entire rotation
at fixed tilt. The change is
\[
 [KC(K^\Tr-K)CK]_{YZ}=[KC(K^\Tr-K)CK]_{ZY}
 =b^2/\sqrt2 .
\]
The measured transfers in the subsequent four-block
experiment were
\begin{center}
\begin{tabular*}{\columnwidth}{@{\extracolsep{\fill}}lrr@{}}
 & $U\to Q$ & $Q\to U$\\\hline
Phase only & .02453 & .03951\\
Wait and phase & .17304 & .20104\\
Wait and phase, middle reversed & .47075 & .47249
\end{tabular*}
\end{center}
The last two rows share a reference. The means
are $0.0320$, $0.1870$ and $0.4716$. Comparing the
last two means retrospectively gives a change of
$0.2846$, close to $b^2/\sqrt2=0.2879$.
Even at $b=1$ reversal changes the return.

The directional difference, however, changed less
than predicted. With waits and phase correction, $F_{YZ}-F_{ZY}$
was $-0.02800$ $[-0.03603,-0.02004]$ and became
$-0.00174$ $[-0.00912,0.00546]$ on reversal
(pointwise 95\%). Predictions made before reversal
using the earlier transfers with ideal and measured
gates gave increases of $0.07040$ and $0.08604$.
The observed increase was only $0.02626$.
For each forecast we compared the original and
reversed errors and their difference jointly. The
95\% intervals for the difference of errors were
$[-0.07842,-0.00987]$ and $[-0.10125,-0.01831]$,
respectively. The close agreement for the mean
therefore does not establish a repeated scalar collision.\phantomsection\label{sm:tilt-end}

\section{Density, momentum and stress in the hexagonal gas}
\label{sm:ac-gas}

For sound we preserve both density and longitudinal
momentum. We add a particle at rest to the six
velocities of the hexagon~\cite{sterlingchen}. Its weight is $\theta$,
$0\leq\theta<1$, and each moving velocity has weight
$(1-\theta)/6$. In the shear reduction we averaged
uniformly over six velocities. In this seven-velocity
model (D2Q7) we include the weights in the signed
populations $f_k$. Thus $m=\sum_k f_k$,
$\mathbf j=\sum_k\mathbf v_k f_k$ and
$M=\sum_k\mathbf v_k\mathbf v_k^\Tr f_k$.
In the acoustic calculation $P$ now denotes scaled
longitudinal momentum and $a=1+2\theta$. We obtain
$c_s^2=\sum_k w_k v_{ky}^2=(3-a)c^2$.
The equilibrium projection is
\begin{equation}
 (\Pi f)_k=w_k\left(m+\frac{\mathbf v_k\cdot\mathbf j}{c_s^2}\right).
 \label{sm:ac-pi}
\end{equation}
Since $\sum_k w_k\mathbf v_k\mathbf v_k^\Tr=c_s^2 I$
and the odd moments vanish, $\Pi$ preserves $m$ and
$\mathbf j$, and $M(\Pi f)=c_s^2mI$.

\lead{A longitudinal wave}
We use the same symbols for the Fourier amplitudes
at wave number $q$ along $y$. During streaming the
time derivatives of $m$, $j_y$ and $M_{yy}$
are $-\ii q$ times $j_y$, $M_{yy}$ and $3c^2j_y$,
respectively, since $v_{ky}^3=3c^2v_{ky}$.
Thus the equations close. In the coordinates
\begin{equation}
 N=m,\; P=\frac{j_y}{\ii c_s},\;
 H=\sqrt{\frac{3-a}{a}}\left(m-\frac{M_{yy}}{c_s^2}\right),
 \label{sm:ac-moments}
\end{equation}
streaming through time $h$ is a rotation. With $x=qhc$,
\begin{equation}
 R_\theta=\ee^{xG_\theta},\;
 G_\theta=\begin{pmatrix}
 0&\sqrt{3-a}&0\\
 -\sqrt{3-a}&0&\sqrt a\\
 0&-\sqrt a&0
 \end{pmatrix}.
 \label{sm:ac-generator}
\end{equation}
The collision $\Pi+b(I-\Pi)$ on the populations
induces $\mathcal C_b=\op{diag}(1,1,b)$ on these
three moments. Only the departure of the normal
stress from its equilibrium value relaxes.

\lead{Choice of basis}
With wave sign $\sigma$ and tilt sign $\eta$, the gate
\[
 \exp\!\left[-\frac{\ii\sigma x}{2}
       \left(\sqrt{3-a}\,X-\eta\sqrt a\,Z\right)\right]
\]
gives Eq.~\eqref{sm:ac-generator} in the coordinates
$(z_Z,\sigma z_Y,-\eta z_X)$. We therefore need equal
gains on $Z$ and $Y$. Here $T$ denotes the separately
calibrated acoustic gap before the basis changes,
in $(Z,X,Y)$ order. We apply $V$ before the gap
and $V^\dagger$ after it, with
$V=D R_x(k\pi/2)$, $D\in\{I,X,Y,Z\}$, $k=0,1$.
For ideal basis changes, averaging over the four
Pauli operators cancels the off-diagonal entries.
The quarter turn interchanges the $Z$ and $Y$ gains.
Averaging over $k$ then gives
$\op{diag}(g_{\rm ac},T_{XX},g_{\rm ac})$ with
\begin{equation}
 g_{\rm ac}=(T_{ZZ}+T_{YY})/2,\qquad b=T_{XX}/g_{\rm ac} .
 \label{sm:ac-gain}
\end{equation}
We implement the changes of basis on the qubit.
For shear, retaining only the diagonal blocks of
$T/g$ in the viscosity calculation is a mathematical
projection of the calibration. Neither procedure
projects the measurements onto the model.

\section{Three rotations and two collisions}
\label{sm:ac-echo}

Since $G_\theta^3=-3G_\theta$, at $x_*=2\pi/(3\sqrt3)$
we have $R=R_\theta=I+(G_\theta+G_\theta^2)/2$.
Then $R^3=I$ on Bloch vectors. We keep both signs
fixed throughout the three rotations. To see which
components can decay, let $e_H=(0,0,1)^\Tr$ and
conjugate each collision by the remaining rotations.
With $b_1,b_2$ in time order and $\beta_j=1-b_j$,
we obtain
\begin{align}
 E_\theta&=R\mathcal C_{b_2}R\mathcal C_{b_1}R\nonumber\\
         &=(I-\beta_2 uu^\Tr)(I-\beta_1 vv^\Tr),
             \label{sm:ac-product}\\
 u&=Re_H,\quad v=R^2e_H,\quad
 (u,v)=\begin{pmatrix}
 l&l\\t_*&-t_*\\d&d
 \end{pmatrix}, \nonumber
\end{align}
where $l=\sqrt{a(3-a)}/2$, $t_*=\sqrt a/2$ and
$d=1-a/2$. Here $u^\Tr v=d$. At $\theta=0$ the
inner product becomes $1/4$ on projection onto the
$(N,P)$ plane. At $\theta=1/2$ both directions
already lie in this plane and are orthogonal.
The density component $l$ is $1/\sqrt2$ at both
weights. Since $l^2=9/16-(\theta-1/4)^2$, it reaches
its maximum $3/4$ at $\theta=1/4$.

Let $A_\theta$ be the upper $2\times2$ block of
$E_\theta$, corresponding to zero incident stress.
At $\theta=1/2$ both diagonals are $(b_1+b_2)/2$
and both cross entries are $(b_2-b_1)/2$. Thus
interchanging the gaps changes the sign of the cross
entries. For $b_1=b_2=b$, putting $\beta=1-b$ gives
\begin{align}
 A_{1/2}(b)&=bI_2,\nonumber\\
 A_0(b)&=\begin{pmatrix}
 b+\beta^2/4&-\beta^2/(4\sqrt2)\\
 \beta^2/(4\sqrt2)&(1+b)/2-\beta^2/8
 \end{pmatrix}.
 \label{sm:ac-scalar}
\end{align}
The full determinant is always $b_1b_2$. The oriented area
spanned by the two acoustic returns can nevertheless
change. Taking the $HH$ cofactor in
Eq.~\eqref{sm:ac-product} gives
\begin{align}
 \det A_\theta&=b_1b_2+(b_1\beta_2+b_2\beta_1)d^2
                       +\beta_1\beta_2 d^3,\nonumber\\
 \det A_0-\det A_{1/2}&=(1+b_1+b_2-3b_1b_2)/8 .
 \label{sm:ac-determinants}
\end{align}
Indeed, the cofactor matrix of the first factor is
$b_2 I+\beta_2 uu^\Tr$, and similarly for the second.
Discarding the stress after one echo can change the
response in a subsequent echo.

\lead{Relative attenuation}
We compare the idle ($i$) with the phase correction
alone ($p$). Let $A_{\theta,j}$ be the normalized
response in arm $j$. To map the returned vector
$A_{\theta,p}z$ to $A_{\theta,i}z$ for the same
launch $z$, we use
\begin{equation}
 L_\theta=A_{\theta,i} A_{\theta,p}^{-1},\;
 d_k=(L_0-L_{1/2})_{kk},\; k=N,P .
 \label{sm:ac-relative}
\end{equation}
For scalar gaps of equal retention within each arm,
put $\eps=\max(1-b_i,1-b_p)$, $0<b_i,b_p\leq1$.
To first order Eq.~\eqref{sm:ac-scalar} gives
$A_0(b)=I_2-\beta\op{diag}(1,1/2)+O(\beta^2)$.
Consequently,
\begin{equation}
 L_0-L_{1/2}=\tfrac12(b_p-b_i)\op{diag}(0,1)
                +O(\eps^2).
 \label{sm:ac-weak}
\end{equation}
Thus the first-order density loss cancels in the
difference between the two weights.
We used the exact matrices in Eq.~\eqref{sm:ac-scalar}
for the predictions. They also give
\[
 d_P-d_N=b_i^2\left(\frac{\det L_0}{\det L_{1/2}}-1\right).
\]
Indeed $\det A_0(b)=(1+2b+5b^2)/8$ and
$\det A_{1/2}(b)=b^2$. On multiplying the matrices,
$d_P-d_N=(b_p-b_i)(b_p+b_i+2b_ib_p)/
[8\det A_0(b_p)]$. This identity only checks the
scalar model. We computed the diagonal changes
directly from $L$.

\section{Acoustic measurements}
\label{sm:ac-data}

\lead{Calibration and controls}
On IBM Chicago we interleaved the echo (experiment B)
with a four-rotation measurement of stress (experiment A).
Each rotation, including a zero-angle reference, used two
$32\,\mathrm{ns}$ $\sqrt X$ pulses and virtual $Z$ gates.
The basis changes around a gap used four $\sqrt X$
pulses in all. From the transverse phase of a separate
unwrapped $6\uv$ idle we obtained a correction of
$+0.36366$ rad. We applied it after the idle and before
undoing the change of basis. The phase-only control
omitted the wait and the bare control omitted both
the wait and the correction. Neither experiment had a
terminal gap. The phase scan, tomography and validation
used $110\,592$, $718\,848$ and $4\,263\,936$ shots,
respectively, in $18\,168$ circuit records over 62 jobs.

In two calibration passes we measured the empty
response $S$ and the one-gap response $M_{j,k}$ for
each arm $j$ and each of the eight basis choices $k$.
For the scalar calculation we apply the gain formula
in Eq.~\eqref{sm:ac-gain} to the mean of the measured
$T_{j,k}=M_{j,k}S^{-1}$. This gives $b_i=0.82966$,
$b_p=0.96862$ and a bare estimate of $1.00535$, which
we retain. Even with ideal basis changes a virtual
phase $\gamma$ alone gives $2\cos\gamma/(1+\cos\gamma)$
for this ratio.

Before validation we predicted each response with
the full matrices in the order used in the circuit.
For instance, with physical Bloch rotation $O$ the echo
prediction before selecting the acoustic entries is
\[
 O T_{j,k_2} O T_{j,k_1} O S .
\]
We put $S$ at the input and used $O=I$ for the
corresponding reference. These predictions assume
stationary maps that compose across gaps. The
validation monitors did not enter them.

\lead{Paired measurements}
We used eight randomized blocks, with 256 shots per
validation circuit. In B we used all 64 ordered basis
pairs at both weights and all four fixed choices of
$(\sigma,\eta)$ in each arm. Each block contained
every basis choice once in each gap for a given
weight, sign pair and arm. For each launch in $Z$ or
$Y$ we measured both components. We took the
half-difference for opposite launches and multiplied
each momentum index by $\sigma$. Rows denote readouts
and columns denote launches. Averaging the driven and
zero-angle responses separately, we solved
\begin{equation}
 A_{\theta,j}\overline M_j^{(0)}=\overline M_{\theta,j}.
 \label{sm:ac-reference}
\end{equation}
Each physical zero for a given basis pair and arm was
shared across signs and weights. Hence its aligned
cross entries vanish by construction. Before alignment
the bare reference had cross entries $-0.0151$ and
$0.0273$. All pooled aligned references had condition
number below $1.006$. The phase-only responses had
condition numbers below $1.046$ even in the resampling.

For the complete set of pairs, multilinearity gives
the same prediction as using the mean gap twice.
For subsets we retain the ordered products.
If a common scalar gain varies across paths,
Eq.~\eqref{sm:ac-reference} weights paths by that gain.
An average of separately normalized paths would in
general give a different response.

\begin{table}[b]
\caption{Paired changes on inserting the idles.
The predictions use the ordered maps measured before
validation. The intervals cover all three changes
simultaneously at 95\%. The last column gives the sensitivity to
grouping adjacent blocks in pairs.}
\label{sm:ac-tests}
\renewcommand{\arraystretch}{1.12}
\begin{ruledtabular}
\begin{tabular*}{\columnwidth}{@{\extracolsep{\fill}}lrrr@{}}
Change & Prediction & Eight blocks & Four pairs\\
\hline
$\mu_p-\mu_i$ & .1403 & $.1499\,[.1181,.1818]$ & $[.102,.198]$\\
$\Delta_{A,i}-\Delta_{A,p}$ & .0605 & $.0745\,[.0515,.0976]$ & $[.023,.126]$\\
$W_i-W_p$ & .0763 & $.0860\,[.0325,.1395]$ & $[-.006,.178]$
\end{tabular*}
\end{ruledtabular}
\end{table}

\lead{Stress through three successive gaps}
In A we set $\theta=1/2$, $x=0.40$ and measured the
$PP$ response. In each block we used one triple of
basis choices with all 16 tilt strings and both wave
signs. Each gap used an independent permutation of the
eight choices over the blocks. We first consider the
ordinary average. The three relative signs
$\epsilon_j=\eta_j\eta_{j+1}$ are independent and
fair. Averaging $\op{diag}(1,1,\epsilon_j b_j)$
therefore sets the stress to zero in each gap.
Writing $J$ for the acoustic block of $R_\theta$
at this $x$, we obtain $(J^4)_{PP}=-0.18158$.

Now multiply each driven response by
$\eta_1\eta_4=\epsilon_1\epsilon_2\epsilon_3$
before averaging. We divide both averages by the
ordinary mean of the two zero-angle $PP$ controls.
For the signed average $W$, each gap contributes
$b_j e_H e_H^\Tr$ in the scalar model. Thus only
the path through stress in all three gaps remains.
With $u_*=\sqrt3 x$ we find
\begin{align}
 W&=-K b_1 b_2 b_3,\label{sm:ac-signed}\\
 K&=\tfrac23\sin^2u_*
 \left[1-\tfrac23(1-\cos u_*)\right]^2
 =0.19478837\ldots .\nonumber
\end{align}
The minus sign comes from the opposite $PH$ and $HP$
entries of $R_\theta$. For general gap matrices other
paths can contribute. The ordinary returns for bare,
phase only and idle were $-0.1805$, $-0.1690$ and
$-0.1763$. The signed returns were $-0.1999$,
$-0.1909$ and $-0.1049$, respectively. The prediction
for A uses the eight actual triples. Replacing each
gap by the mean would change the predicted $W_i-W_p$
from $0.0763$ to $0.0661$.

\lead{Three planned comparisons}
Let $\mu_j=\op{tr}(A_{1/2,j})/2$ and
$\Delta_{A,j}=\det A_{0,j}-\det A_{1/2,j}$.
The mean returns in Fig.~4(b) of the Letter are
$0.9995$, $0.9688$ and $0.8188$ in the same arm
order. Table~\ref{sm:ac-tests} gives the changes
on inserting the waits. The area contrast increased
from $0.0121$ to $0.0867$.

For a family of $k$ estimates we used tail probability
$0.025/k$ on each side. We deleted one entire block
at a time, keeping the arms, signs, weights and
references paired. We also combined adjacent blocks
in pairs to check the sensitivity to slower variations.

Let $f_{-l}$ denote an estimate with group $l$ omitted
and $\overline f_-$ the average over the $m$ deletions.
We used $t_{m-1}$ quantiles and the jackknife variance
\[
 \frac{m-1}{m}\sum_{l=1}^m(f_{-l}-\overline f_-)^2
\]
with $m=8$ blocks or $m=4$ pairs.
We also made $8000$ conditional binomial draws,
sampling each shared histogram once per draw.
We repeated the averages, solves, determinants and
contrasts in every replicate. We report the outer
endpoints of the jackknife and percentile intervals.
For each observable the three individual arms form
a separate family. Their marginal intervals do not
give an interval for a paired change.

In Fig.~4(b) of the Letter we used separate families
of three for the measured means and the predictions.
For the latter we used the percentiles from the
calibration draws. To estimate the uncertainty in the
drop we formed $\mu_p-\mu_i$ within each resample.
Here the family consists of the three planned changes
in Table~\ref{sm:ac-tests}, including the area contrast
in B and the signed response in A.

For prediction residuals we deleted the corresponding
paths from the forecast and added the independent
calibration variance to the jackknife variance.
In the percentile calculation we paired the validation
draws with $8000$ independent calibration draws,
sharing $S$ within each draw and conditioning on
the phase applied. Acquisition windows overlapped.
Block variation includes the choice of triples in A
and of pairs in B. These intervals cannot account
for arbitrary temporal correlations.

If both experiments sample independent scalar gaps
with a common mean, Eq.~\eqref{sm:ac-signed} predicts
$W+K\mu^3=0$. In this secondary test we found
$0.002\,[-0.047,0.051]$ with idles and
$-0.014\,[-0.026,-0.002]$ with phase correction alone.
The latter deviates from the scalar prediction.

\textit{Which variable changes?---}
The measured matrices are given in
Table~\ref{sm:ac-entries}. In particular, the
ordered prediction misses the two idle $PN$ entries.
The measured minus predicted intervals are
$[-0.0507,-0.0210]$ and $[-0.0422,-0.0097]$,
respectively, in a family of eight entries.

\begin{table}[t]
\caption{Normalized echo matrices $A_{\theta,j}$.
The first index is the readout. Each measured row
is followed by the prediction from the ordered maps.}
\label{sm:ac-entries}
\renewcommand{\arraystretch}{1.12}
\begin{ruledtabular}
\begin{tabular*}{\columnwidth}{@{\extracolsep{\fill}}llrrrr@{}}
Arm & $\theta$ & $NN$ & $NP$ & $PN$ & $PP$\\
\hline
Bare & $0$ & .9974 & .0173 & $-.0416$ & .9991\\
     &     & 1.0049 & .0015 & .0003 & .9919\\
     & $1/2$ & .9987 & .0138 & $-.0364$ & 1.0004\\
     &     & 1.0042 & .0012 & .0004 & .9962\\
\hline
Phase only & $0$ & .9673 & .0167 & $-.0374$ & .9827\\
     &     & .9677 & .0010 & .0003 & .9796\\
     & $1/2$ & .9679 & .0139 & $-.0366$ & .9696\\
     &     & .9677 & .0005 & .0003 & .9655\\
\hline
Idle & $0$ & .8292 & .0100 & $-.0306$ & .9131\\
     &     & .8340 & $-.0043$ & .0053 & .9073\\
     & $1/2$ & .8175 & .0095 & $-.0259$ & .8202\\
     &     & .8264 & .0006 & .0000 & .8262
\end{tabular*}
\end{ruledtabular}
\end{table}

In a retrospective analysis of B [Fig.~4(c) of the
Letter], Eq.~\eqref{sm:ac-relative} gives
\begin{align*}
 L_0&=\begin{pmatrix}
 .85711&-.00441\\ .00432&.92904
 \end{pmatrix},\\
 L_{1/2}&=\begin{pmatrix}
 .84444&-.00230\\ .00524&.84585
 \end{pmatrix}.
\end{align*}
The decreases $d_N=0.0127\,[-0.0053,0.0307]$
and $d_P=0.0832\,[0.0670,0.0994]$ compare with
$0.00727$ and $0.06930$ from Eq.~\eqref{sm:ac-scalar}.
These intervals belong to a family of eight
between-weight comparisons covering the two diagonals,
their mean and difference, the symmetric and skew
cross components, and the determinant difference
and ratio.

For the area ratio both shared reference determinants
cancel. Writing $M$ for the pooled driven means,
\begin{equation}
 \frac{\det L_0}{\det L_{1/2}}=
 \frac{\det M_{0,i}\det M_{1/2,p}}
      {\det M_{0,p}\det M_{1/2,i}} .
 \label{sm:ac-ratio}
\end{equation}
We obtained $1.115\,[1.080,1.150]$ compared with
$1.093$ from the ordered maps and $1.090$ from
the scalar calculation. Four pairs give
$[1.027,1.203]$. Fixed invertible left and right
factors in each arm cancel if they are independent
of weight and factor out of the aligned means.
In a closed acoustic plane a common change of
readout basis acts on $L$ by similarity, preserving
its trace and determinant. A nonorthogonal change
can affect its skew and singular values.

\lead{Signed and unsigned differences}
We compared $d_P-d_N$ and the change in the gap
between the two singular values in a separate
family of two. We obtained
$0.07052\,[0.0544,0.0868]$ for the signed difference,
compared with $0.06203$ from scalar collisions
using the unrounded retentions.
The $t_7$ and $t_3$ intervals were $[0.0583,0.0827]$
and $[0.0594,0.0817]$. The same conditional percentiles
extended beyond both, giving the same reported limits
for the two groupings.

For positive determinant the singular-value gap is
$\|z_\theta\|_2$ with
$z_\theta=(L_{PP}-L_{NN},L_{NP}+L_{PN})^\Tr$
at that weight. Near zero the norm is sensitive to
counting noise. To bound the decrease we used the
vertices $u_j$ of a regular 128-gon circumscribed
about the unit disk. The decrease lies between
$\min_j[(z_0)_1-u_j^\Tr z_{1/2}]$ and
$\max_j u_j^\Tr(z_0-z_{1/2})$ by the triangle
inequality. Taking the corresponding extrema of
the directional interval endpoints gave
$0.0687\,[0.0029,0.0870]$. The four-pair interval
$[-0.0214,0.0877]$ includes zero.

\lead{Dependence on the signs}
For a scalar response all three entries of
$v=((z_\theta)_1,(z_\theta)_2,L_{NP}-L_{PN})^\Tr$
vanish. With $V$ the jackknife covariance from $m$
groups we compared $(m-3)v^\Tr V^{-1}v/[3(m-1)]$
with an approximate $F_{3,m-3}$ distribution.
Adjusting for two weights gives $p=0.017$ at zero
and $0.951$ at $1/2$ for eight blocks. With four
pairs the test at zero loses resolution ($p=0.256$).
The pooled $L_{1/2}$ is consistent with a scalar
contraction.

We next split the data according to the sign of
$\sigma\eta$. Each group contains both wave signs,
both tilts and all 64 basis pairs. Subtracting
$L_{NP}-L_{PN}$ for the negative group from its
value for the positive group gives
\begin{align*}
 -0.093\,[-0.156,-0.031] &\quad (\theta=0),\\
 -0.062\,[-0.103,-0.021] &\quad (\theta=1/2).
\end{align*}
The family includes both weights for
the idle, phase-only and relative responses.
The corresponding four-pair intervals were
$[-0.166,-0.020]$ and $[-0.099,-0.026]$.
Thus pooling masks a systematic sign dependence.
Averages of fluctuating coherent rotations can also
contract. Neither exact isotropy nor the elimination
of pulse, preparation and readout errors follows
from the pooled response.

\section{Sound at long wavelengths}
\label{sm:ac-limit}

Suppose all nonequilibrium moments in D2Q7 have
the same scalar retention $\chi$, $|\chi|<1$.
Write $K_0=I-\Pi$ and
$\mathcal V=\op{diag}(\mathbf v_k\cdot\nabla)$.
For the step $(\Pi+\chi K_0)\ee^{-h\mathcal V}$,
equating successive fast components through first
order on the slow subspace gives
\[
 K_0 f=-\frac{h\chi}{1-\chi}K_0\mathcal V\Pi f+O(x^2).
\]
Inserting this expression in $\Pi\ee^{-h\mathcal V} f$
and taking the logarithm per unit time gives
\begin{equation}
 -\Pi\mathcal V\Pi+hD\Pi\mathcal V K_0\mathcal V\Pi
 +O(x^3/h) .
 \label{sm:ac-log}
\end{equation}
Here $D=(1+\chi)/[2(1-\chi)]$.
The logarithm subtracts $h(\Pi\mathcal V\Pi)^2/2$
from $h\Pi\mathcal V^2\Pi/2$.

Summation over the hexagon gives
$\sum_k w_k v_{kx}^4=3\sum_k w_k v_{kx}^2v_{ky}^2
=3c^2c_s^2$, with the same fourth moment along $y$.
Consequently the second moment of $K_0\mathcal V\Pi f$ is
\begin{align*}
 &c^2(\nabla\mathbf j+\nabla\mathbf j^\Tr
               -I\nabla\cdot\mathbf j)
 +(2c^2-c_s^2)I\nabla\cdot\mathbf j .
\end{align*}
The first tensor is traceless in two dimensions.
Taking the divergence in Eq.~\eqref{sm:ac-log} gives,
through second order,
\begin{align}
 \partial_t m&=-\nabla\cdot\mathbf j,\nonumber\\
 \partial_t\mathbf j+c_s^2\nabla m
 &=\nu\Delta\mathbf j+\nu_B\nabla\nabla\cdot\mathbf j,
 \label{sm:ac-fluid}\\
 \nu&=c^2hD,\qquad \nu_B=2\theta\nu .\nonumber
\end{align}
Here $\nu$ is the shear viscosity of this isothermal
gas with the same $\chi$ as for sound.
The longitudinal rates are
$\pm\ii c_s q-\Gamma_{\rm sound}q^2+O(q^3)$,
where $2\Gamma_{\rm sound}=\nu+\nu_B$. Thus the
sound amplitude decays as
$\exp(-\Gamma_{\rm sound}q^2t)$. Changing $\theta$
also changes $c_s$. The echo at $x_*$ measures the
response at a single finite wave number.

\lead{Earlier measurements with random reversals}
In a separate scan we reversed the tilt at each gap
with probability $r$. In the scalar model
$\chi=(1-2r)b$. At $r=1/2$ the mean stress vanishes
even if $b=1$. With $J$ the acoustic block of a single
rotation at $x$, the ordinary response is $A_n=J^n$,
so that
\[
 \det A_n=\left[1-\tfrac a3(1-\cos(\sqrt3 x))\right]^n .
\]
At $n=4$, $x=0.40$ the measured determinant difference
between $\theta=0$ and $1/2$ was $0.2043$ with waits
and $0.2017$ for bare rotations. This close agreement
motivated keeping both signs fixed in the echo.
The earlier signed $PP$ comparison gave
$W_i-W_p=0.101\,[-0.077,0.272]$ in a retrospective
pair of comparisons with the controls. In A we
crossed each basis triple with every tilt history
to separate the two choices.

To test the bulk prediction one needs both the
longitudinal and shear rates. In the earlier scan
we fitted $-\log\det A_n/(2nx^2)$ and
$-\log F_n/(nx^2)$ independently, using a common
shear measurement for all three weights.
We extrapolated linearly in $x^2$ at
$x=0.20,0.30,0.40$ with weights $x^4$ and combined
$n=2,4$ with weights $n^2(0.79)^{2(n-1)}$.
At $r=0.30$ we multiplied each rate by
\[
 D\left[\tfrac12+\sum_{l=1}^{n-1}(1-l/n)\chi^l\right]^{-1},
\]
a finite-depth correction assuming the earlier scalar
calibration $b=0.82862$. The factor $n-l$ counts
pairs of rotations separated by $l$ gaps. Both
values of $r$ use the same counts with different
weights for the reversal histories.

In units of $c^2h$, we obtained a shear viscosity of
$0.373$ $[0.104,0.633]$ at $r=1/2$ and
$0.815$ $[0.414,1.220]$ at $r=0.30$.
At $r=1/2$ the extrapolated sound attenuation
coefficients for $\theta=0,1/4,1/2$ were $0.187$,
$0.317$ and $0.627$ in the same units. Subtracting
the shear contribution gave $2\Gamma_{\rm sound}-\nu$
equal to $0.001$ $[-0.758,0.724]$,
$0.260$ $[-0.916,1.317]$ and $0.882$ $[0.542,1.265]$,
respectively. The last interval misses the prediction
$0.50$. The paired increase between the endpoints,
$0.881\,[0.338,1.510]$, includes $0.50$.
Using only two rotations gave $1.19\,[-0.03,2.58]$,
and four alone gave $0.69\,[0.33,1.14]$.
At $r=0.30$ the increase was
$1.476\,[0.526,2.558]$ versus a prediction of $0.996$.
Omitting $x=0.40$ gave $1.18\,[-0.10,2.40]$.
At six rotations some resampled returns were
nonpositive, precluding a stable logarithmic fit
at $r=0.30$.

The corresponding estimates of $c_s/c$ at $r=1/2$,
obtained by extrapolating the eigenphase divided by
$nx$, were $1.500$, $1.308$ and $1.112$. All three
exceeded the predicted $\sqrt2$, $\sqrt{3/2}$ and $1$.

The 95\% rate intervals use the outer limits of
$6000$ normal multiplier draws on histories and
on four acquisition blocks. For each quantity and
$r$ the three weights form one family. The shear and
paired increase have pointwise intervals. These fits
depend too strongly on depth and wave number to
establish the bulk law.\phantomsection\label{sm:ac-end}

\section{Transverse momentum in two and three dimensions}
\label{app:embedding}

We return to the shear variables in Eq.~\eqref{eq:kin},
with $a$ again the velocity scale and $J=cP$.
To realize these equations in more than one dimension, we use
directions familiar from lattice gases and kinetic
discretizations~\cite{fhp,zipunova}. Only the moving directions are
needed here. We give the moments explicitly since this linear
construction does not require Maxwellian quadrature.

Let $v$ range uniformly over a regular hexagon in $d=2$ or a regular
icosahedron in $d=3$, with the first axis through opposite vertices.
In units of a speed $a>0$, take the following vectors and their negatives,
\begin{align*}
d=2\quad &(2,0),\quad(1,\pm\sqrt{3}),\\
d=3\quad &(\sqrt{5},0,0),\quad(1,2\cos t_k,2\sin t_k),
\end{align*}
where $t_k=2\pi k/5$, $0\le k<5$. Write $\langle\cdot\rangle$ for the
uniform average and $m=(d+2)a^2/d$. Direct summation gives
\begin{align}
\langle v_i v_j\rangle&=m\delta_{ij},\nonumber\\
\frac{\langle v_i v_j v_k v_l\rangle}{ma^2}
 &=\delta_{ij}\delta_{kl}+\delta_{ik}\delta_{jl}
     +\delta_{il}\delta_{jk},\label{eq:vmom}\\
v_1^2v_j&=a^2v_j\qquad(j\ne1).\label{eq:closure}
\end{align}
Odd moments vanish by inversion. The fourth moment makes
the limiting viscosity isotropic for the collision below.
For an axial shear we can say more. Since Eq.~\eqref{eq:closure}
holds for each velocity, the streaming dynamics close at
every wavelength.

Let $P_0,P_1,P_2$ be the orthogonal projections onto constants,
linear functions and centered quadratics of $v$, respectively.
The distribution is $1+f_v$ with respect to the uniform
angular average. Its signed perturbation $f_v$ streams at
$v/\eps$. An internal variable $b_v$
in the range of $P_2$ stores a second stress component locally.
The two components can exchange amplitude during a collision.
For $X=(f,b)$ set
\begin{align*}
\mathcal A X&=(v\cdot\nabla f,0),&
\mathcal G X&=(f-P_0f,b),\\
\Pi X&=((P_0+P_1)f,0),&
Q&=I-\Pi .
\end{align*}
The collision operator $\mathcal L$ vanishes on $\Pi$, acts on
$(P_2 f,b)$ by the real matrix $L$ with positive definite symmetric
part, and relaxes the remaining modes at any positive rate.
The continuous model is
\begin{equation}
\partial_t X+\varepsilon^{-1}\mathcal A X
 =-\varepsilon^{-2}\mathcal L X-\alpha\mathcal G X .
\label{eq:fullkin}
\end{equation}
The fast collisions conserve density $\rho=\langle f\rangle$ and
momentum $u=\langle vf\rangle$. Only the slow drag $\alpha\ge0$
relaxes spatially uniform momentum.

We now restrict the dynamics to a shear polarized along
direction $j\ne1$. Let $U,P,R$ depend on $(x_1,t)$ and set
\begin{equation}
 f_v=\frac{v_j}{m}\left(U+\frac{v_1}{a}P\right),\qquad
 b_v=\frac{v_1v_j}{ma}R .
\label{eq:lift}
\end{equation}
Since $\langle v_j\rangle=\langle v_1v_j\rangle=0$, the
density perturbation $\rho$ vanishes. The background density
remains one. We have $u=U e_j$ and $\langle v_1v_jf\rangle=aP$.
The streaming term interchanges $v_j$ and $v_1v_j/a$, each
with factor $a$, by Eq.~\eqref{eq:closure}. The pair
$(P_2 f,b)$ is proportional to $(P,R)$ with the same basis
function $v_1v_j/(ma)$ in each component. In the hexagonal case $v_1=v_x$, $v_j=v_y$,
$m=2a^2$. Pairing opposite $v_y$ at the same $v_x$
cancels their density perturbations. The two axial
velocities have $v_y=0$, leaving the groups $v_x=\pm a$.
Since each contributes $m/2$ to $\langle v_y^2\rangle$,
$\langle v_y f_v\,\mathbf1_{v_x=\eta a}\rangle=(U+\eta P)/2$.
Thus Eq.~\eqref{eq:lift}
is invariant and Eq.~\eqref{eq:fullkin} reduces exactly to
Eq.~\eqref{eq:kin}. There is one such polarization in two dimensions
and a choice of two in three dimensions. The axial experiment
does not specify how the remaining modes collide.

\section{The continuum and finite-step Stokes coefficients}
\label{app:stokes}
We next compare the viscosities obtained by taking the
diffusion limit before and after time discretization.
For smooth periodic divergence-free data $u_0$, set
$X(0)=(v\cdot u_0/m,0)$. In the unforced homogeneous problem the
limiting velocity solves
\begin{equation}
 \partial_t u+\nabla p=\nu\Delta u-\alpha u,\qquad
 \nabla\cdot u=0 .
\end{equation}
With periodic boundary conditions the pressure is spatially
constant in this case. A density perturbation
$\rho=\varepsilon p/m$ would give the pressure gradient in the
momentum balance. This particular experiment cannot test pressure.

For Eq.~\eqref{eq:fullkin} the viscosity is
$\nu_0=a^2 e^{\mathsf T}L^{-1}e$. For a finite step
$h=\tau\varepsilon^2$ with fixed $\tau>0$, define instead
\begin{equation}
 X^{k+1}=e^{-\alpha h\mathcal G}\mathcal C
                  e^{-\tau\varepsilon\mathcal A}X^k .
\label{eq:streamcollide}
\end{equation}
Here $\mathcal C$ fixes $\Pi$, acts by $C=sB$ on $(P_2f,b)$ in the
frame of the signed kicks, and acts by a scalar of modulus below
one on the remaining fast modes. We require $\|B\|_2<1$.
The equivalence of the two frames is needed only in the axial
sector. For this time discretization the limiting viscosity is
\begin{equation}
 \nu_\tau=a^2\tau\left[e^{\mathsf T}(I-C)^{-1}e-\tfrac12\right].
\label{eq:nudiscrete}
\end{equation}
The drag factors out on the sector~\eqref{eq:lift}. The final
collision leaves its normalized momentum unchanged. With
$\ell=ah/\varepsilon$, Eq.~\eqref{eq:nudiscrete} gives
$\nu_\tau=(\ell^2/h)D_s=\nu_s$. For the ideal family
$B_0=\exp(-\tau L)$, expanding $(I-sB_0)^{-1}$ for each sign gives
\begin{align*}
 \nu_+&=\nu_0+O(\tau^2),\\
 \nu_-&=\tfrac14a^2\tau^2 e^\Tr L e+O(\tau^4).
\end{align*}
Thus only the constant-sign scheme recovers $\nu_0$ as
$\tau\to0$. This comparison takes the long-wavelength limit
first. It requires no logarithm of the measured cell.

In both limits the error in the velocity is $O(\varepsilon)$
in spatial $L^2$ on any fixed time interval. To see how the
same accuracy is obtained in the two cases, let
$X_0=(v\cdot u/m,0)$ and use $X_0+\varepsilon X_1+\varepsilon^2X_2$,
with both corrections in $Q$. Because $\nabla\cdot u=0$,
$\mathcal A X_0$ is a centered quadratic. Equation~\eqref{eq:vmom}
gives $\Pi\mathcal A^2 X_0=a^2\Delta X_0$.
For the continuous equation we cancel the leading terms
in the fast components by taking
\begin{align*}
 X_1&=-\mathcal L_Q^{-1}\mathcal A X_0,\\
 X_2&=-\mathcal L_Q^{-1}Q\mathcal A X_1,
\end{align*}
where the subscript denotes restriction to $Q$. The slow equation
$(\partial_t+\alpha)X_0=-\Pi\mathcal A X_1$
then gives $\nu_0$. The residual is $O(\varepsilon)$. To
estimate its effect, we use the fact that streaming is
skew-adjoint and collisions and drag dissipate energy in the
norm $\|X\|^2=\int\langle |f|^2+|b|^2\rangle\,dx$.
The initial discrepancy is $O(\varepsilon)$. Adding the
time integral of the residual norm gives the asserted
estimate. All remainder bounds here are for smooth
solutions on a fixed time interval with fixed coefficients.

For the split scheme put $H=(I-\mathcal C_Q)^{-1}\mathcal C_Q$.
Expansion of Eq.~\eqref{eq:streamcollide} gives the corrections
\begin{align*}
 X_1&=-\tau H\mathcal A X_0,\\
 X_2&=H Q\left(-\tau\mathcal A X_1+
                         \tfrac12\tau^2\mathcal A^2 X_0\right).
\end{align*}
Projecting the expansion onto the slow variables gives
\begin{equation}
 (\partial_t+\alpha)X_0=-\Pi\mathcal A X_1+
                 \tfrac12\tau\Pi\mathcal A^2 X_0 .
\end{equation}
The second term comes from the quadratic term in the
expansion of the streaming operator over one step. Combining
it with the contribution of the first correction gives
Eq.~\eqref{eq:nudiscrete}. The local defect is
$O(\varepsilon^3)$ in the same norm. Since each factor in
the update is a contraction, it suffices to add the local
defects over $O(\varepsilon^{-2})$ steps. The resulting bound
is first order in the scale ratio, as is the bound on the
initial discrepancy.

These estimates concern the family of kinetic equations
and its time discretization. The depth scan tests a finite
set of modes of the projected shear sector and does not
realize a sequence of full spatial solvers.

\lead{A numerical check in two and three dimensions}
We first checked the exact reduction for axial streaming by
evolving the full velocity sets in Fourier space. The maximum
difference from directly advancing the three projected
moments was below $4\times10^{-15}$ over the
24 scan settings and all transverse polarizations.
To test the limiting viscosity away from the axis, we
performed a separate classical calculation with wave vector
$k=(1,2)$ or $(1,2,3)$ on the $2\pi$ torus, with initial
velocity amplitude $(2,-1)/\sqrt5$ or $(2,-1,0)/\sqrt5$.
We used $a=0.5$, $\alpha=0.1$, $\tau=1$, $C=B$ from
the unrounded December~16 calibration, and gain $1/4$
on the remaining fast modes.
At $t=1$ we compared the velocity vector from Eq.~\eqref{eq:streamcollide}
with $u_0\exp[-(\alpha+\nu_\tau |k|^2)t]$ using the Euclidean norm.
For $\eps=1/8$ and $1/64$ the respective errors are
$1.62\times10^{-4}$ and $7.78\times10^{-6}$ in two dimensions,
and $6.98\times10^{-3}$ and $1.02\times10^{-4}$ in three.
The oblique modes and auxiliary gains are theoretical examples.

\section{Retarded stress in the shear sector}
\label{app:memory}
At finite $\eps$, the momentum flux depends on the history
of the velocity gradient. With $W(0)=0$, we can solve the
stress equation in Eq.~\eqref{eq:kin} by variation of
constants to obtain
\begin{align}
 \frac{aP(t)}{\eps}&=-\int_0^t G(t-t')\,\partial_x U(t')\,\dd t',
 \nonumber\\
 G(t)&=\frac{a^2}{\eps^2}\ee^{-\alpha t}
    e^\Tr\exp(-Lt/\eps^2)e,\qquad t\ge0 .
\end{align}
For Eq.~\eqref{eq:ideal} with $\gamma_*>0$ this kernel is
a cosine of frequency $\Omega/\eps^2$ damped at the rate
$\alpha+\gamma_*/\eps^2$. Its integral tends to $\nu_0$ as
$\eps\to0$. Thus a delayed stress response arises even for
the Markovian qubit model when we eliminate the stress
variables. The delay alone is therefore insufficient to
identify a memory kernel for the physical bath.
Timed impulses in $U$ would probe this constitutive response
directly.

\section{Sampling the direction of streaming}
\label{app:directions}

We consider one more theoretical example, a shear
$U(x,y,t)\mathbf e_z$. To translate a
Fourier mode by $\ell\mathbf d$ one needs only the angle
$\ell\mathbf q\cdot\mathbf d$. We can therefore change the
direction $\mathbf d$ at each rotation and use the same
wait. For the continuous-time diffusion limit of a
velocity-jump process, see Hillen and Othmer~\cite{hillen}.
Here we calculate the effect of a finite wait.

Let $\mathcal V$ consist of $N$ unit vectors in $k$ dimensions,
closed under inversion, with
$\sum_{\mathbf d}\mathbf d\mathbf d^\Tr/N=I/k$.
Examples in the plane are the directions to the vertices
of a square or a regular hexagon. Start with a uniform
direction, unit cosine and zero stress. Independently at each gap
choose a new direction uniformly with probability
$0<\zeta\le1$. Otherwise reverse with probability $0\le r\le1$
and retain the direction with probability $1-r$.
With $S_d$ denoting inversion, $\Pi_d=\mathbf1\mathbf1^\Tr/N$,
the transition matrix is
$P_d=(1-\zeta)[(1-r)I+rS_d]+\zeta\Pi_d$.

The rotation multiplies $(z_Z+\ii\eta z_X)/2$ by
$\exp(-\ii\ell\mathbf q\cdot\eta\mathbf d)$, $\eta=\pm1$.
Group the mean amplitudes by $\mathbf v=\eta\mathbf d$.
On resonance the normalized wait mixes opposite streams
with weights $(1\pm b_w)/2$, $b_w=\exp[-(\Gamma_2-\Gamma_1)w]<1$.
Multiplying this scattering matrix by $P_d$ gives the
following step in physical space,
\begin{align}
 f'_{\mathbf v}(\mathbf x)&=\sum_{\mathbf v'}
 C_{\mathbf v\mathbf v'}f_{\mathbf v'}(\mathbf x-\ell\mathbf v'),\nonumber\\
 C&=(1-\zeta)\left(\frac{1+\chi}{2}I+
              \frac{1-\chi}{2}S_d\right)+\zeta\Pi_d ,
 \label{eq:dirStep}
\end{align}
where $\chi=(1-2r)b_w$. The eigenvalues on constants,
even functions of mean zero and odd functions are $1$,
$1-\zeta$ and $\theta=(1-\zeta)\chi$, respectively.
Thus $\langle\mathbf v_m\mathbf v_0^\Tr\rangle
=\theta^m I/k$ in the stationary walk. Summing the
correlations in the variance of $\ell\sum_j\mathbf v_j$
gives the diffusivity
\begin{equation}
 \nu_{\rm dir}=\frac{\ell^2}{kh}
 \left(\frac12+\sum_{m\ge1}\theta^m\right)
 =\frac{\ell^2}{2kh}\frac{1+\theta}{1-\theta}.
 \label{eq:dirViscosity}
\end{equation}
For $k=2$ the normalized shear obeys
$\partial_t U=\nu_{\rm dir}(\partial_x^2+\partial_y^2)U$
in the long-wave limit. The velocity $U\mathbf e_z$ is solenoidal since $\partial_z U=0$.

\lead{Effect of the full cell}
Assume ideal rotations and a stationary, angle-independent
cell $T$ with the spectral and overlap conditions on
p.~\pageref{app:full}. Use $M,v,w,\mathsf J$ of Eq.~\eqref{eq:fullD}.
If randomized, the cells are drawn independently of
one another and of the directions. Put
$\varphi=\ell|\mathbf q|$, $a_i=\widehat{\mathbf q}\cdot\mathbf d_i$
with $\widehat{\mathbf q}$ a unit vector, and
$\mathcal K=\op{diag}_i K(\varphi a_i)$. The initial rotation
gives $\mathcal K(\mathbf1\otimes e_Z)/N$. Apply
$\mathcal K(P_d\otimes M)$ another $n-1$ times, sum the $Z$
components and divide by the nonzero model reference
$e_Z^\Tr M^{n-1}e_Z$.

At $\varphi=0$ the simple dominant eigenvector is
$\mathbf1\otimes v$. Since $P_d a=\mu a$ with
$\mu=(1-\zeta)(1-2r)$, the first correction is
$\varphi a\otimes y$, $y=(I-\mu M)^{-1}\mathsf Jv$.
Multiplying the second-order equation by
$(\mathbf1^\Tr/N)\otimes w^\Tr$ and using $a^\Tr a/N=1/k$
gives the quadratic coefficient in the eigenvalue,
\[
 \frac1k w^\Tr(\tfrac12\mathsf J^2v+\mu \mathsf JMy)
 =-\frac1kD_T\big((1-\mu)/2\big).
\]
Direction inversion makes both the eigenvalue and its
measured weight even. At zero angle this weight equals
that in the reference. All remaining modes decay
exponentially for fixed $\zeta>0$. As in
Eq.~\eqref{eq:fullLaw}, for fixed $\kappa=\sqrt n\,\varphi$,
\begin{equation}
 F_n=\exp[-D_T\big((1-\mu)/2\big)\kappa^2/k]+O(n^{-1}).
 \label{eq:dirLimit}
\end{equation}
The projection gives $D$ in place of $D_T$ and recovers
Eq.~\eqref{eq:dirViscosity} on resonance. The error need not be uniform as $\zeta$ tends to zero.
With no refresh,
each history stays on one axis and the average can be a
mixture of decays. A diffusive interpretation requires
$D_T>0$. This amplitude limit alone gives no local stress law.

For a hexagon with one vertex on the $x$ axis,
$r=\zeta=1/4$, $\widehat{\mathbf q}=(.6,.8)$ and $\kappa=1$,
the December 22 mean matrix gives $F_{256}=.6800$ and a
limit of $.6792$. This calculation assumes the same
cell applies at the new angles. The direction histories
would require additional sampling for each Fourier mode.
We did not run these sequences.\phantomsection\label{app:directions-end}

\bibliography{refs}